%% file: main.tex
\documentclass[11pt,letterpaper]{article}
\usepackage[margin=1.01in,top=.96in,bottom=.93in,headheight=14pt]{geometry}
\usepackage[T1]{fontenc}
\usepackage{amsmath,amssymb,amsthm,mathrsfs,lmodern,microtype,fancyhdr,titlesec,tikz,booktabs,needspace}
\input{notation}
\usepackage[numbers,sort&compress]{natbib}
\usepackage[colorlinks=true,linkcolor=netblue,citecolor=netblue,urlcolor=netblue]{hyperref}
\hypersetup{pdftitle={Witt Group of Two-Dimensional Lattice Systems},pdfauthor={Youxuan Wang},bookmarksdepth=3,bookmarksopen=true,bookmarksopenlevel=0}
\titleformat{\section}{\large\bfseries\color{ink}}{\thesection}{.6em}{}
\titlespacing{\section}{0pt}{12pt plus 1pt}{5pt}
\titleformat{\subsection}{\normalsize\bfseries}{\thesubsection}{.5em}{}
\titlespacing{\subsection}{0pt}{9pt plus 1pt}{3pt}
\newcommand{\runningpart}{Youxuan Wang}
\fancypagestyle{opening}{\fancyhf{}\fancyfoot[C]{\thepage}}

\newcommand{\Hil}{\mathcal H}

\newcommand{\tr}{\operatorname{tr}}
\newcommand{\Ind}{\operatorname{Ind}}
\newcommand{\calD}{\mathcal D}

\newcommand{\calE}{\mathcal E}
\usetikzlibrary{arrows.meta}
\newcommand{\Wlat}{\mathsf W_{\mathrm{lat}}}
\newcommand{\Wun}{\mathsf W_{\mathrm{un}}}
\newcommand{\Wcat}{\mathsf W}
\newcommand{\mir}[1]{#1^{\mathrm{mir}}}
\newcommand{\st}{\mathbin{\widehat\otimes}}
\newcommand{\Wop}[1]{\mathcal W(#1)}
\newcommand{\Sp}{\mathfrak S}
\newcommand{\PP}{\mathsf P}
\newcommand{\vac}{\Omega}
\newcommand{\supp}{\operatorname{supp}}

\theoremstyle{plain}
\newtheorem{proposition}{Proposition}
\newtheorem{lemma}{Lemma}
\newtheoremstyle{netdefinition}{5pt plus 1pt minus 1pt}{5pt plus 1pt minus 1pt}%
  {\normalfont}{}{\bfseries}{.}{.5em}{}
\newtheoremstyle{netremark}{4pt plus 1pt minus 1pt}{4pt plus 1pt minus 1pt}%
  {\normalfont}{}{\itshape}{.}{.5em}{}
\theoremstyle{netdefinition}
\newtheorem{definition}{Definition}[section]
\theoremstyle{netremark}
\newtheorem{remark}{Remark}[section]
\theoremstyle{plain}
\makeatletter
\newcommand{\defbookmark}{%
  \leavevmode\addcontentsline{toc}{subsubsection}{Definition \thedefinition\quad\@currentlabelname}}
\makeatother
\newcommand{\hd}[1]{\par\smallskip\noindent\textbf{#1.}\enspace}
\newcommand{\Qreg}{\mathsf L}
\newcommand{\division}[4]{%
  \clearpage\renewcommand{\runningpart}{#2}%
  \phantomsection\label{#1}\addcontentsline{toc}{part}{#3}%
  \noindent{\color{netblue}\LARGE\bfseries #3}\par\nobreak\smallskip
  \noindent\textcolor{netblue}{\rule{\linewidth}{.7pt}}\par\nobreak
  \noindent\emph{#4}\par\nobreak\medskip}
\begin{document}
\thispagestyle{opening}
\begin{center}
{\Large\bfseries Witt Group of Two-Dimensional Lattice Systems}\\[10pt]
{\large Youxuan Wang}\\[3pt]
{\small\href{mailto:ywanguu@connect.ust.hk}{ywanguu@connect.ust.hk}}\\[5pt]
\end{center}
\begin{abstract}
What do the local constraints of a spin lattice tell us about its
boundary sectors? For each rectangle we determine all local operators
that act on the allowed subspaces of larger patches. These algebras
and their inclusion maps form the maximal logical net. To compare
two nets, we
reflect one and stack it with the other. We then ask whether a local
extension can remove all nontrivial boundary sectors while leaving
the interior unchanged. The extension must be irreducible. In every
sufficiently large rectangle along the boundary we require a finite
quasi-basis, a family of operators that reconstructs the entire extension over
the original net.

For nets with finite-dimensional local algebras, weak exterior
duality and unitary modular boundary categories, such an extension
exists exactly when the two categories are Witt equivalent. We prove
a stacking formula for boundary bimodules and construct the extension
from a commutative $Q$-system. Every unitary modular category occurs
on a lattice of spins with commuting constraints. The resulting
group of lattice classes is the subgroup of the categorical Witt
group represented by unitary modular categories. On two Fibonacci
layers we find different Witt classes with identical restricted
spectra. We also show why a prescribed boundary rule can fail to
arise from local constraints on the same spins and vacuum.
\end{abstract}
\input{guide}
\clearpage\renewcommand{\runningpart}{Introduction}
\input{introduction}
\division{part:pre}{I\quad Preliminaries}{I\quad Preliminaries}
{We first specify which operations are available in each region.
The boundary sectors and the equivalence relation will be defined
before choosing a state.}
\input{systems}
\input{maximal}
\division{part:main}{II\quad Proofs}{II\quad The main theorem and its proof}
{Sections~2 and 3 pass between local extensions and algebra objects.
Section~4 proves the group theorem. Section~5 compares two extensions
even when the common subnet has no known Witt class.}
\input{descent}
\input{realization}
\input{group}
\input{replacement}
\division{part:phys}{III\quad Spin lattices}{III\quad Spin realizations and physical examples}
{The general construction runs from Sections~6 and 7 to
Sections~9.1 and 9.2. For the two Fibonacci layers start with
Section~8 and continue with Sections~9.3--9.6 and 10.}
\input{spin}
\input{logical}
\input{localization}
\input{boundaries}
\input{constraints}
\section*{Discussion}
\phantomsection\label{loc:discussion}\addcontentsline{toc}{section}{Discussion}
The two observers in the introduction agree on the Witt class if
their joining rules are admissible extensions of one separated
net and both boundary categories are modular
(Lemma~\ref{lem:common}). Theorem~2 compares the classes even when
the detached rows differ. The proof uses more than agreement in the
interior. In every sufficiently large rectangle along the boundary,
a finite family of local operators must generate the entire extension
as a module over the original algebra.

Two questions remain. Which intrinsic conditions on a planar net
and its cut imply modularity of its boundary category? Even the
strip computation in Section~\ref{sec:bulk} uses specific
inclusion maps. And which abstract extensions admit a realization
by local constraints on a prescribed spin space? The example
of $N_{-+}$ in Section~\ref{sec:maxinside} has a neutralizing
extension but no such proper intermediate extension in $F$.
These questions separate the existence of an algebraic
cancellation from the resources needed to realize it.

\section*{Acknowledgment}
Generative AI assisted with derivations, writing, bibliographic checks and typesetting.
\division{part:tech}{Appendix\quad Oriented strips}{Technical appendix}
{We start from the planar inclusions of Section~8 and apply
the fusion-chain theorem to each strip. This calculation is independent of the classification proof and the spin vacuum.}
\input{bulk}
\clearpage
\renewcommand{\runningpart}{References}
\begingroup
\small\setlength{\bibsep}{0.65pt plus .2pt minus .2pt}
\phantomsection\label{loc:bib}\addcontentsline{toc}{part}{References}
\bibliographystyle{unsrtnat}
\bibliography{references}
\endgroup
\end{document}

%% file: notation.tex
\newcommand{\Cat}{\mathcal C}
\newcommand{\Ya}{\mathcal Y}
\newcommand{\Ka}{\mathcal K}
\newcommand{\ZZ}{\mathcal Z}
\newcommand{\W}{\mathcal W}
\newcommand{\Rnet}{\mathcal R}
\newcommand{\bD}{\operatorname{DHR}_{\partial}}
\newcommand{\tD}{\operatorname{DHR}^{(2)}_{\rm strip}}
\newcommand{\DHR}{\operatorname{DHR}}
\newcommand{\End}{\operatorname{End}}
\newcommand{\Hom}{\operatorname{Hom}}
\newcommand{\Dim}{\operatorname{Dim}}
\newcommand{\Irr}{\operatorname{Irr}}
\newcommand{\id}{\mathrm{id}}
\newcommand{\one}{\mathbf 1}
\newcommand{\C}{\mathbb C}
\newcommand{\Z}{\mathbb Z}
\newcommand{\rev}{\mathrm{rev}}

\renewcommand{\Vec}{\mathrm{Vec}}
\newcommand{\ket}[1]{\lvert #1\rangle}
\newcommand{\bra}[1]{\langle #1\rvert}
\newcommand{\para}[1]{\emph{#1.---}}
\newcommand{\Ac}{{\mathcal Y_2}}
\newcommand{\Fl}{F_{\rm lay}}
\newcommand{\Sl}{\mathfrak S_{\rm lay}}
\newcommand{\Tpair}{\mathbf T}
\newcommand{\Fibnum}[1]{\mathrm{Fib}_{#1}}
\newcommand{\Bs}{\mathcal B}

\definecolor{ink}{HTML}{111111}
\definecolor{netblue}{HTML}{164C9B}
\definecolor{netred}{HTML}{B52232}

%% file: guide.tex
\newcommand{\route}[2]{\hyperref[#1]{#2}}
\newcommand{\topic}[3]{\par\vspace{.48em}%
  \noindent\hyperref[#1]{\bfseries #2}%
  \hfill{\footnotesize #3}\par\nobreak\vspace{.12em}}
\newcommand{\entrytext}[3]{\par\noindent
  \makebox[1.85em][r]{\textcolor{ink}{#2}}\hspace*{.85em}%
  \hyperref[#1]{\textcolor{ink}{#3}}\nobreak\hfill
  \hyperref[#1]{\pageref*{#1}}\par}
\newcommand{\entry}[1]{\entrytext{#1}{\ref*{#1}}{\nameref*{#1}}}
\medskip
\pdfbookmark[0]{Contents}{wittcontents}\phantomsection\label{loc:contents}
\noindent{\large\bfseries Contents}\hfill
{\small\route{loc:intro}{Introduction}\quad\pageref{loc:intro}}\par\nobreak
\noindent{\color{netblue}\rule{\linewidth}{.6pt}}\par
\begingroup\small
\topic{part:pre}{I\quad Preliminaries}
      {\route{def:boundary}{Boundary bimodules}\quad
       \route{sec:mainthm}{Main theorem}\quad
       \route{def:maximal}{Maximal net}}
\entry{sec:systems}
\topic{part:main}{II\quad The main theorem and its proof}
      {\route{sec:proof}{Group isomorphism}\quad
       \route{sec:maxindex}{Index criterion}}
\entry{sec:no}
\entry{sec:realize}
\entry{sec:group}
\entry{sec:replace}
\topic{part:phys}{III\quad Spin realizations and physical examples}
      {\route{fig:spins}{Spins}\quad
       \route{loc:diskreal}{Disk theorem}\quad
       \route{sec:microclass}{Witt invariant}}
\entry{sec:spin}
\entry{sec:logical}
\entry{sec:local}
\entry{sec:boundary}
\entry{sec:constraints}
\entrytext{loc:discussion}{}{Discussion}
\topic{part:tech}{Technical appendix}
      {\route{sec:onestrip}{Orientation}\quad
       \route{sec:balance}{Balancing}\quad
       \route{sec:coherence}{Higher coherence}}
\entry{sec:bulk}
\entrytext{loc:bib}{}{References}
\endgroup
\medskip
\noindent{\color{netblue}\rule{\linewidth}{.45pt}}\par\nobreak
\noindent{\small\textbf{General construction}\quad
\route{sec:maximum}{1.5}\enspace$\to$\enspace
\route{sec:spin}{6}\enspace$\to$\enspace
\route{sec:logical}{7}\enspace$\to$\enspace
\route{sec:pathboundary}{9.1}--\route{sec:microclass}{9.2}}\hfill
{\small\textbf{Fibonacci}\quad
\route{sec:local}{8}\enspace$\to$\enspace
\route{sec:five}{9.3}--\route{sec:maxinside}{9.6}\enspace$\to$\enspace
\route{sec:constraints}{10}}

%% file: introduction.tex
\section*{Introduction}
\phantomsection\label{loc:intro}\addcontentsline{toc}{part}{Introduction}

Two observers study the same two-dimensional spin lattice in the
same state. They agree on all operations in the interior and on
all operations confined to the bottom row. Must they agree on
which charges can be transported along that row?

The list of operations depends on the region. We call the algebra
of operations in a finite region its \emph{local algebra}. A
\emph{net} also specifies how the same operator acts when we view
it in a larger region. This extra information matters even when
the dimensions of all local algebras are known.

The two lists in the opening question leave one choice open.
Can a joint operation transfer charge between the row and the
interior? In the example below,
allowing such transfers reduces the number of simple boundary
sectors from $64$ to $4$. Yet the two braided categories have
the same Witt class (Table~\ref{tab:wmodels}). We ask what protects this agreement and
how much of it follows from the spins themselves.

\subsection*{What is being classified?}
The ground states of a many-body system on different closed
surfaces and their transformations under large deformations
can carry information invisible to local order parameters
\cite{Wen}. A complementary description asks what can be created
in pairs, transported, fused and exchanged. For bosonic
two-dimensional topological orders a unitary modular tensor
category (UMTC) organizes these anyon data \cite{Kitaev,Invite}.
Classification by local transformations of states \cite{CGW}
asks a further question. For instance, the anyon category
determines the chiral central charge only modulo eight.

String-net models and their boundaries and walls realize fusion
categories, modules and centers on a lattice \cite{LW,KK}. In
the categorical boundary-bulk relation one can recover the bulk
as a center \cite{KWZ}. Anyon condensation describes what happens
when some previously distinguishable charges can become local
\cite{Kong,Higher}. Folding turns a wall into a boundary of a
product. For nondegenerate braided fusion categories, the
difference of the two Witt classes is precisely the obstruction
to a Lagrangian algebra in the folded product \cite{DMNO}. It
remains to determine what such an algebra permits on a lattice.

The operator-algebraic approach brings locality into this question.
Doplicher, Haag and Roberts (DHR) compared representations of observables
by testing them outside a region \cite{DHR}. Subfactor theory relates
extensions of a net to algebra objects in a category of sectors
\cite{LR,Gui}. Lagrangian algebras in a folded product occur already
in the classification of maximal local extensions in rational
conformal field theory \cite[Prop.~5.7]{BKL}. On lattices, localized
endomorphisms of the toric code, spectral flow along gapped paths
and braided categories under approximate Haag duality address
different aspects of ground-state classification \cite{Naa,BMNS,Ogata}.
Boundary states can likewise be studied relative to a chosen bulk
state \cite{Ogb}.

Before asking how operations act on a state, we can ask which
operations the local algebras distinguish. Jones's DHR construction
uses bimodules \cite{Jones}. The reference object is the
\emph{quasilocal algebra}, obtained by taking norm limits of
local operators, with multiplication on the left and on the right.
This is the regular bimodule. Other bimodules record how the
available operations can act before and after a charge is inserted. The passage from local topological order to
boundary algebras and the boundary version of this construction
were developed in \cite{JNPW,JNP}. For a half-plane the latter
tests all exterior algebras, including those directly above a
boundary interval. Discarding the rest of the plane changes the test.

Three questions arise in this order. Which operations can the
local algebras distinguish? How do these operations act on a
given low-energy sector? Which features of that action survive
a physical equivalence of states? A related distinction between
local quantum symmetries and quantum liquids appears in
\cite{QLIII}. We study the first question.

\subsection*{From the lattice to an extension problem}
We can specify the net directly or construct it from microscopic
data $C$ consisting of an oriented lattice, its spin spaces and
hard constraints. A hard constraint is a projection that must act
as the identity on every allowed vector. Fix the support of a spin
operator and enlarge the surrounding patch. We keep the operator
if both it and its adjoint preserve the allowed subspace on every
patch containing some fixed initial patch. We identify two such
operators if their actions agree on all these larger patches.
The resulting net is denoted by $\mathfrak M_C$.

For a net $P$, write $\W_P=\bD(P)$ for the category of boundary
DHR bimodules. These are bimodules that can be localized near any
position along the boundary (Definition~\ref{def:boundary}). The
simple objects are the boundary sectors counted above. Square
brackets denote the Witt class of a modular category. Our
assignment is
\[
 C\ \longmapsto\
 \mathfrak M_C\ \longmapsto\ [\bD(\mathfrak M_C)] .
\]
Once we fix the spins and their geometry, the hard constraints
determine $\mathfrak M_C$ without a choice of state.
With no constraints, we obtain the full matrix net and the zero
Witt class. The same spins can still support Hamiltonians with
nontrivial phases. Section~\ref{sec:maximum}
proves that the first arrow respects independent stacking even
for logical operations coupling the layers.

Let $P,R$ be nets of finite-dimensional algebras on rectangles
of an oriented half-plane. The cut is part of the input, which
matters on anisotropic lattices. Write $P\st R$ for their stack, obtained by taking the tensor
product in each rectangle. Reflecting $R$ from left to right gives
a net $\mir R$ with the opposite order of exchange. We ask the
following question about $P\st\mir R$.
\begin{quote}\itshape
Can we enlarge the boundary algebras while keeping the interior
fixed so that every boundary bimodule of the new net is a finite
sum of copies of the regular bimodule?
\end{quote}
We impose two restrictions. Irreducibility means that any operator
in the extension commuting with the whole original algebra is a
scalar. We also require a finite quasi-basis in every sufficiently
large rectangle meeting the boundary. The reconstruction formula
\eqref{eq:qb} explains how that one local family generates the
entire extension over the original algebra.
Under weak exterior duality and modularity of the two boundary
categories, we prove
\[
 \boxed{\quad P\st\mir R\ \text{admits such an extension}
 \quad\Longleftrightarrow\quad [\W_P]=[\W_R].\quad}
\]
The test defines an equivalence relation. Stacking makes the
quotient a group isomorphic to the subgroup of the Witt group
represented by UMTCs. We use the second arrow in the assignment
above only when the maximal net is modular.

There is a second test in terms of the same local families.
For an admissible extension with quasi-basis $(u_i)$,
$\sum_i u_i u_i^*$ is a scalar times the identity. This scalar
is the index. Let $I_{\max}(P)$ be the largest index among
admissible extensions of $P$. The two nets are equivalent exactly when
\[
 I_{\max}(P\st\mir R)^2=
 I_{\max}(P\st\mir P)\,I_{\max}(R\st\mir R).
\]
Section~\ref{sec:maxindex} proves existence of the maxima and
identifies the ratio measuring failure of equality. In the example
the same inclusion index attains one maximum and misses another.

\subsection*{What must be proved on the lattice?}
\emph{Local realization.} Evans and Jones relate chain extensions
to commutative $Q$-systems, the unitary algebra objects of
Definition~\ref{def:qsystem}. They identify the sectors of an extension
with local modules \cite[Thms.~3.12 and 3.15]{EJ}. Their converse
in Theorem~3.12 uses strong relative Haag duality. Related
formulations concern condensation on fusion chains \cite{Zhang}
and extensions of strongly rational vertex operator algebras with
central charge retained \cite[Prop.~3.6]{MR}. In our construction, we place the new generators in a smaller
rectangle. It still touches the physical boundary but leaves a
fixed margin along the other three sides. This margin lets us
prove locality using weak exterior duality. In the reverse
direction, the proof of descent tests operators above and on
both sides of the window that supports a frame.
Sections~\ref{sec:no} and~\ref{sec:realize} also classify extensions
by their algebra objects. The allowed isomorphisms enlarge each
support by at most a fixed distance in both directions.

\emph{Stacking.} For representations, Bachmann, Getz, Naaijkens
and Wray prove factorization under conditions on the reference
representations \cite{BGNW}. For Hilbert bimodules we evaluate
one local algebra block by block and prove transportability of
each summand as the blocks change with the window. The product theorem in Section~\ref{sec:group} does not require
modularity.

\emph{Range.} The enriched categorical nets of Jones, Naaijkens
and Penneys supply representatives \cite[Thm.~4.26]{JNP}. We
identify their inclusions and exchange on cuts of translation-invariant
planes, then use the Witt and local-module results of \cite{DMNO}.
Section~\ref{sec:replace} compares attachments through a common
subnet which need not be modular. For the microscopic statement
we adapt the planar spins of \cite{Green}. We prove that local
constraints recover the entire required net, so every UMTC occurs
already at this level (Section~\ref{sec:microclass}).

\subsection*{Relation to other lattice classifications}
Witt groups occur in Clifford quantum cellular automata \cite{HaahCl}.
Invertible subalgebras and Brauer equivalence provide another
approach to locality-preserving automorphisms \cite{HaahInv,JST}.
Yu uses higher condensation in a proposed classification of
stabilized quantum cellular automata by categorical Witt data
\cite[Sec.~6]{Yu}. Our test allows proper extensions after folding
even when neither net is given as an invertible subalgebra. We
establish no identification with stable circuit equivalence.

Haah exhibited the role of invertible subalgebras in chiral
boundary phenomena \cite{HaahOW,HaahIAS}. Chen et al.\ construct
a chiral semion subalgebra and its commutant \cite{Chen}.
Sections~\ref{sec:local}--\ref{sec:constraints} hold the Fibonacci
spins, state and preparation Hamiltonian fixed. Changing the joining
rule explains the opening sector counts. Changing an interior
constraint can change the Witt class even at identical restricted
spectra. Counting distinguishable endpoint labels obstructs one
rule from being maximal for commuting checks on the prescribed
vacuum. We infer no change in thermal Hall response \cite{KS}.
The technical appendix studies a separate completion of planar
strip data, independent of the group theorem and vacuum obstruction.

\para{Conventions}
Dimensions of regions are spatial. We work over $\C$, write
$\one$ for a tensor unit, $\id$ for an identity map and
$\Irr(\mathcal C)$ for a set of representatives of the simple
objects of $\mathcal C$. $Z(\mathcal C)$ denotes the
Drinfeld center, $\mathcal C^{\rev}$ reverses the braiding, and
$\boxtimes$ denotes the Deligne product for fusion categories.
$\Vec$ is the category of finite-dimensional complex vector spaces,
with its usual unitary model understood. The symbol $\st$ refers
to stacking nets, $\otimes_N$ to fusion over an operator algebra.
We suppress the canonical associators of tensor products. For
maps we use $fg=f\circ g$, so $g$ acts first. An identity in an
operator product is often denoted by $1$.

%% file: systems.tex
\section{Systems, orientation and cancellation}\label{sec:systems}

\subsection{What information is assigned to a region?}\label{sec:netintro}
We work on the half-plane $\Lambda=\Z\times\Z_{\ge0}$. Its boundary
$B=\Z\times\{0\}$ runs from left to right. Its interior is
$I=\Lambda\setminus B$. Write $[a,b]_{\Z}=\{a,a+1,\ldots,b\}$. A \emph{window} is a finite
rectangle $K=[a,b]_{\Z}\times[c,d]_{\Z}$ in $\Lambda$. Its width is
$b-a+1$ and its height is $d-c+1$. A \emph{touching rectangle}
meets $B$, so $c=0$.

\para{Distances and supports}
For sites $x=(x_1,x_2)$ and $y=(y_1,y_2)$ we use the maximum metric
\[
 d_\infty(x,y)=\max\{|x_1-y_1|,|x_2-y_2|\},\qquad
 d_\infty(x,K)=\min_{y\in K}d_\infty(x,y).
\]
For an integer $s\ge0$, let $K^{+s}=\{x\in\Lambda:d_\infty(x,K)\le s\}$.
In coordinates,
\[
 K^{+s}=[a-s,b+s]_{\Z}\times[\max\{0,c-s\},d+s]_{\Z}.
\]
Thus $K^{+1}$ adds one layer of sites, including the corners.
If $K$ touches the boundary, it grows to the left, to the right
and upwards. There are no sites below $B$. On the full plane
we drop the cutoff at zero. The diameter of a nonempty finite set of sites is the largest
distance between two of its sites. We set the diameter of the
empty set to zero.

We say that a condition holds for \emph{every sufficiently large
touching rectangle} if we can choose two positive integers $w_0$
and $h_0$ with the following property. Every touching rectangle
at least $w_0$ sites wide and at least $h_0$ sites high satisfies
the condition. The same bounds must work everywhere along $B$.

\para{Operator conventions}
On a finite-dimensional Hilbert space $H$, $\End(H)$ is the algebra
of all complex matrices on $H$. The adjoint $a^*$ is the conjugate
transpose in an orthonormal basis, and $\|a\|$ is the largest singular
value. A $C^*$-algebra is a complex algebra with an adjoint and a
complete submultiplicative norm satisfying $\|a^*a\|=\|a\|^2$.
A positive element is one of the form $a^*a$. For matrices this
means positive semidefinite.
For self-adjoint operators, $x\le y$ means $y-x$ is positive.
A projection $p$ satisfies $p=p^*=p^2$.
A unital $*$-homomorphism preserves linear combinations, products,
the identity and adjoints. When injective it preserves the norm. A faithful representation
is such an injective map into the bounded operators on a Hilbert
space. The notation $M_k(N)$ means $k$ by $k$ matrices over $N$,
and $N^k$ denotes columns with $k$ entries in $N$.

\begin{definition}[Local net and quasilocal algebra]\defbookmark\label{def:net}%
A \emph{local net} $N$ assigns a finite-dimensional unital
$C^*$-algebra $N(K)$ to each rectangle $K$, with $N(\varnothing)=\C$.
For $K\subseteq H$ it assigns a unital injective $*$-homomorphism
$\iota_{H,K}:N(K)\to N(H)$. These maps satisfy
$\iota_{K,K}=\id$ and $\iota_{T,H}\iota_{H,K}=\iota_{T,K}$.
If $K,L\subseteq H$ are disjoint, the images of $N(K)$ and $N(L)$
in $N(H)$ commute. The \emph{quasilocal algebra}
$N=\overline{\bigcup_K N(K)}$ is the norm closure of the union
under these inclusions.
\end{definition}

Each $N(K)$ is a direct sum of full matrix algebras. The norm of
an operator is the largest of its block norms. For ordinary spins
the inclusion maps send $a$ to $a\otimes 1$.
In general a single matrix block may act on several blocks of the
larger algebra. The inclusion maps specify how it acts.

We identify $a\in N(K)$ with each of its images. To multiply
operators from different windows, put both in a rectangle containing
their supports. Compatibility makes the result independent of the
rectangle. This is how we form the union in Definition~\ref{def:net}.
An element of its norm closure is a limit of local operators and
need not have finite support. We write $N$ for both the net and
this algebra. An operator is \emph{supported in} $K$ if it belongs
to $N(K)$. This convention does not require a smallest support.

For a set $D$ of operators, $N\cap D'$ consists of those $x\in N$
that satisfy $xd=dx$ for every $d\in D$. The center of the algebra
is $Z(N)=N\cap N'$. The notation $C^*(D)$ means the norm closure
of all finite linear combinations of products of elements of $D$,
their adjoints and the identity.

\begin{definition}[Weak exterior duality]\defbookmark\label{def:dual}%
The \emph{exterior algebra} of a rectangle $K$ is
$D_N(K)=C^*(N(R):R\cap K=\varnothing)$.
A net $N$ has \emph{weak exterior
duality} if there is an integer $s\ge0$ such that, for every
sufficiently large touching rectangle $K$,
\begin{equation}
 N\cap D_N(K)'\subseteq N(K^{+s}).
 \label{eq:dual}
\end{equation}
\end{definition}

Locality gives $N(K)\subseteq N\cap D_N(K)'$. Weak exterior
duality (weak Haag duality) gives the converse with a fixed
enlargement. The test includes rectangles directly above $K$ as
well as those on its left and right. The exterior itself is not
a rectangle. We use the algebra generated by its rectangular
windows, without assigning extra operators to their union.

\subsection{Boundary correspondences in matrix coordinates}\label{sec:frames}
An operation carrying charge out of a window need not belong to $N$.
Two commuting actions of $N$ record the operations available before
and after it \cite{Lance,Jones,JNP}. In a bimodule we write these
actions as $ax$ and $xb$. They commute in the sense that
$(ax)b=a(xb)$. Each copy of $N$ can itself be noncommutative.

A Hilbert module replaces the
scalar inner product of a Hilbert space by an algebra-valued one.
For example, a column $x=(x_i)\in N^k$ has inner product
$\langle x,y\rangle_N=\sum_i x_i^*y_i$ and right action
$(xa)_i=x_i a$. We use the conventions of \cite{Lance}.

\begin{definition}[Hilbert modules and correspondences]\defbookmark\label{def:correspondence}%
A right Hilbert $N$-module $X$ is a right $N$-module with an
$N$-valued inner product, linear in the second variable. It satisfies
$\langle x,ya\rangle=\langle x,y\rangle a$,
$\langle y,x\rangle=\langle x,y\rangle^*$ and
$\langle x,x\rangle\ge0$, with equality only for $x=0$.
The module is complete in the norm $\|x\|=\|\langle x,x\rangle\|^{1/2}$.
A right-linear map $T$ is \emph{adjointable} if there is a map
$T^*$ such that $\langle Tx,y\rangle=\langle x,T^*y\rangle$
for all $x,y$.

An $N$-$N$ \emph{correspondence} is such a module with a left action
of $N$ by a unital $*$-homomorphism into the adjointable operators.
The \emph{regular correspondence} is $N$ with left and right
multiplication and $\langle a,b\rangle=a^*b$.
\end{definition}

We write $\mathcal L_N(X,Y)$ for adjointable right-module maps
from $X$ to $Y$ and $\mathcal L_N(X)$ when $X=Y$.
More generally, an $M$-$N$ correspondence, written
$\vphantom{X}{}_M X_N$, is a right Hilbert $N$-module with a
unital left action $M\to\mathcal L_N(X)$ preserving adjoints.
A bimodule map preserves both actions.
For a projection $p$, the corner $pM_k(N)p$ consists of matrices
$p a p$ and has identity $p$. It acts on the range $pN^k$. In the next definition a frame plays the role of a
basis, except that its vectors may be linearly dependent.

\Needspace{8\baselineskip}
\begin{definition}[Boundary DHR correspondences]\defbookmark\label{def:boundary}%
An $N$-$N$ correspondence $X$ is a \emph{boundary DHR correspondence}
if, for every sufficiently large touching rectangle $K$, there are
finitely many vectors $\xi_1,\ldots,\xi_k\in X$ such that
\begin{equation}
 x=\sum_i\xi_i\langle\xi_i,x\rangle_N\quad(x\in X),\qquad
 d\xi_i=\xi_i d\quad(d\in D_N(K)).
 \label{eq:frame}
\end{equation}
A family satisfying the first identity is a \emph{Parseval frame}.
The objects of
$\bD(N)$ are boundary DHR correspondences. Its morphisms are
adjointable bimodule maps.
\end{definition}

\begin{remark}[Transportability]\label{rem:frames}
The size bounds $w_0,h_0$ may depend on $X$. Once we fix $X$,
these bounds must work everywhere along the boundary. When we
move $K$, we may change the frame and the number of vectors in it. Only the frame vectors have to commute
with the exterior. For a chain, intervals replace rectangles.
See \cite{Jones} and \cite[Defs.~2.11 and 2.19]{JNP}.
\end{remark}

For the rest of this subsection assume weak exterior duality with
bound $s$.
A frame of size $k$ identifies $X$ with a projected column space,
\begin{equation}
 X\simeq pN^k,\qquad x\longmapsto
 (\langle\xi_i,x\rangle)_i,\qquad
 p_{ij}=\langle\xi_i,\xi_j\rangle,\qquad p=p^*=p^2 .
 \label{eq:coordinates}
\end{equation}
Indeed let $A:N^k\to X$ send $v$ to $\sum_i\xi_i v_i$.
Then $A^*x=(\langle\xi_i,x\rangle)_i$, and the frame identity
is $AA^*=1_X$. Thus $A^*$ is an isometry with range projection
$p=A^*A$, and $A$ restricted to $pN^k$ is its inverse.
A module of this form is called \emph{finite projective}. The left action is the matrix
$\rho(a)_{ij}=\langle\xi_i,a\xi_j\rangle$ in $pM_k(N)p$.
For $d\in D_N(K)$ we have $\rho(d)=(d1_k)p=p(d1_k)$.
Take a second correspondence with a frame of size $\ell$ at
the same $K$ and Gram projection $q$. Every right-linear map
$T:pN^k\to qN^\ell$ is a rectangular matrix
satisfying $T=qTp$. Indeed extend the map by zero on $(1-p)N^k$ and
use the images of the coordinate columns as the columns of $T$.
Its adjoint is the matrix adjoint. If $T$
also intertwines the left actions, then $(d1_\ell)T=T(d1_k)$
in frames at $K$. To see why the exterior acts diagonally, compute
$\langle\xi_i,d\xi_j\rangle=\langle\xi_i,\xi_j\rangle d$
and move $d^*$ across the first vector to get
$d\langle\xi_i,\xi_j\rangle$. Thus each entry of $T$ commutes with $D_N(K)$ and
lies in $N(K^{+s})$ by \eqref{eq:dual}. There are only finitely many entries and each belongs to a
fixed finite-dimensional algebra. Thus every Hom space is finite
dimensional. We will also use that right-linear maps from a module
with a finite frame have adjoints. Indeed for a map $L$ out of $X$,
\[
 Lx=\sum_i(L\xi_i)\langle\xi_i,x\rangle_N,\qquad
 L^*y=\sum_i\xi_i\langle L\xi_i,y\rangle_N .
\]

\para{Fusion and exchange}
We compose two correspondences by identifying the right action on
the first with the left action on the second. Start with algebraic
tensors over $\C$, impose $xa\otimes y=x\otimes ay$, and set
\[
 \langle x\otimes y,x'\otimes y'\rangle_N
  =\langle y,\langle x,x'\rangle_N y'\rangle_N .
\]
We quotient by the vectors of norm zero and complete to obtain
the \emph{interior tensor product} $X\otimes_N Y$. The left
action is on $X$, the right action on $Y$. In the finite frame
coordinates $X=pN^k$, the map
$v\otimes y\mapsto(v_i y)_i$ realizes this product inside
$Y^k$, with the displayed inner product. This also shows positivity.
For frames $(\xi_i)$ and $(\eta_j)$, the reconstruction sum for
a pure tensor is
\[
 \sum_{i,j}(\xi_i\otimes\eta_j)
       \langle\eta_j,\langle\xi_i,x\rangle_N y\rangle_N
 =\sum_i \xi_i\otimes\langle\xi_i,x\rangle_N y=x\otimes y .
\]
The first equality uses the frame of $Y$, and the second uses
balancing and the frame of $X$. Continuity gives the identity
on the completion. If both frames are localized in $K$, so is
their product. A bimodule projection sends a frame to a frame
for its range. The minimal projections in the finite-dimensional
endomorphism algebra therefore split each object into a finite sum
of simple objects.
This gives no bound on the number of simple classes.

Choose frames $(\xi_i)$ for $X$ at $J$ and $(\eta_j)$ for $Y$
at $K$, where $J,K$ touch $B$ and $J^{+s}$ lies strictly to the
left of $K^{+s}$. The braiding is determined by
\begin{equation}
 c_{X,Y}(\xi_i\otimes\eta_j)=\eta_j\otimes\xi_i .
 \label{eq:ordered}
\end{equation}
The entries of the Gram matrices $p,q$ lie in $N(J^{+s})$ and
$N(K^{+s})$, respectively. The product frames on the two sides
have the same Gram matrix. Indeed
$\langle\eta_j,p_{ik}\eta_l\rangle_N=q_{jl}p_{ik}$
since $\eta_l$ commutes with $p_{ik}$. The opposite order gives
$p_{ik}q_{jl}$, and the two entries commute by locality. Thus \eqref{eq:ordered}
defines a right-linear unitary even when the frames are redundant.

To change one frame, enclose its old and new windows in a single
rectangle. The transition coefficients commute with the exterior of
this rectangle. By \eqref{eq:dual} they commute with the vectors of
the other frame whenever its window is sufficiently far away. To compare two ordered
pairs, first move the right window beyond both pairs, then move
the left one, then restore the desired right window. This proves
independence. Moving both windows away from a fixed local element
proves left linearity by density. The same argument with the matrix
of an intertwiner gives naturality. The two hexagons agree on three
ordered frames. Reversing the order gives $c_{Y,X}^{-1}$.

\Needspace{6\baselineskip}
\begin{definition}[Modular system]\defbookmark\label{def:modular}%
Write $\W_N=\Wop{N}=\bD(N)$ with the braiding of \eqref{eq:ordered}.
An oriented net $N$ is a \emph{modular system} if it has weak exterior
duality and $\W_N$ is a unitary modular tensor category.
\end{definition}

A bimodule endomorphism of the regular correspondence is determined
by its value at $1$. That value must commute with $N$, and each
central element defines such an endomorphism. Hence
$Z(N)=\End(\one_{\W_N})$, which is $\C$ for a modular system.
In the examples we verify rigidity, nondegeneracy and finiteness
of the set of simple objects up to isomorphism.

\subsection{Which changes of the boundary are allowed?}\label{sec:allowed}
Think of $S$ as the original algebra and $M$ as the larger one.
A conditional expectation $E$ takes an operator of $M$ back to
$S$. For example the normalized partial trace takes
$a\otimes b$ to $a\,\tr(b)/\dim H$ for $b\in\End(H)$, where $\tr$
is the ordinary trace. Complete positivity means that applying
$E$ entry by entry preserves positivity for matrices of every size.
We use Watatani's finite-index condition \cite{Watatani}.
\Needspace{10\baselineskip}
\begin{definition}[Conditional expectation and quasi-basis]\defbookmark\label{def:expectation}%
For a unital inclusion $S\subset M$, a \emph{conditional expectation}
is a unital completely positive map $E:M\to S$ that fixes $S$
and satisfies $E(axb)=aE(x)b$ for $a,b\in S$ and $x\in M$.
It is \emph{faithful} if $E(x^*x)=0$ implies $x=0$.
For faithful $E$, a \emph{finite quasi-basis} is a finite Parseval
frame on $M$ for the inner product $\langle x,y\rangle_S=E(x^*y)$.
\end{definition}

\Needspace{18\baselineskip}
\begin{definition}[Admissible boundary extension]\defbookmark\label{def:admissible}%
An inclusion $S\subset M$ is \emph{admissible} if it satisfies
the following three conditions.
\begin{enumerate}
\setlength{\itemsep}{1pt}\setlength{\parskip}{0pt}
\item $S$ is a local net with weak exterior duality. The algebras
$M(K)$ are unital $C^*$-algebras. Their inclusion maps are
injective unital $*$-homomorphisms satisfying the compatibility
and locality conditions of Definition~\ref{def:net}.
The unital inclusions $S(K)\subseteq M(K)$ respect the net maps.
For $K\subset I$ we require $M(K)=S(K)$.
\item The inclusion of quasilocal algebras is irreducible,
$S'\cap M=\C$.
\item There is a faithful conditional expectation $E:M\to S$.
For this same $E$, every sufficiently large touching rectangle
$K$ admits a finite family $u_i\in M(K)$ such that
\begin{equation}
                  x=\sum_i u_i E(u_i^*x)\qquad(x\in M).
                  \label{eq:qb}
\end{equation}
\end{enumerate}
\end{definition}

\begin{remark}[Support of the quasi-basis]\label{rem:quasibasis}
The vectors $u_i$ belong to one window, but \eqref{eq:qb}
reconstructs every $x\in M$. Taking adjoints also gives
$x=\sum_i E(xu_i)u_i^*$. We do not require $E(M(K))\subseteq S(K)$
or translation symmetry. Lemma~\ref{lem:relative} shows that the
algebras $M(K)$ are finite dimensional and that $M$ has weak
exterior duality. Proposition~\ref{prop:translate} explains when
translations let us start with a single global quasi-basis.
\end{remark}

For two finite matrix algebras the spatial tensor product is
the ordinary matrix tensor product acting on the two spin spaces.
For the quasilocal algebras we complete the algebraic tensor product
in the operator norm on the tensor product of faithful Hilbert
space representations. We write $\otimes_{\min}$ when this norm
needs emphasis.

\Needspace{13\baselineskip}
\begin{definition}[Stacking, reflection and cancellation]\defbookmark\label{def:neutral}%
The \emph{stack} $P\st R$ has local algebras given by the spatial
tensor products $(P\st R)(K)=P(K)\otimes R(K)$. Its inclusion maps
are the tensor products of those of $P$ and $R$. Reflection
by $\vartheta(x,y)=(-x,y)$ sends $R$ to the net
$(\mir R)(K)=R(\vartheta K)$ with the corresponding inclusions.

A net is \emph{neutral} if it has an admissible extension $M$
such that every object of $\bD(M)$ is a finite direct sum of
copies of the regular correspondence. We write
\begin{equation}
 P\sim_{\rm lat} R\quad\Longleftrightarrow\quad
 P\st\mir R\ \text{is neutral}.
 \label{eq:def-lat}
\end{equation}
\end{definition}

The extension may be the identity. Any admissible extension leaves
the interior unchanged, but it may require additional boundary
degrees of freedom (Remark~\ref{rem:resources}).

\Needspace{15\baselineskip}
\subsection{Statement of the main theorem}\label{sec:mainthm}
\noindent\textbf{Main theorem.}
\emph{For modular systems,
\begin{equation}
 P\sim_{\rm lat} R\quad\Longleftrightarrow\quad
 [\W_P]=[\W_R]\quad\text{in }\Wcat.
 \label{eq:mainW}
\end{equation}
Here $\Wcat$ is the categorical Witt group over $\C$.
Stacking makes the quotient by \eqref{eq:def-lat} an abelian group
$\Wlat$. The map
\begin{equation}
             \Wlat\longrightarrow\Wun,\qquad
             [P]_{\rm lat}\longmapsto[\W_P]
             \label{eq:groupiso}
\end{equation}
is a group isomorphism, where $\Wun$ consists of the Witt
classes represented by unitary modular categories. Every class
has a representative obtained by cutting a translation-invariant
plane.}

Section~\ref{sec:proof} combines descent, realization and
stacking to prove the theorem.

%% file: maximal.tex
\subsection{From a spin lattice to its maximal logical net}\label{sec:maximum}

A patch is a finite rectangle unless we specify a different shape.
A \emph{check} is a projection $p$ on finitely many spins. A vector
passes it if $p\psi=\psi$. We write $\supp p$ for the sites on
which $p$ acts nontrivially. Local finiteness means that each
site belongs to only finitely many checks.

\begin{definition}[Constrained lattice and free rims]\defbookmark\label{def:constraints}%
A \emph{constrained lattice} $C$ assigns a nonzero finite-dimensional
Hilbert space $\Hil_v$ to each site $v$ of the oriented half-plane.
Its \emph{hard constraints} are a locally finite family of
self-adjoint projections $p_\alpha$. In the maximum metric their supports satisfy
$\operatorname{diam}(\supp p_\alpha)\le r$ for all $\alpha$ and a
fixed integer $r\ge0$.
For a rectangle $R$ let $\Hil_R=\bigotimes_{v\in R}\Hil_v$ and
$\Sp(R)=\End(\Hil_R)$. Extend operators by the identity on added
sites. The \emph{free-rim code} and its projection on a patch $H$ are
\begin{equation}
 \mathcal G_H=\bigcap_{\supp p_\alpha\subseteq H}\operatorname{ran}p_\alpha
 \subset\Hil_H,\qquad P_H=\operatorname{proj}_{\mathcal G_H}.
 \label{eq:freecode}
\end{equation}
We require $\mathcal G_H\ne0$ for every rectangle $H$.
\end{definition}

In \eqref{eq:freecode}, $\operatorname{ran}$ denotes the image
and $\operatorname{proj}$ the orthogonal projection. Only checks supported entirely in $H$ enter \eqref{eq:freecode}.
The checks need not commute, and the family may be empty.
A Hamiltonian term constrains the code only if we impose it
separately as a check.

\begin{definition}[Maximal logical net]\defbookmark\label{def:maximal}%
Fix a rectangle $R$. A condition on $H$ holds \emph{eventually}
if there is a rectangle $H_0\supseteq R$ such that it holds for
every rectangle $H\supseteq H_0$. The \emph{maximal logical net} is
\begin{align}
 \widehat{\mathfrak M}_C(R)
   &=\{O\in\Sp(R):[O,P_H]=0\text{ eventually}\},\nonumber\\
 \mathcal I_C(R)&=\{O\in\widehat{\mathfrak M}_C(R):
                                 OP_H=0\text{ eventually}\},\nonumber\\
 \mathfrak M_C(R)&=\widehat{\mathfrak M}_C(R)/\mathcal I_C(R).
 \label{eq:maximal}
\end{align}
The inclusion maps extend representatives by the identity.
\end{definition}

The commutator is $[O,P_H]=OP_H-P_HO$. Its vanishing says that
$O$ has no off-diagonal blocks for $\mathcal G_H\oplus\mathcal G_H^\perp$.
We say that $O$ \emph{reduces} the code in this case. Testing
whether $O$ and $O^*$ preserve the code checks the two off-diagonal
blocks separately. A matrix satisfying only $P_HOP_H=0$ could
still take code vectors out of the code.

In \eqref{eq:maximal} we keep the support $R$ fixed as $H$ grows.
Both $O$ and $O^*$ must preserve the code. Two representatives define
the same logical operator if they agree on $\mathcal G_H$ for
every $H$ containing some fixed $H_0$. In \eqref{eq:frame} the
localization window itself moves along the boundary.

To stack $C_1$ and $C_2$ independently, tensor their site spaces.
Each check acts on its own layer and as the identity on the other.

\medskip\noindent\textbf{Maximality, stacking and reflection.}
\emph{Equation~\eqref{eq:maximal} defines a local net with injective
inclusions. It is maximal for the specified supports, code-preservation
and equality rules. It depends only on the locally surviving subspaces defined
below. Products of representatives and reflection give
isomorphisms of nets}
\begin{equation}
 \mathfrak M_{C_1}\st\mathfrak M_{C_2}\ \xrightarrow{\ \sim\ }\
 \mathfrak M_{C_1\st C_2},\qquad
 \mir{\mathfrak M}_C\simeq\mathfrak M_{\mir C}.
 \label{eq:spin-stack}
\end{equation}

\begin{proof}
For any finite list of operators, choose one rectangle containing
all their initial patches $H_0$. On every larger patch the tests
hold simultaneously. Hence the numerator in \eqref{eq:maximal} is a
unital $*$-algebra and the denominator a two-sided $*$-ideal.
Extending an operator by the identity preserves both tests in
both directions, so the inclusions are injective. Operators with
disjoint supports commute. Any rule with the same tests for code
preservation and equality therefore embeds in $\mathfrak M_C$.

\hd{Surviving subspaces}
For a positive matrix, its support \emph{projection} is the
orthogonal projection onto its range. We distinguish this from
the set of sites $\supp p_\alpha$. Write $\operatorname{Tr}_{H\setminus R}$
for the partial trace over the spins outside $R$, and $\bigwedge$
for the projection onto the intersection of the indicated ranges.
For $R\subseteq H$ define
\[
 e_{R,H}=\operatorname{supp}\big(\operatorname{Tr}_{H\setminus R}P_H\big),
 \qquad e_R=\bigwedge_{H\supseteq R}e_{R,H}.
\]
Take an orthonormal basis $(\psi_a)$ of the code and expand
$\psi_a=\sum_b v_{ab}\otimes f_b$ in an orthonormal basis of the
outside spins. Then
\[
 \operatorname{Tr}_{H\setminus R}P_H
       =\sum_{a,b}\ket{v_{ab}}\bra{v_{ab}} .
\]
Its range is exactly the span of the $v_{ab}$. These spans decrease
as $H$ grows because
$\mathcal G_{H'}\subseteq\mathcal G_H\otimes\Hil_{H'\setminus H}$
for $H'\supseteq H$. Choose a patch on which the rank is minimal.
All larger patches have the same range. Every other patch has a
common enlargement with this one, so this range is the intersection.

For any $K\supseteq R$, choose one patch large enough for the
ranges on $K$ and $R$ to have stabilized. Expanding in an outside
basis first for $K$ and then for $R$ gives
$e_R=\operatorname{supp}\operatorname{Tr}_{K\setminus R}e_K$.
In particular $e_K\le e_R\otimes1$, where $p\le q$ for projections
means $\operatorname{ran}p\subseteq\operatorname{ran}q$.

Put $K=R^{+r}$. Then
\begin{equation}
 \widehat{\mathfrak M}_C(R)=\{O\in\Sp(R):[O,e_K]=0\},\qquad
 O\in\mathcal I_C(R)\ \Longleftrightarrow\
 Oe_R=0\quad(O\in\widehat{\mathfrak M}_C(R)).
 \label{eq:surviving}
\end{equation}
Indeed eventual reduction implies commutation with the partial trace
of $P_H$ on any fixed larger window and hence with its support.
Conversely all checks meeting $R$ lie in $K$ and fix $e_K\Hil_K$.
For large $H$, the coefficients of every code vector on $K$ lie in
this subspace. If $O$ reduces $e_K$, both $O$ and $O^*$ preserve
these checks on the vector. The other checks commute with $O$ by
disjointness. Thus the first test is also equivalent to commutation
with $e_L$ for every $L\supseteq R$. The coefficient description
gives the null ideal. The collar bounds the region used
\emph{given} $e_K$. No uniform bound on the patch computing $e_K$
is assumed.

The quotient acts faithfully on $S_R=e_R\Hil_R$. Its image consists
of the matrices in $\End(S_R)$ whose extensions by zero commute
with $e_K$ after padding. Indeed $e_ROe_R$ represents the same
action as $O$ and still commutes with $e_K$. For $R\subseteq L$ the
inclusion restricts the padded representative to $S_L$. Zero
extension itself need not commute with a change of window.

\hd{Coupled operations on an independent stack}
We have $P_H^{(12)}=P_H^{(1)}\otimes P_H^{(2)}$ even for
noncommuting checks within each layer. Indeed the intersection of
$\mathcal G_H^{(1)}\otimes\Hil_H^{(2)}$ and
$\Hil_H^{(1)}\otimes\mathcal G_H^{(2)}$ is
$\mathcal G_H^{(1)}\otimes\mathcal G_H^{(2)}$.
Partial traces on a common stabilizing patch give
$S_R^{(12)}=S_R^{(1)}\otimes S_R^{(2)}$. Thus $[x]\otimes[y]\mapsto[x\otimes y]$
is well defined and injective on the quotient tensor product.

For surjectivity write any joint action on $S_R^{(12)}$ in a minimal
decomposition $O=\sum_{j=1}^d x_j\otimes y_j$. Both families are
linearly independent since a dependence shortens the sum. Extend each matrix by zero on its own factor.
Their sum of products is exactly the zero extension of $O$ and
therefore reduces the joint code eventually. For every sufficiently
large $H$ the map $y\mapsto yP_H^{(2)}$ on $\End(S_R^{(2)})$ is injective,
since $e_{R,H}^{(2)}=e_R^{(2)}$ and the coefficients span $S_R^{(2)}$. The same
holds on the first factor. Projecting the output of $O$ outside
the first code gives
\[
 0=((1-P_H^{(1)})\otimes1)O(P_H^{(1)}\otimes P_H^{(2)})
   =\sum_j(1-P_H^{(1)})x_jP_H^{(1)}\otimes y_jP_H^{(2)} .
\]
For each $j$ choose a linear functional on the second matrix
algebra taking $y_i P_H^{(2)}$ to $\delta_{ij}$. Such functionals
exist by the injectivity just proved. Applying one to the second
factor yields $(1-P_H^{(1)})x_jP_H^{(1)}=0$. Applying the same
argument to $O^*$ gives the other off-diagonal block. Interchange
the layers to get both equations for $y_j$. Thus every $x_j$ and $y_j$
reduces its own codes eventually. This proves surjectivity. The
product map commutes with padding on representatives, hence with
the net inclusions. Both parenthesizations of a triple product send
$[x]\otimes[y]\otimes[z]$ to $[x\otimes y\otimes z]$ under the
canonical regrouping. Reflection reindexes all the tests.
\end{proof}

\begin{remark}[Why stacking requires the quotient]\label{rem:quotient}
Consider two qubits at one site, one in each layer. Constrain
each qubit to $\ket0$. In each layer the operators that commute
with the code projection are diagonal. On the two qubits,
$\ket{10}\bra{01}$ commutes with the joint code projection
$\ket{00}\bra{00}$ even though it is off diagonal. It acts as
zero on the code. Passing to logical actions removes this extra
representative.
\end{remark}

\hd{Comparison with a fixed collar}
Let $N(R)$ use $[O,P_{R^{+r}}]=0$ in place of eventual reduction,
still modulo eventual zero. For $H\supseteq R^{+r}$ a code vector
already satisfies the collar checks. Reduction preserves them,
and all remaining checks miss $R$. This proves isotony by taking
$H=L^{+r}$ for $L\supseteq R$ and gives $N(R)\subseteq M(R)$
for $M=\mathfrak M_C$.

When the checks commute, put $Q=\prod_{\supp p_\alpha\cap R\ne\varnothing}
p_\alpha$. For $O$ representing an element of $M(R)$, the operator $QOQ$
commutes with each check. Those meeting $R$ fix $Q$, while the
rest commute with $O$ and $Q$. On any sufficiently large patch
$H$, both $\psi\in\mathcal G_H$ and $O\psi$ satisfy the checks
in $Q$, so $QOQ\psi=O\psi$. This representative has support in
$R^{+r}$. Hence
\[
 N(R)\subseteq M(R)\subseteq N(R^{+r}),\qquad
 D_M(R^{+r})\subseteq D_N(R)\subseteq D_M(R).
\]
For the left inclusion of exterior algebras, take a rectangle
$T$ disjoint from $R^{+r}$. Then $T^{+r}$ misses $R$, so
$M(T)\subseteq N(T^{+r})\subseteq D_N(R)$. The two nets have the
same quasilocal algebra. If $M$ has weak duality with bound $s$,
an element commuting with $D_N(R)$ commutes with $D_M(R^{+r})$
and hence lies in $M(R^{+(r+s)})\subseteq N(R^{+(2r+s)})$
for every sufficiently large touching $R$. In the reverse
direction $D_N(R)\subseteq D_M(R)$ and $N(R^{+s})\subseteq M(R^{+s})$
give the conclusion with no extra enlargement. A frame for $N$ at $R$ is a frame
for $M$ at $R^{+r}$. To obtain an $M$-frame in a prescribed
touching rectangle, remove $r$ columns on each side and $r$ rows
at the top. If the rectangle is large enough, the remaining
rectangle admits an $N$-frame. In the other direction, an
$M$-frame works for $N$ in the same rectangle. Choosing frames
far apart gives the same braiding in both nets.
Section~\ref{sec:logical} proves equality at the original support
for our disk models.

\Needspace{33\baselineskip}
\hd{The domain of the Witt invariant}
With no constraints, $\mathfrak M_C=\Sp$. We show
$\bD(\Sp)\simeq\Vec$ directly. Take an arbitrary boundary correspondence and choose a touching
window $K$ large enough for one of its frames. Write
$D=D_\Sp(K)$. The exterior contains every one-site matrix algebra
outside $K$. Consequently $\Sp=\Sp(K)\otimes_{\min}D$.
The center of $D$ is scalar. Indeed, approximate a central element
within $\epsilon$ by a matrix on finitely many outside sites.
Averaging over the unitary group of those sites fixes the central
element and replaces the approximant by its normalized trace
times $1$. The distance to scalars is therefore at most $\epsilon$.
Expanding in matrix units on $K$, an element commuting with $D$
has all its coefficients in $Z(D)$. This proves exact duality.

In that frame the Gram projection $p$ commutes with the
diagonal action of $D$. For $a\in\Sp(K)$, $\rho(a)$ commutes
with the compressed exterior action since $a$ commutes with $D$.
As $\rho(a)=p\rho(a)p$, it also commutes with the diagonal action.
Exact duality puts all entries of both $p$ and $\rho(a)$ in
$\Sp(K)$. They give a
unital representation of $\End(\Hil_K)$ on
$p(\C^k\otimes\Hil_K)$. The diagonal matrix units split that space
into equal-dimensional summands, and the off-diagonal units identify
them. The representation is thus a direct sum of copies of $\Hil_K$.
The same change of coordinates intertwines $D$, which acts diagonally.
The two commuting algebras generate $\Sp$, so the correspondence
is a direct sum of copies of the regular one. Its only simple
type is the unit, with scalar endomorphisms and the usual exchange.

\begin{remark}[Failure of modularity]\label{rem:nonmodular}
Suppose adjacent binary spins must agree in the computational
basis. On each connected patch the two constant strings span
the code. An operator on a proper subwindow cannot turn one string
into the other because the strings differ outside its support.
Both diagonal entries can be chosen freely. The same two diagonal entries are retained on every larger
patch. Thus the quasilocal algebra is $\C^2$, with two nonzero
orthogonal central projections. They split the regular
correspondence into two summands.
\end{remark}

For a constrained lattice $C$ whose maximal logical net is modular,
we define its Witt invariant by
\begin{equation}
           C\ \longmapsto\ \mathfrak M_C\ \longmapsto\
             w(C)=[\bD(\mathfrak M_C)] .
 \label{eq:chain}
\end{equation}
Section~\ref{sec:microclass} determines which classes occur and when
two constrained lattices give the same class.

%% file: descent.tex
\section{Descent along a boundary extension}\label{sec:no}
We first show how the support of a quasi-basis controls the
support of other operators. This observation will also let us
compare two extensions in Section~\ref{sec:realize}. Write
\[
 V_{M/S}(K)=M\cap D_S(K)' .
\]
The exterior in this expression belongs to the \emph{smaller} net.

\begin{lemma}[Relative support]\label{lem:relative}
Suppose $S\subset M$ satisfies conditions 1 and 3 of
Definition~\ref{def:admissible}. Let $s$ be a duality bound for $S$.
Then every $M(K)$ is finite dimensional. For every sufficiently
large touching rectangle $K$ we have
\begin{equation}
 M(K)\ \subseteq\ M\cap D_M(K)'\ \subseteq\
 V_{M/S}(K)\ \subseteq\ M(K^{+s}).
 \label{eq:relsupport}
\end{equation}
We also have $E(V_{M/S}(K))\subseteq S(K^{+s})$ for these $K$.
\end{lemma}
\begin{proof}
The first two inclusions follow from locality and
$D_S(K)\subseteq D_M(K)$. For the last one choose a quasi-basis
$u_i$ in $M(K)$. If $x\in V_{M/S}(K)$, both $x$ and $u_i$ commute
with $D_S(K)$. Since $E$ is an $S$-bimodule map, $E(x)$ and $E(u_i^*x)$
also commute with $D_S(K)$. By \eqref{eq:dual},
\[
 x=\sum_i u_i E(u_i^*x)\ \in\ \sum_i u_i S(K^{+s})
       \ \subseteq\ M(K^{+s}).
\]
The middle space is finite dimensional, so $M(K)$ is too. Every
rectangle lies in a sufficiently large touching rectangle, and the
inclusion maps are injective.
\end{proof}
Locality of $M$ is essential in this argument. In the converse
direction in Section~\ref{sec:realize} it has to be proved first.

\subsection{When does finite index suffice?}
\begin{proposition}\label{prop:translate}
Suppose $S\subset M$ satisfies condition 1 of
Definition~\ref{def:admissible}. Assume that $S$ and $M$ have scalar
centers and that the same nonzero horizontal translation preserves
both nets. If a faithful conditional expectation $E:M\to S$ has
a finite quasi-basis in $M$, then $S\subset M$ is admissible.
\end{proposition}
\begin{proof}
\emph{Irreducibility and covariance.}
Let $u_1,\ldots,u_k$ be a quasi-basis for $E$. The element
$z=\sum_i u_i u_i^*$ is central. Indeed for $a\in M$,
\[
 az=\sum_{i,j}u_j E(u_j^*a u_i)u_i^*=za .
\]
The first equality expands $a u_i$, the second expands $u_j^*a$
using the adjoint formula of Remark~\ref{rem:quasibasis}. Thus
$z=\lambda 1$ for a positive scalar $\lambda$. For the row
$U=(u_1,\ldots,u_k)$ we have $\|U\|^2=\|UU^*\|=\lambda$.
Write $x=Uc$ where $c_i=E(u_i^*x)$. Applying $E$ to
$x^*x=\sum_i x^*u_i c_i$ gives $E(x^*x)=c^*c$. Hence
\[
 x^*x\le\lambda E(x^*x),\qquad
 \lambda^{-1/2}\|x\|\le\|E(x^*x)\|^{1/2}\le\|x\|.
\]
This estimate uses only a quasi-basis and a scalar center for $M$.

For $a\in S'\cap M$, bimodularity gives $E(a)\in Z(S)=\C$.
A positive contraction $a$ of norm one satisfies $E(a)\ge1/\lambda$
by the estimate with $x=a^{1/2}$. The sum of pairwise orthogonal
positive contractions has norm at most one. Thus there are at most
$\lambda$ such elements of norm one. Choose such a family of
largest possible size. Each member is a projection. Otherwise
it has two distinct positive spectral values. Applying continuous
functions of norm one supported near these values and equal to one
at their respective values gives two orthogonal positive contractions
in place of one. They are still orthogonal to the rest of the family.
This uses continuous functional calculus, which for matrices
applies a function separately to the eigenvalues.

The projections sum to $1$, since otherwise we could add their
complement. Every corner $p(S'\cap M)p$ is scalar on $p$.
Indeed one can shift and rescale a nonscalar self-adjoint element
there to have two distinct positive spectral values and repeat the
splitting argument. For two projections $p,q$ of the family any
nonzero $x\in p(S'\cap M)q$ can thus be normalized to have
$x^*x=q$ and $xx^*=p$. Every other element $y$ of that corner
equals $x(x^*y)$, a multiple of $x$. There are finitely many
corners of dimension at most one, proving finite dimensionality.

It remains to show that every $a\in S'\cap M$ is scalar.
Let $\tau$ denote the translation. It preserves $S'\cap M$,
whose automorphism group is compact because this algebra is finite
dimensional. Choose a sequence of integers $n_j$ such that the
restrictions of $\tau^{n_j}$ converge and
$k_j=n_{j+1}-n_j\to\infty$. Then $\tau^{k_j}(a)\to a$.
For every local operator $x$, locality and norm approximation
of $a$ give $[\tau^{k_j}(a),x]\to0$. Taking the limit shows
$[a,x]=0$, and local operators are dense in $M$.
Thus $a\in Z(M)=\C$.

Let $E'$ be another conditional expectation onto $S$. Apply it
to the expansion of $x$ in \eqref{eq:qb}. Right $S$-linearity
and then left $S$-linearity of $E$ give
\[
 E'(x)=\sum_i E'(u_i)E(u_i^*x)=E(hx),\qquad
 h=\sum_i E'(u_i)u_i^* .
\] For $a\in S$, bimodularity gives $E((ha-ah)x)=0$ for all $x$.
Taking $x=(ha-ah)^*$ and using faithfulness shows $h\in S'\cap M$.
It is scalar, and $E'(1)=1$ forces $h=1$. The translate of $E$
is also an expectation, so uniqueness proves covariance.

\emph{Localized quasi-bases.}
Choose local approximations $b_i$ to the quasi-basis elements $u_i$
in one touching rectangle $K$. Enlarge $K$ if needed so that the
duality estimate holds there with bound $s$. On the Hilbert
$S$-module $M$ with
inner product $E(x^*y)$, consider the map $T:S^k\to M$ given by
$T((a_i))=\sum_i b_i a_i$. For $T_0((a_i))=\sum_i u_i a_i$ we have $T_0T_0^*=1$.
The estimate $\|T-T_0\|\le\sum_i\|b_i-u_i\|_M$ follows from
$\|E(x^*x)\|^{1/2}\le\|x\|_M$ and $\|a_i\|\le\|(a_i)\|$.
Thus we can make $TT^*$ as close to $1$ as we wish. In particular we
can choose the $b_i$ so that $TT^*$ is invertible.
The Gram matrix $G=T^*T$ has the same nonzero spectrum as $TT^*$,
so its positive spectrum is bounded away from zero. Every entry
$E(b_i^*b_j)$ commutes with $D_S(K)$, hence lies in $S(K^{+s})$.
For $g(0)=0$ and $g(t)=t^{-1/2}$ on the nonzero spectrum, the
columns of $Tg(G)$ are an exact quasi-basis in $M(K^{+s})$. Indeed $(TT^*)Tg(G)^2T^*=T Gg(G)^2T^*=TT^*$,
since $Gg(G)^2$ is the projection onto the positive spectrum of
$G$ and $T$ kills its kernel. Cancel the invertible $TT^*$ to
obtain $Tg(G)^2T^*=1$.
Let $p>0$ be the number of sites shifted by the given translation.
Write $w,h$ for the width and height of $K^{+s}$. Any touching rectangle of width
at least $w+p-1$ and height at least $h$ contains a translate of
$K^{+s}$ by a multiple of $p$. Covariance of $E$ makes the translated
family a quasi-basis for the same expectation.
\end{proof}

\subsection{Why do local modules describe the extension?}
Multiplication is a morphism $\mu:Q\otimes_S Q\to Q$ and the unit
is $\eta:S\to Q$. A bimodule section of $\mu$ is a map
$\delta:Q\to Q\otimes_S Q$ that respects both $Q$ actions and
satisfies $\mu\delta=1_Q$. A right module has a unital associative
action $r:Y\otimes_S Q\to Y$. Its morphisms intertwine this action.
We use $\simeq_{\rm br}$ for braided tensor equivalence.

\Needspace{15\baselineskip}
\begin{definition}[Q-systems and local modules]\defbookmark\label{def:qsystem}%
Let $(Q,\mu,\eta)$ be an algebra in $\W_S$.
It is \emph{connected} if $\Hom(\one,Q)=\C\eta$,
\emph{commutative} if $\mu c_{Q,Q}=\mu$, and \emph{separable}
if $\mu$ has a $Q$-bimodule section.
We call $(Q,\mu,\eta)$ a \emph{$Q$-system} if
$\eta^*\eta=1$, $\mu\mu^*=\lambda 1_Q$ for some $\lambda>0$,
and
\[
 (\mu\otimes1)(1\otimes\mu^*)=\mu^*\mu
       =(1\otimes\mu)(\mu^*\otimes1).
\]
For commutative $Q$, a right module $(Y,r)$ is \emph{local}
if $r c_{Q,Y}=r c_{Y,Q}^{-1}$. We denote the category of local
right modules by $(\W_S)^0_Q$.
\end{definition}

This is the special $C^*$-Frobenius normalization with isometric unit.
We compare these modules first as a linear category, and specify
the unitary models and their tensor product in the proof.

\medskip\noindent\textbf{Theorem 1 (descent).}
Let $S\subset M$ be an admissible extension with expectation $E$.
Equip $Q={}_S M_S$ with the inner product $\langle x,y\rangle=E(x^*y)$.
Multiplication and the unit of $M$ make $Q$ a connected commutative
$Q$-system in $\W_S$. There is a braided equivalence
\begin{equation}
                 \W_M\simeq_{\rm br}(\W_S)^0_Q .
 \label{eq:extension}
\end{equation}
If $\W_S$ is unitary modular, then $\W_M$ is unitary modular and
$[\W_M]=[\W_S]$.

\begin{proof}
Use \eqref{eq:qb} in each sufficiently large touching rectangle. Its vectors commute with $D_S(K)$ by locality. The initial index estimate in Proposition~\ref{prop:translate} gives norm equivalence and $\sum_i u_i u_i^*=\lambda1$ without using translation, since irreducibility implies scalar centers. Thus $Q\in\W_S$. We give the Hilbert module details of descent to keep track of the two parts of the exterior.
\emph{The algebra.}
Inclusion $\eta$ and multiplication $\mu$ obey
\begin{equation}
 \eta^*=E,\qquad
 \mu^*x=\sum_i u_i\otimes u_i^*x,\qquad
 \mu\mu^*=\lambda1_Q .
\end{equation}
For the middle identity, pairing the proposed $\mu^*x$ against
$a\otimes b$ gives
$\sum_i E(b^*E(a^*u_i)u_i^*x)=E(b^*a^*x)$.
The formula defines an adjointable map by the finite frame
description. Right $M$-linearity is immediate. For left linearity,
move the coefficients in $S$ across the tensor product,
\[
 \sum_i au_i\otimes u_i^*
 =\sum_{j,i}u_j\otimes E(u_j^*au_i)u_i^*
 =\sum_j u_j\otimes u_j^*a .
\]
These two linearity identities are the Frobenius equations. Thus $\lambda^{-1}\mu^*$ is a
bimodule section. Connectedness is $S'\cap M=\C$. For two
quasi-bases $u_i,v_j$ in separate windows, ordered from left to
right, $\mu c_{Q,Q}(u_i\otimes v_j)=v_j u_i=u_i v_j$.
These tensors span as a right module. This proves commutativity.

\medskip\noindent\textbf{Descent and reconstruction of the Hilbert module}\par

\emph{Which modules are compared.}
Use unital associative algebraic right actions $r:Y\otimes_S Q\to Y$
by morphisms of $\W_S$. Locality means that the two left actions
induced by exchange coincide,
\begin{equation}
        L=r c_{Q,Y}=r c_{Y,Q}^{-1}.
 \label{eq:locality}
\end{equation}
Commutativity of $Q$, naturality and the hexagons give
$L(ab,y)=L(a,L(b,y))$ and $L(a,yb)=L(a,y)b$.
Concretely one slides the two copies of $Q$ across $Y$ in order,
then uses $r(r\otimes1)=r(1\otimes\mu)$ and $\mu c_{Q,Q}=\mu$.
Restriction to the unit inclusion $S\to Q$ recovers the original
left $S$ action. The adjoint of a morphism of underlying $S$ correspondences need
not preserve an algebraic $Q$ action. We therefore recover the
Hilbert module structure explicitly.

To see why the Hilbert structure requires care, present the regular module with
$r_T=T\mu(T^{-1}\otimes1)$, where
$T=1+(t-1)\eta\eta^*$ and $t>0$. It is isomorphic to the regular
local module. Yet
$\eta^* r_T r_T^*\eta=1+t^2(\lambda-1)$ since
$(\eta^*\otimes 1)\mu^*\eta=\eta$.
For $\lambda>1$ and $t\ne1$ the putative normalization
$r_T r_T^*=\lambda1$ fails in the original metric.

\emph{Restriction.}
For $X\in\W_M$ put $UX={}_S X_S$ with inner product
$E(\langle-,-\rangle_M)$. A local $M$ frame $x_j$ and a localized quasi-basis $u_i$ in the same window give the $S$ frame $x_j u_i$.
The frame identities show $UX\in\W_S$. Both $x_j$ and $u_i$ commute with the $S$ exterior, and expanding each coefficient $\langle x_j,x\rangle_M$ by \eqref{eq:qb} gives the frame equation. Right multiplication by $M$
is a morphism $r$ with
$r^*x=\sum_i xu_i\otimes u_i^*$ by the quasi-basis formula.
For a fixed local $a\in M$, place the frame of $UX$ far to its
right. Expand $a$ in a local quasi-basis $v_k$ close to its support.
The coefficients $E(v_k^*a)$ lie in a bounded enlargement by
weak duality and pass the distant frame. On a frame vector $e$
this gives $r c_{Q,UX}(a\otimes e)=e a=a e$.
For fixed $a$, the map $y\mapsto r c_{Q,UX}(a\otimes y)$
and the given left multiplication are right $S$ linear, so they
agree on all vectors. This argument uses $ea=ae$ only on the
distant generators. Density gives the assertion for general $a$.
Moving the frame to the
other side gives the second equality in Eq.~\eqref{eq:locality}.
A morphism preserving $r$ also preserves $L$ by naturality.
Conversely a bounded bimodule map between the resulting finite projective right $M$-modules is adjointable by their finite frames. Its $M$-adjoint remains the adjoint after applying $E$. This proves full faithfulness on the restricted objects.

\emph{An $M$-valued inner product from an algebraic action.}
Start instead with a local algebraic right module $(Y,r)$.
Write $ya=r(y\otimes a)$ for $a\in M$. The separability section
gives
\begin{equation}
 j(y)=\lambda^{-1}\sum_i yu_i\otimes u_i^*
      \in Y\otimes_S M,\qquad rj=1_Y,\qquad j(ya)=j(y)a .
 \label{eq:module-section}
\end{equation}
The identity $rj=1$ follows by multiplying the two factors
$u_i,u_i^*$ and summing. Right $M$-linearity of $j$ follows
from $\sum_i au_i\otimes u_i^*=\sum_i u_i\otimes u_i^*a$
proved above. Here the free module uses the inner product $\langle y\otimes a,z\otimes b\rangle_M=a^*\langle y,z\rangle_S b$.
With that inner product composed with $E$ it is $Y\otimes_S Q$.
The two norms are equivalent by the index bound applied to the $M$-valued squared norm. Thus $j,r$
are bounded for the free module norm as well. The range of the
right $M$-linear idempotent $jr$ is closed and finite projective.
The free extension of a finite frame identifies the ambient
module with a corner of $M^k$, where an idempotent $f$ has the same range as an orthogonal
projection. Set $A=f^*f+(1-f)^*(1-f)$ in the corner. Then
$2A-1=(2f-1)^*(2f-1)\ge0$, so $A$ is invertible. From $f^2=f$
we obtain $Af=f^*f$. Thus $p=fA^{-1}f^*$ is self-adjoint,
has image in the range of $f$ and satisfies $pf=f$. It is the
orthogonal projection onto that range. Transfer this $M$-valued inner product
along $j$. Its restriction via $E$ is
$\langle y,Gz\rangle_S$ with $G=j^*j$ computed in $\W_S$.
Since $rj=1$, we have $1=j^*r^*rj\le\|r\|^2G$ on every nonzero module. Hence $G$ is positive and invertible. In particular the
new underlying $S$ correspondence is isomorphic to the old one.
A localized $S$ frame for the old metric becomes one for the
new metric by applying $G^{-1/2}$, which commutes with both
$S$ actions. The identity on the vectors intertwines the right
actions and is adjointable over $S$ in both directions.

\emph{The left action is a star representation.}
The map $a\mapsto L(a,-)$ is bounded in $a$ since $r$ and the
braiding are bounded, $\|a\|_Q\le\|a\|_M$, and the norms just
used are equivalent. Its values are right $M$ linear. Use a
localized $S$ frame $e_j$ for the new metric and a quasi-basis
$u_i$ in the same window $K_0$. Then
\begin{align}
 \langle e_j,e_k\rangle_M
   &=\sum_i\langle e_j,e_k u_i\rangle_S\,u_i^*,
       \label{eq:gram-local}\\
 \sum_j e_j\langle e_j,y\rangle_M
   &=\sum_{i,j} e_j\langle e_j,yu_i\rangle_S\,u_i^*
     =\lambda y .\label{eq:renormalize}
\end{align}
For \eqref{eq:gram-local} expand $\langle e_j,e_k\rangle_M$
by the adjoint quasi-basis formula, using
$E(\langle e_j,e_k\rangle_M u_i)=\langle e_j,e_k u_i\rangle_S$.
For \eqref{eq:renormalize}, sum over $j$ first. The $S$-frame
identity gives $yu_i$, and $\sum_i u_i u_i^*=\lambda 1$ finishes
the calculation.
Each coefficient in Eq.~\eqref{eq:gram-local} commutes with
$D_S(K_0)$, so the Gram entries lie in $M(K_0^{+s})$.
For local $a$ put $K_0$ sufficiently far to one side. The identity between metrics intertwines the right
module actions, hence also $L$ by naturality of exchange. The same
quasi-basis expansion used for restriction now gives
$L(a,e_j)=e_j a$ and $L(a^*,e_j)=e_j a^*$.
Since the Gram entries commute with $a$,
\[
 \langle L(a,e_j),e_k\rangle_M
 =a^*\langle e_j,e_k\rangle_M
 =\langle e_j,L(a^*,e_k)\rangle_M .
\]
By Eq.~\eqref{eq:renormalize} the $e_j$ generate over $M$.
Right linearity and norm density prove the adjoint identity
on the entire module. This step is needed because agreement on
an $S$ frame alone does not check the $M$-valued adjoint.

\emph{Testing the full half-plane exterior.}
Equation~\eqref{eq:renormalize} gives the $M$ frame
$e_j/\sqrt\lambda$. Choose an integer $b>2s+1$, where $s$ is the duality bound for
$S$. Remove $b$ columns on each side of the desired touching
rectangle $K$ to obtain $K_0$. The common width threshold for
both frames and the duality estimate increases by $2b$. The
height threshold stays the same. For a disjoint rectangle $T$
there are two cases.
\begin{enumerate}
 \item For an interior $T$, $M(T)=S(T)$. The original exterior
 condition already holds. This includes the region directly
 above $K$ even with complete horizontal overlap.
 \item A touching $T$ lies to the left or right of $K$.
 Enlarge $T$ outward and upward on that side to fit a quasi-basis.
 The coefficients of $a\in M(T)$ stay away from $K_0$ by
 Eq.~\eqref{eq:dual}. The appropriate side of
 Eq.~\eqref{eq:locality} gives $L(a,e_j)=e_j a$.
\end{enumerate}
Consequently the reconstructed module lies in $\W_M$. Restricting
it returns the given local module up to the isomorphism above.
This proves essential surjectivity without an a priori unitary
normalization of $r$. One can use the resulting unitary models
of the local modules throughout~\cite{CHJP,EJ}.

\emph{Tensor product and exchange.}
For $X,Y\in\W_M$ the balancing map $q:UX\otimes_S UY\to
U(X\otimes_M Y)$ satisfies
\[
 q^*(x\otimes_M y)=\sum_i xu_i\otimes_S u_i^*y,\qquad
 qq^*=\lambda1 .
\]
Indeed, the displayed candidate for $q^*$ respects $M$-balancing
by bimodularity of $\mu^*$. Its inner product with $x'\otimes y'$
is $E(\langle y',\langle x',x\rangle_M y\rangle_M)$ by the second
quasi-basis identity. Its squared norm on any finite sum of
elementary tensors is therefore $\lambda$ times the squared norm
of that sum in $U(X\otimes_M Y)$, by $\sum_i u_i u_i^*=\lambda1$.
It extends to the completion and its adjoint is $q$. The projection $q^*q/\lambda$ inserts
the separability section between the two actions. On its image
$q/\sqrt\lambda$ is unitary. The quotient by balancing is its image, since inserting the section changes a tensor by balancing relations and kills their span. Both triple composites give the
same balanced tensor with coefficient $\lambda^{-1}$.
Use the module actions divided by $\sqrt\lambda$ on the balanced
summands for the unit constraints. Equivalently, keep the ordinary algebraic quotient maps and the ordinary unit actions before passing to the normalized projection model. For distant ordered windows
the lifted frames are $x_i u_j$ and $y_k v_l$. They are also
exterior central over $M$ there. The $M$ exchange flips such
vectors by expansion in a local $M$ frame and weak duality,
so it agrees after balancing with the $S$ exchange. Explicitly, for the unnormalized quotient one has $q_{Y,X}c_{UX,UY}=U(c_{X,Y})q_{X,Y}$ on the product frame, and hence everywhere. This proves
Eq.~\eqref{eq:extension}. For modular $\W_S$ the Witt claim
follows from Ref.~\cite{DMNO}, Proposition~5.4, and equality of
multiplicative central charges from Lemma~5.27.
\end{proof}

%% file: realization.tex
\section{Realization on touching rectangles}\label{sec:realize}
Given a $Q$-system, we first construct the algebra of new operations.
We must then decide which operations belong to each window. If we
included every operator commuting with the old exterior, we would
have to show that the resulting algebras commute for adjacent
windows. Weak exterior duality controls supports only up to a fixed
distance. We therefore keep the old operations on the whole window
and place the new generators in a smaller rectangle with the same
bottom edge.

\begin{proposition}\label{prop:real}
Let $S$ be a local net with weak exterior duality. For every
connected commutative $Q$-system in $\W_S$ there is an admissible
extension of $S$ that realizes it and agrees with $S$ in the interior.
If $S$ is modular, the same conclusion holds for every connected
commutative separable algebra up to algebra isomorphism.
\end{proposition}
\begin{proof}
For the second assertion, the input algebra need not come with
a Frobenius structure compatible with the adjoint.
By \cite[Theorem~4.13]{GYZ}, it is isomorphic as an algebra to
a $Q$-system in the same unitary fusion category. Transport the multiplication and unit across the algebra isomorphism. Commutativity survives by naturality. Since the tensor unit of a fusion category is simple, $\eta^*\eta$ is scalar. Rescaling the unit and multiplication reciprocally gives an isomorphic algebra with $\eta^*\eta=1$. In the first assertion we start with this normalization. Write $(Q,m,\eta)$ for the resulting special $C^*$-Frobenius algebra, $e=\eta(1)$ and $m m^*=\lambda1$. We use the regular representation of the $Q$-system~\cite{CHJP}. We give the construction because its window support is part of the assertion.

\hd{The extension as an algebra}
We build the extension on the right Hilbert $S$-module $Q_S$.
For each vector $x\in Q$, define
\[
 T_x:Q_S\longrightarrow Q\otimes_S Q,\quad y\longmapsto x\otimes_S y,
 \qquad \Qreg_x=mT_x:Q_S\longrightarrow Q_S .
\]
Thus $\Qreg_x$ multiplies on the left by $x$. Here $T_x$ is a right module map. Its adjoint sends $y\otimes z$ to $\langle x,y\rangle_S z$. Thus $\Qreg_x$ is adjointable on $Q_S$, $\Qreg_x e=x$, and
\[
 \|x\|\le \|\Qreg_x\|\le \|m\|\,\|x\|.
\]
Indeed $\langle e,e\rangle_S=1$, so evaluation on $e$ gives the
lower bound. The upper bound follows from $\|T_x\|\le\|x\|$.
Associativity gives $\Qreg_x\Qreg_y=\Qreg_{m(x\otimes y)}$. For $x^\#=T_x^*m^*e$, the Frobenius identity gives
\[
 m^*y=(1\otimes m)(m^*e\otimes y),\qquad
 \Qreg_x^*y=T_x^*m^*y=m(x^\#\otimes y).
\]
In the last step $T_x^*(1\otimes m)=m(T_x^*\otimes1)$
by left $S$-linearity of $m$. The norm bounds above make the image
closed since $Q_S$ is complete. Consequently $M=\{\Qreg_x:x\in Q\}$ is a unital $C^*$-algebra. Identify its elements with $x$ and $S$ with $\eta(S)$. In fact $\Qreg_{\eta(a)}$ is the given left $*$-action of $a$, and $\Qreg_{\eta(a)}e=\eta(a)$ proves faithfulness. Right multiplication by $\eta(a)$ is the given right action. The map
\[
 E(x)=\langle e,\Qreg_x e\rangle_S,\qquad
 E(x^\# y)=\langle x,y\rangle_S
\]
is compression $\eta^*\Qreg_x\eta$ (viewed as an operator on
$S_S$), so is unital and completely positive. It fixes $S$ and
is bimodular because $\eta$ intertwines the $S$ actions. The
second identity gives faithfulness. Connectedness gives $S'\cap M=\Hom_{S|S}(S,Q)=\C$ by evaluating a bimodule map at $1$. Every finite Parseval frame for $Q_S$ satisfies \eqref{eq:qb}.

\hd{Support of the new elements}
We now write $x^*$ for $x^\#$ under the identification with $M$.
For a touching rectangle $J$ put $V(J)=V_{M/S}(J)=M\cap D_S(J)'$.
This space is closed under the adjoint just constructed. Write
$s$ for a duality bound of $S$. Choose $w_0,h_0$ large enough
that whenever $J$ has width at least $w_0$ and height at least
$h_0$, weak duality holds at $J$ and $Q$ has a frame $(v_i)$
there. For such $J$,
\begin{equation}
 x\in V(J)\quad\Longrightarrow\quad
 x=\sum_i v_i E(v_i^*x),\qquad E(v_i^*x)\in S(J^{+s}),
 \label{eq:margin}
\end{equation}
because $E$ is an $S$-bimodule map and $v_i^*x$ commutes with
$D_S(J)$. The right side of \eqref{eq:margin} lies in the
finite-dimensional space $\sum_i v_i S(J^{+s})$.
A smaller rectangle lies in one satisfying the same bounds, so
$V(J)$ is finite dimensional for every touching rectangle.

Let $J,L$ both meet the bounds and suppose $J^{+s}$ and $L^{+s}$
are disjoint. Write $v_i,w_j$ for their frames, with $J$ to the left.
The two equations $mc_{Q,Q}=m$ and \eqref{eq:ordered} give
\[
 v_iw_j=m(v_i\otimes w_j)
       =m c_{Q,Q}(v_i\otimes w_j)=m(w_j\otimes v_i)=w_jv_i.
\] Each coefficient in \eqref{eq:margin}
commutes with the other frame and its coefficients. Thus
$[V(J),V(L)]=0$. To use this argument for adjacent windows, we
leave a margin inside each one.

\hd{The net}
Fix an integer $b>s+1$. For a touching rectangle $K$, remove
$b$ columns from each side and $b$ rows from the top. The remaining
rectangle $K^-$ still meets $B$ unless it is empty.
We say that $K^-$ meets the bounds if its width is at least $w_0$
and its height at least $h_0$. If $K=[a,d]_{\Z}\times[0,h-1]_{\Z}$, then
$K^-=[a+b,d-b]_{\Z}\times[0,h-1-b]_{\Z}$, with empty intervals
allowed. In particular $(J^{+b})^-=J$ for any touching $J$.
Using $C^*(U,V)$ for the algebra generated by $U$ and $V$ in $M$,
define the net as in Fig.~\ref{fig:cores}.
\begin{equation}
 M(K)=
 \begin{cases}
 C^*(S(K),V(K^-)), & K\text{ touches }B\text{ and }K^-\text{ meets the bounds},\\
 S(K), &\text{otherwise}.
 \end{cases}
 \label{eq:realwindows}
\end{equation}
\begin{figure}[tb]
\centering
\begin{tikzpicture}[x=1.01cm,y=.91cm,font=\small]
 \fill[netblue!5] (0,0)rectangle(6,2.55);
 \fill[netblue!5] (6,0)rectangle(11,2.55);
 \draw[ink,line width=.6pt] (0,0)rectangle(6,2.55) (6,0)rectangle(11,2.55);
 \draw[draw=netred,fill=netred!9,line width=.7pt] (.85,0)rectangle(5.15,1.65);
 \draw[draw=netred,fill=netred!9,line width=.7pt] (6.85,0)rectangle(10.15,1.65);
 \draw[ink,densely dashed] (1.9,2.78)rectangle(4.1,3.42);
 \node at (3,3.1){$S(T)=M(T)$};
 \node[netblue] at (1.07,2.13){$S(K)$};
 \node[netblue] at (8.50,2.13){$S(H)$};
 \node[netred] at (3,.8){$V_{M/S}(K^-)$};
 \node[netred] at (8.5,.8){$V_{M/S}(H^-)$};
 \draw[<->,>=Latex] (5.15,1.13)--node[above,font=\footnotesize]{$b$}(6,1.13);
 \draw[<->,>=Latex] (6,1.13)--node[above,font=\footnotesize]{$b$}(6.85,1.13);
 \draw[<->,>=Latex] (4.5,1.65)--node[right,font=\footnotesize]{$b$}(4.5,2.55);
 \draw[line width=1.15pt](-.4,0)--(11.4,0)node[right]{$B$};
\end{tikzpicture}
\caption{Local extension at the physical bottom $B$. The old operations
fill both adjacent windows $K,H$. Removing a margin of $b$ sites
on the left, right and top gives the red rectangles $K^-,H^-$.
New generators commute with the old exterior of their respective
red rectangles. The horizontal gap between the red regions is $2b$. An interior test
window $T$ directly above $K$ retains its old algebra.}
\label{fig:cores}
\end{figure}
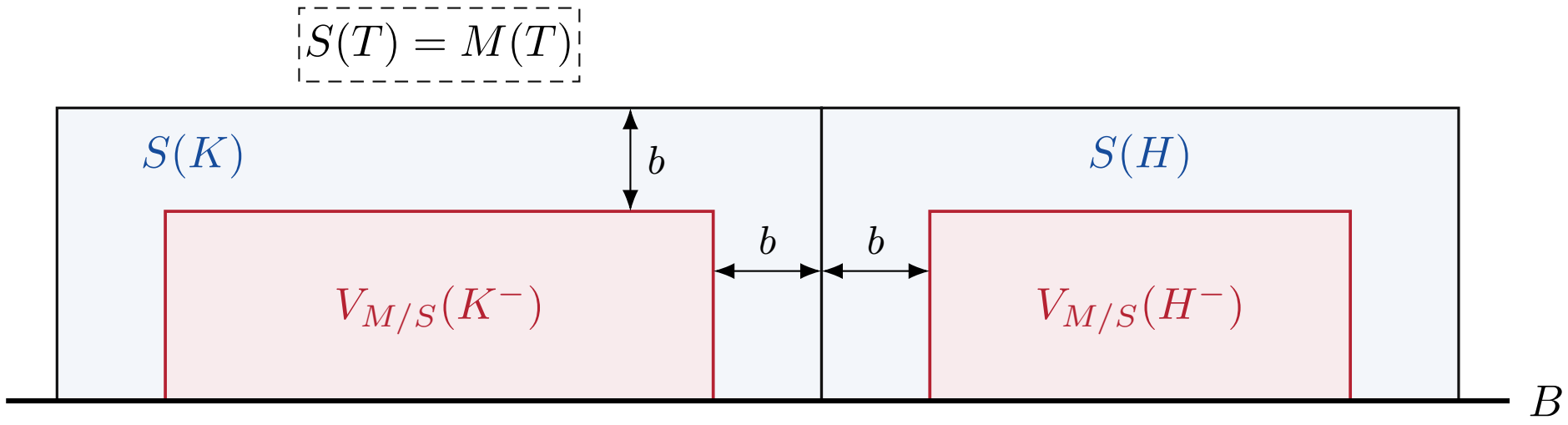
If $K\subseteq H$ and $K^-$ meets the size bounds, then
$K^-\subseteq H^-$ and $H^-$ meets them too. Since $V(J)\subseteq
V(L)$ whenever $J\subseteq L$, this proves isotony. For a touching
rectangle $K$, both generating algebras lie in $V(K)$. Thus
$M(K)$ is finite dimensional.

For disjoint $K,H$ the old generators commute by locality in $S$.
An old generator in $S(H)$ commutes with $V(K^-)$ since
$H\cap K^-=\varnothing$. This also covers interior $H$ directly
above $K$. For two new generators, both windows touch the bottom
and are horizontally disjoint. The $s$-neighborhoods of $K^-$ and $H^-$
are still disjoint, even if the windows are adjacent. The preceding
calculation applies. This proves locality in all cases, including
windows in which we add no generators.

For every touching rectangle $K$ of width at least $w_0+2b$ and
height at least $h_0+b$, the algebra $V(K^-)$ contains a frame.
By the formula for $E$, this frame is a quasi-basis for all of $M$.
Fix one such frame. Approximating its finitely many expansion
coefficients in $S$ by local operators shows that
$\overline{\bigcup_K M(K)}=M$. The norm here is the algebra norm,
by the two norm bounds on $\Qreg$. Finally,
\[
 M\cap D_M(K)'\subseteq V(K)\subseteq M(K^{+b})
\]
whenever $K$ meets the original bounds, since $(K^{+b})^-=K$.
Lemma~\ref{lem:relative} then gives the sharper bound $s$
for all sufficiently large touching rectangles. This proves admissibility. The isomorphism
$x\mapsto\Qreg_x$ recovers the unit, multiplication and $S$-valued
inner product of the initial $Q$-system.
\end{proof}

\begin{remark}[Choice of buffer]\label{rem:buffer}
The buffer limits where the new generators can act inside a
touching rectangle. It leaves every interior algebra unchanged.
The construction gives an abstract extension. Realizing its
operators on prescribed spins or extending a given translation
action would require a separate argument.
\end{remark}

\subsection{How much of the extension is determined?}
\Needspace{7\baselineskip}
\begin{definition}[Equivalence over the subnet]\defbookmark\label{def:extension}%
Two extensions $S\subset M_1$ and $S\subset M_2$ are
\emph{equivalent over $S$} if there is a $*$-isomorphism
$\alpha:M_1\to M_2$ fixing $S$ pointwise and a constant $c\ge0$
such that, for every rectangle $K$,
$\alpha(M_1(K))\subseteq M_2(K^{+c})$ and
$\alpha^{-1}(M_2(K))\subseteq M_1(K^{+c})$.
\end{definition}

We call this control of support in both directions \emph{bounded
spread}. For the corresponding convention on chains, see
\cite[Remark~3.10]{EJ}.

\begin{lemma}\label{lem:extensioniso}
Let $M_1,M_2$ be admissible extensions of $S$. Unitary isomorphisms
between their $Q$-systems correspond bijectively to $*$-isomorphisms
$M_1\to M_2$ that fix $S$ pointwise. Every such $*$-isomorphism has
bounded spread in both directions.
\end{lemma}
\begin{proof}
A $*$-isomorphism over $S$ preserves the expectations by the
uniqueness argument of Proposition~\ref{prop:translate}, which
uses only irreducibility and a quasi-basis. Hence it gives a
unitary of correspondences preserving multiplication and unit.
Conversely a unitary algebra map $U$ intertwines the left regular
representations, $U\Qreg_xU^*=\Qreg_{Ux}$. Taking adjoints proves
$U(x^*)=(Ux)^*$ by faithfulness. The unit map fixes $S$. These
constructions are inverse.

Such a map carries $V_{M_1/S}(K)$ exactly onto $V_{M_2/S}(K)$.
Equation~\eqref{eq:relsupport} gives bounded spread for large
touching $K$ in either direction. Smaller touching rectangles
fit in eligible ones by a uniform further enlargement. On every
interior rectangle the map is the identity.
\end{proof}

\begin{lemma}[Removing a choice of metric]\label{lem:polar}
Every algebra isomorphism between the normalized $Q$-systems of
two admissible extensions is unitary. Thus the isomorphism class
of the algebra determines the equivalence class of the extension
over $S$.
\end{lemma}
\begin{proof}
This is a case of \cite[Thm.~3.9]{CGGH}, where connected is
called haploid. We give a short proof with the quasi-basis.
Let $T:Q_1\to Q_2$ be an invertible algebra morphism preserving
units. With the algebra realizations above, $T$ is multiplicative
and fixes $S$. Connectedness and adjoints give
$\Hom(Q_1,\one)=\C E_1$, so $E_2 T=E_1$ by evaluation at the unit.
Define $T^\natural(x)=T(x^*)^*$. This is another $S$-bimodule
algebra isomorphism, adjointable by finite projectivity. We have
\[
 \langle T^\natural x,Ty\rangle_{S}
       =E_2(T(x^*y))=E_1(x^*y)=\langle x,y\rangle_S .
\]
Consequently $T^*=(T^\natural)^{-1}$, where $T^*$ is the Hilbert
module adjoint. In particular $H=T^*T$ is simultaneously a
positive invertible operator and an algebra automorphism.
It belongs to the finite-dimensional endomorphism algebra of
$Q_1$. If $Hx=ax$ and $Hy=by$, then $H(xy)=ab\,xy$. By the
finite spectral decomposition, $\delta=\log H$ is a derivation on
$M_1$ and vanishes on $S$. Indeed, on products of eigenvectors
the Leibniz rule is $\log(ab)=\log a+\log b$.

Let $\lambda$ be the index of the first inclusion. The element
$\lambda^{-1}\sum_i u_i\otimes u_i^*$ commutes with $M_1$ by
the bimodularity of $\mu^*$ and multiplies to $1$. Apply
$x\otimes y\mapsto\delta(x)y$ to this commutation identity.
The map is $S$-balanced since $\delta|_S=0$. More explicitly, the two sides give
\[
 \lambda^{-1}\sum_i\delta(xu_i)u_i^*
   =\lambda^{-1}\sum_i\delta(u_i)u_i^*x .
\]
With $h=\lambda^{-1}\sum_i\delta(u_i)u_i^*$ the Leibniz rule
reduces this to $\delta(x)+xh=hx$. Taking $x\in S$ gives $h\in S'\cap M_1=\C$ and $\delta=0$.
Hence $T^*T=1$, as claimed. Lemma~\ref{lem:extensioniso} finishes
the comparison.
\end{proof}

\hd{Classification of extensions}
For modular $S$, Theorem~1, Proposition~\ref{prop:real} and
Lemma~\ref{lem:polar} give a bijection
\begin{equation}
 \left\{\begin{array}{c}
  \text{admissible extensions of }S\\
  \text{up to equivalence over }S
 \end{array}\right\}
 \ \longleftrightarrow\
 \left\{\begin{array}{c}
  \text{connected commutative separable}\\
  \text{algebras in }\W_S\text{ up to isomorphism}
 \end{array}\right\}.
 \label{eq:classifyextensions}
\end{equation}
The forward map remembers multiplication and the distinguished
copy of $S$. The inverse uses the regular representation followed
by \eqref{eq:realwindows}. Choices of unitarization and of the
margin do not affect the resulting class. Knowledge of the
underlying object alone omits the multiplication.

%% file: group.tex
\section{Stacking and the group theorem}\label{sec:group}

\subsection{Can stacking produce new simple sectors?}
An operation localized for each of two independent systems is
localized for their stack. The converse is less immediate. Even
a single projection over $N\otimes R$ can mix the two factors.
We first separate the actions in a fixed window and then check
that the resulting summands can be localized at every other window.

For semisimple categories, we form $\boxtimes$ by starting with
pairs of objects and taking tensor products of their morphism spaces.
We then allow finite direct sums and split idempotents.
For fusion categories this gives the Deligne product.

\begin{proposition}\label{prop:stack}
Let $N$ and $R$ be half-plane nets with finite-dimensional local
algebras and weak exterior duality. Their stack and their
reflections have the same properties. There are braided equivalences
\begin{equation}
 \bD(N\st R)\simeq_{\rm br}\W_N\boxtimes\W_R,\qquad
 \bD(\mir R)\simeq_{\rm br}\W_R^{\rev}.
 \label{eq:product}
\end{equation}
These conclusions also hold when $R$ is an independent chain on
the bottom row with finite-dimensional local algebras and weak
duality for intervals. In that case $\W_R=\DHR_{\rm bimod}(R)$.
In particular, modular systems are closed under stacking and reflection.
\end{proposition}

\begin{proof}
Reflection reverses the order in \eqref{eq:ordered}, giving
$c_{Y,X}^{-1}$. For the chain assertion set $R(K)=R(K\cap B)$,
with scalars on the empty interval. The exterior and frame tests
then reduce exactly to the interval tests. We treat the stack
in four steps.

\hd{1. Slicing a local matrix}
Set $A=N\otimes_{\min}R$. This is the quasilocal algebra of the
stack, since any finite set of local factors fits in one rectangle.
For $z=\sum_\ell n_\ell\otimes r_\ell$, the \emph{slice} by a
bounded linear functional $\omega$ on $N$ is
\[
 (\omega\otimes\id)z=\sum_\ell\omega(n_\ell)r_\ell .
\]
For a matrix element $\omega(n)=\langle u,nv\rangle$ of a faithful
Hilbert space representation of $N$, this is the partial matrix
element of $z$ between $u$ and $v$. Its norm is at most
$\|u\|\|v\|\|z\|$, so the formula extends by continuity to $A$.
Such slices separate elements of $A$, since matrix elements between
product vectors determine an operator on the tensor product.

Suppose all these slices of $z$ lie in a fixed finite-dimensional
subspace $F\subset R$. Take a basis $b_j$ of $F$. The restrictions of
matrix elements on $R$ span $F^*$, since they separate points of $F$.
Choose finite linear combinations $\phi_j$ of them such that
$\phi_j(b_k)=\delta_{jk}$. Then
\[
 z=\sum_j(\id\otimes\phi_j)(z)\otimes b_j\ \in N\otimes F,
\]
because the two sides have the same slices on the first factor.
The same argument applies entrywise.

Unitality and locality of the product prescription give
$D_A(K)=C^*(D_N(K)\otimes1,1\otimes D_R(K))$.
Take a common duality width $s$. If $[z,1\otimes d]=0$ for every $d\in D_R(K)$, then
$[(\omega\otimes\id)z,d]=0$. Weak duality puts each slice in
$R(K^{+s})$ for every sufficiently large touching $K$.
If also $[z,D_N(K)\otimes1]=0$, each coefficient
$(\id\otimes\phi_j)(z)$ belongs to $N(K^{+s})$. Thus the stack satisfies weak
exterior duality. For the rest of the proof we will use the following implication whenever $K$ is a
touching rectangle large enough for weak duality of $R$,
\begin{equation}
 z\in A,\quad [z,1\otimes D_R(K)]=0
       \quad\Longrightarrow\quad z\in N\otimes F_K,\qquad
 F_K=R(K^{+s}).
 \label{eq:oneslice}
\end{equation}

\hd{2. Evaluating a block and transporting it}
Fix $X\in\bD(A)$. Choose width and height bounds that suffice
both for a frame of $X$ and for the duality estimates of $N,R$.
Let $K$ be any touching rectangle meeting these bounds.
Choose a frame there. In the coordinates of
\eqref{eq:coordinates} write $X=p_K A^{k_K}$, and let
$\rho_K$ be its left action. With
$\alpha_K(n)=\rho_K(n\otimes1)$, we have
\begin{align}
 p_K,\ \alpha_K(n)&\in M_{k_K}(N\otimes F_K), \label{eq:slicedaction}\\
 \alpha_K(d)&=(d\otimes1)p_K\quad(d\in D_N(K)).\nonumber
\end{align}
Indeed $p_K$ commutes with the diagonal $1\otimes D_R(K)$,
and the compressed diagonal is the left exterior action. It
commutes with $\alpha_K(n)$, which is supported on $p_K$. Now
apply \eqref{eq:oneslice}.

Choose matrix units $e^\alpha_{ab}$ for
$F_K=\bigoplus_\alpha M_{d_\alpha}(\C)$ and denote its block
representations by $\pi_\alpha$. Evaluate $p_K,\alpha_K$ with
$\id\otimes\pi_\alpha$. The result is an $N$ correspondence
$X_{K,\alpha}=p_{K,\alpha}N^{k_K d_\alpha}$, possibly zero.
In this evaluation each entry in $N\otimes F_K$ becomes a
$d_\alpha$ by $d_\alpha$ matrix over $N$. The second line of
\eqref{eq:slicedaction} says that $d\in D_N(K)$ acts diagonally
on the range of $p_{K,\alpha}$. Thus the projected coordinate
columns form a frame at $K$. This alone would only give localization
at one position.

Now choose any other touching rectangle $K'$ that meets the
same bounds and a frame $(\xi'_a)$ there. The change of coordinates
$U_{ab}=\langle\xi'_a,\xi_b\rangle_A$ satisfies
\[
 U^*U=p_K,\qquad UU^*=p_{K'},\qquad
 U\alpha_K(n)=\alpha_{K'}(n)U .
\]
Choose a touching rectangle $H$ containing both $K$ and $K'$.
The entries of $U$ commute with $1\otimes D_R(H)$ and hence
belong to $N\otimes F_H$.
Take one faithful finite-dimensional representation of $F_H$.
Its restrictions to $F_K$ and $F_{K'}$ are faithful. A faithful
representation of a direct sum of matrix algebras contains each
block at least once, since the identity of a missing block would
act by zero. Write $r_\alpha,r'_\beta$ for these multiplicities. Evaluation
of $U$ therefore gives an $N$-bimodule unitary
\begin{equation}
 \bigoplus_\alpha X_{K,\alpha}^{\oplus r_\alpha}
       \ \simeq\
 \bigoplus_\beta X_{K',\beta}^{\oplus r'_\beta},
 \qquad r_\alpha,r'_\beta>0 .
 \label{eq:transferblocks}
\end{equation}
We do not need to extend any single block representation to
$F_H$. Use the inverse unitary in \eqref{eq:transferblocks}
to take the frame on the right to the left. Project it onto one
copy of $X_{K,\alpha}$. For a projection $p$ onto that copy and a transported frame $(e_a)$,
\[
 \sum_a p e_a\langle p e_a,x\rangle_N
 =p\sum_a e_a\langle e_a,px\rangle_N=p x=x\qquad(x\in\operatorname{ran}p).
\]
Since $p$ commutes with the left $N$ action, $p e_a$ also commutes
with the exterior of $K'$.
The bounds on $K'$ were fixed before we chose $H$ or computed
the multiplicities. Hence $X_{K,\alpha}$ belongs to $\W_N$.

\hd{3. Restoring the second factor}
Write $\odot$ for the exterior product of Hilbert modules, with
inner product the tensor product of the two inner products and
completion for the spatial norm. Set $f_\alpha=e^\alpha_{11}$.
At first keep only the left $N$ and right $A$ actions. Then
\begin{equation}
 X\simeq\bigoplus_\alpha X_{K,\alpha}\odot f_\alpha R
   \simeq\bigoplus_i U_i\odot V_{i,K},\qquad
 V_{i,K}=\bigoplus_\alpha(f_\alpha R)^{\oplus m_{\alpha i}} .
 \label{eq:splitting}
\end{equation}
Here the $U_i$ are pairwise inequivalent simple objects of $\W_N$,
and $m_{\alpha i}$ is the multiplicity in $X_{K,\alpha}$. Only
finitely many occur. The first map, written from the block sum
to $p_K A^{k_K}$, sends
\[
 (x_{ja})_{j,a}\odot v\longmapsto
        \left(\sum_a x_{ja}\otimes e^\alpha_{a1}v\right)_j .
\]
Indeed $(e^\alpha_{a1})^* e^\beta_{b1}
=\delta_{\alpha\beta}\delta_{ab} f_\alpha$ gives the inner product.
Multiplying $e^\alpha_{a1}v$ by an element of $F_K$ acts on the index
$a$ by its $\pi_\alpha$ matrix. Thus the map intertwines both $p_K$
and $\alpha_K(n)$. To see that it is onto, expand each $r\in R$ as
$\sum_{\alpha,a}e^\alpha_{a1}(e^\alpha_{1a}r)$ with
$e^\alpha_{1a}r\in f_\alpha R$. This gives dense range before
projection, and the isometry has closed range.

We record explicitly the form of Schur's lemma being used. For
finite projective right $R$-modules $V,V'$ one has
\begin{equation}
 \Hom_{N|A}(U_i\odot V,U_j\odot V')=
 \begin{cases}
  0 & i\ne j,\\
  1_{U_i}\odot\mathcal L_R(V,V') & i=j .
 \end{cases}
 \label{eq:schurslice}
\end{equation}
Realize all four modules as projected columns. In a matrix for an
intertwiner, fix a pair of $R$ column indices and slice its $R$
entries. The resulting $N$ matrix intertwines $U_i,U_j$, hence
is zero or a scalar times the projection representing $1_{U_i}$.
In the latter case choose a bounded functional on the $N$ matrix
space taking this projection to $1$. Applying it to the unsliced
matrix gives the $R$ entry of the desired map. The two sides now
have identical slices, and the right module projections put the
map in $\mathcal L_R(V,V')$. This proves \eqref{eq:schurslice}.

The commuting left $R$ action on $X$ therefore defines a unital
$*$-action on each nonzero $V_{i,K}$. Use the same simple
representatives at $K'$ and apply \eqref{eq:schurslice} to the
coordinate change for $X$ in \eqref{eq:splitting}. It decomposes
as the identity on $U_i$ times a unitary
$V_{i,K}\to V_{i,K'}$ intertwining the $R$ actions. A nonzero
summand cannot disappear at another window.

For $d\in D_R(K^{+s})$ the original left action is the compression
of the diagonal $1\otimes d$. It commutes with every matrix unit
of $F_K$. The subsequent decomposition of the $N$ modules acts
on the first factor only. Hence the left action of $d$ on a copy
of $f_\alpha R$ in \eqref{eq:splitting} is ordinary left
multiplication by $d$. The vectors $f_\alpha$, one in each copy,
form a frame commuting with that exterior.

Now let $T$ be any touching rectangle. Remove $s$ columns on each
side and $s$ rows at the top to obtain $K'$. If the width and
height of $T$ exceed the original bounds by at least $2s$ and $s$,
respectively, then $K'$ meets those bounds and $(K')^{+s}\subseteq T$.
The preceding unitary carries the frame for $V_{i,K'}$ back to
$V_{i,K}$. This proves $V_{i,K}\in\W_R$ and completes the
decomposition of $X$.

\hd{4. Morphisms and braiding}
Exterior products of localized frames show directly that
$U\odot V$ is in $\bD(A)$. Requiring the maps in
\eqref{eq:schurslice} to intertwine also the left $R$ action gives
precisely the product Hom spaces, first for simple $U$ and then
by direct sums. The tensor comparison sends
\[
 (u\odot v)\otimes_A(u'\odot v')
 \longmapsto (u\otimes_N u')\odot(v\otimes_R v').
\]
It respects balancing, preserves inner products by the formula in
Section~\ref{sec:systems} and has dense range. The two associativity
comparisons agree on elementary tensors, as do the unit comparisons.
Place frames of the two pairs in ordered windows. Equation
\eqref{eq:ordered} gives the componentwise braiding. This proves
the proposition without assuming modularity of the product.
\end{proof}

\subsection{Neutrality and cancellation}\label{sec:proof}
Write $\Wcat$ for the ordinary Witt group of nondegenerate braided
fusion categories over $\C$. By \cite[Cor.~5.9]{DMNO} equality of
two classes means that the product of one representative with the
reverse of the other is braided equivalent to a Drinfeld center.
Write $\Wun\subseteq\Wcat$ for the image of the unitary modular
categories. This is a subgroup since products and reverses preserve
unitarity. We use equality in the ordinary group. We need no
identification of different possible definitions of a unitary Witt
group.

\begin{proof}[Proof of the main theorem]
\emph{The kernel.} Let $S$ be modular. For an admissible extension
$M$ the tensor unit of $\W_M$ is simple by irreducibility, since
$Z(M)\subseteq S'\cap M$. Thus the condition on regular
correspondences in the definition of neutrality is exactly
$\W_M\simeq_{\rm br}\Vec$. By Theorem~1 and
\cite[Prop.~5.4]{DMNO}, neutrality implies $[\W_S]=0$.

Conversely assume $[\W_S]=0$. By \cite[Props.~5.8 and 4.8]{DMNO}
$\W_S$ is a center and contains a Lagrangian algebra $Q$. This
is a connected commutative separable algebra with
$\operatorname{FPdim}(Q)^2=\operatorname{FPdim}(\W_S)$.
Here $\operatorname{FPdim}$ is Frobenius--Perron dimension, the
positive quantum dimension for the unitary categories at hand.
The witness in the ordinary Witt group need not have been supplied
with a unitary structure. We unitarize the algebra \emph{inside}
$\W_S$ by Proposition~\ref{prop:real}, producing an actual
admissible extension $M$ of $S$. Theorem~1 and
\cite[Cor.~3.32]{DMNO} give
\[
 \operatorname{FPdim}(\W_M)
 =\operatorname{FPdim}((\W_S)^0_Q)
 =\frac{\operatorname{FPdim}(\W_S)}{\operatorname{FPdim}(Q)^2}=1 .
\]
A fusion category of dimension one has just its unit as a simple
object. This proves neutrality.

\emph{The relation.} By Proposition~\ref{prop:stack}
$S=P\st\mir R$ is in the domain and
$[\W_S]=[\W_P]-[\W_R]$. Applying the kernel calculation proves
\eqref{eq:mainW}. In particular the extension test is reflexive,
symmetric and transitive. There is no need to compose witnesses
whose intermediate algebras differ. The same formula makes stacking
well defined on classes. The scalar net has category $\Vec$, horizontal
reflection gives inverses, and associativity and commutativity
descend from rebracketing and permuting tensor factors. This yields
an injective homomorphism \eqref{eq:groupiso}. One can use a set of
representatives throughout by taking finite matrix models on the
countably many rectangles.

\emph{The range.} We give the realization in some detail, since
matching the algebras on individual rectangles would not determine
their boundary category. Fix a unitary modular category $\mathcal D$.
Write $\Ka=\mathcal D^{\rev}$ with braiding $c$, let
$\mathcal X=\Ka_{\rm fus}$ be its underlying fusion category and set
$V_0=\bigoplus_{a\in\Irr(\Ka)}a$. On the full plane use the braided
categorical net \cite[Def.~4.3]{JNP} in the following coordinates,
\begin{equation}
 P(K)=\End_\Ka(V_0^{\otimes |K|}).
 \label{eq:planetest}
\end{equation}
Order sites by rows, from bottom to top and within rows from left
to right. In splitting into a lower and an upper rectangle the
words concatenate. In grouping into left and right rectangles an
earlier right word $y$ moves past a later left word $x$ by
$c_{x,y}^{-1}:y\otimes x\to x\otimes y$. Write $g$ for the
regrouping. Insert an operator on a block by conjugating its
identity-padded matrix by $g$, namely $g^*(1\otimes a\otimes1)g$.
Associators are suppressed throughout.

Here is a check of the rule. One may expose a subrectangle by
adding one side at a time. Two successive column additions compose
by the hexagon and two row additions by concatenation. Interchanging
a row and a column addition introduces only a crossing of the new
padding with a whole block. Naturality lets this crossing pass
the inserted morphism, so it cancels against its inverse. More
generally one may refine to a common rectangular grid. Splitting
a crossed word gives the two crossings of its factors by the hexagon,
and changing the order of swaps in a reduced shuffle uses the braid
relation and commutation of disjoint swaps. These are the rectangular
coordinates of the inclusion of disks in \cite[Sec.~4]{JNP}.
Two disjoint rectangles admit a separating row or column cut, so
their inclusions commute. Tensoring with identities is faithful
since $V_0$ contains the unit. Translations preserve the entire rule.

Recall that an object of the Drinfeld center $Z(\mathcal X)$
is an object $x$ with a coherent family of isomorphisms
$x\otimes y\to y\otimes x$, its half-braiding. There are two lifts
of $x$ with half-braidings $c_{x,y}$ and $c_{y,x}^{-1}$, respectively.
Denote them by $j_+(x)$ and $j_-(x)$.
After cutting at $B$ use the positive lift
$j_+(x)=(x,c_{x,-}):\Ka\to Z(\mathcal X)$.
On touching rectangles the word is the bottom word in $\mathcal X$
followed by the forgotten interior word. The endomorphism algebra
is unchanged. For a column split the later left word $x$ in every
crossing is strictly above the bottom row. Thus the enriched
regrouping uses exactly the inverse half-braiding
$(j_+(x))_y^{-1}=c_{x,y}^{-1}$ also when $y$ is on the bottom.
Row splits use concatenation, and forgetting does nothing to the
underlying morphisms. This proves equality of the inclusions with
the enriched net of \cite[Def.~4.19]{JNP}. The pair $(V_0,V_0)$
is strongly generating since every simple is already a summand of
one letter.

The path-net argument of Section~\ref{sec:exterior} proves exact
exterior duality directly from these inclusions. It is independent
of this theorem and of the spin construction.
Finally the exterior in \cite[Defs.~2.10 and 2.19]{JNP} is generated
by disjoint rectangles, as in \eqref{eq:dual}. The exchange in
\cite[Def.~4.25 and proof of Thm.~4.26]{JNP} puts the first basis
at $k$ and the second at $n>k$, as in \eqref{eq:ordered}. For a braided subcategory $\mathcal U\subset Z(\mathcal X)$ write
$\mathcal U'_{Z(\mathcal X)}$ for its M\"uger centralizer.
An object lies in it if its double braiding with each object of
$\mathcal U$ is the identity. This prime tests braiding. The prime
in $D_N(K)'$ tests commutation of operators.
With these conventions \cite[Thm.~4.26]{JNP} gives the first equivalence in
\begin{equation}
 \W_{P|_\Lambda}\simeq_{\rm br}
 j_+(\Ka)'_{Z(\mathcal X)}
 \simeq_{\rm br}j_-(\Ka^{\rev})
 \simeq_{\rm br}\mathcal D .
 \label{eq:surj}
\end{equation}
The second equivalence uses modularity of $\Ka$. The two lifts
centralize one another and give the two factors of
$Z(\mathcal X)\simeq_{\rm br}\Ka\boxtimes\Ka^{\rev}$ by
nondegeneracy \cite{Muger}. The reverse in the input for $\Ka$
therefore yields precisely the requested orientation. This proves
surjectivity.
\end{proof}

\subsection{A test using only indices of extensions}\label{sec:maxindex}
Can one state the comparison without referring even to the
category of the extended net?

\Needspace{10\baselineskip}
\begin{definition}[Extension index and its supremum]\defbookmark\label{def:index}%
For an admissible extension $S\subset M$ with expectation $E$
and quasi-basis $(u_i)$, define $\Ind(E)$ by
$\sum_i u_i u_i^*=\Ind(E)1_M$. Set
\[
 I_{\max}(S)=\sup_{S\subset M\ {\rm admissible}}\Ind(E_{M/S}).
\]
\end{definition}

The supremum ranges over all admissible extensions of $S$ with
the given interior. The index is independent of the quasi-basis since
$\mu\mu^*=\lambda1_Q$, and the expectation is unique. For modular
$S$ the identity extension contributes $1$.

\medskip\noindent\textbf{Corollary (index criterion).}
\emph{For modular systems the supremum is a finite maximum, and}
\begin{equation}
 I_{\max}(P\st\mir R)^2\ \le\
 I_{\max}(P\st\mir P)\,I_{\max}(R\st\mir R).
 \label{eq:indextest}
\end{equation}
\emph{Equality holds if and only if $P\sim_{\rm lat}R$. More
precisely, the ratio of the right side to the left side is the
global dimension of the completely anisotropic representative of
$[\W_P]-[\W_R]$.}

\begin{proof}
For a unitary fusion category $\mathcal C$ use
$\Dim\mathcal C=\sum_{x\in\Irr\mathcal C}d_x^2$.
The $Q$-system of Theorem~1 is connected and its unit is an
isometry. It is therefore standard
\cite[Remark~2.18]{CGGH}. In this normalization the standard
coevaluation $\mu^*\eta$ gives
$d_Q=\eta^*\mu\mu^*\eta=\lambda$ as scalars on $\one$.
Consequently
\begin{equation}
       \Ind(E_{M/S})^2\,\Dim\W_M=\Dim\W_S
       \label{eq:indexdrop}
\end{equation}
by Theorem~1 and \cite[Cor.~3.32]{DMNO}.
Connectedness is being used in identifying the analytic index
with the positive categorical dimension.

A completely anisotropic category has no connected commutative
separable algebra other than the unit. Denote the representative
of a Witt class $w$ with this property by $\mathcal A_w$.
It is unique up to braided equivalence \cite[Thm.~5.13]{DMNO}.
Starting with any unitary modular representative, taking local
modules of a maximal connected commutative separable algebra
produces $\mathcal A_w$ by the proof of that theorem. Hence
$\Dim\W_M\ge\Dim\mathcal A_{[\W_S]}$ for every admissible
extension, by applying the local-module dimension formula to
$\W_M$. Equality is attained by realizing a maximal algebra of
$\W_S$ with Proposition~\ref{prop:real}. This proves
\begin{equation}
 I_{\max}(S)^2=\frac{\Dim\W_S}{\Dim\mathcal A_{[\W_S]}} .
 \label{eq:maxextension}
\end{equation}
For a system stacked with its own reflection the anisotropic
representative is $\Vec$. Thus $I_{\max}(P\st\mir P)=\Dim\W_P$.
Apply \eqref{eq:maxextension} to $P\st\mir R$ and use
\eqref{eq:product}. The stated ratio is
$\Dim\mathcal A_{[\W_P]-[\W_R]}$, equal to one precisely for
the trivial difference class.
\end{proof}
The test uses three extension problems and no sector labels.
Its proof uses modularity. It provides no finite-window algorithm
for finding the largest admissible extension of an arbitrary net.

\begin{remark}[Scope of the group]\label{rem:group}
The relation $P\sim_{\rm lat}R$ asks whether an admissible
extension can cancel the boundary sectors after folding. It does
not assert that the two nets are isomorphic or related by a quantum
cellular automaton. It makes no comparison of states.

We use translation-invariant planes to construct representatives
of all classes. The definition of the group allows more general
nets. In Section~\ref{sec:microclass} we choose the spin spaces.
Section~\ref{sec:constraints} asks what changes when both the spins
and the state are fixed.
\end{remark}

%% file: replacement.tex
\section{Replacement of the boundary algebra}\label{sec:replace}

How can we compare two nets with the same interior if neither
contains the other? We can detach the bottom row of each net.
When both detached systems are modular, Theorem~1 and the product
formula suffice. The next result also applies when we do not know
whether the common interior has a Witt class.

\medskip\noindent\textbf{Theorem 2.}
Let $M_1$ and $M_2$ be half-plane nets with the same interior net
$P$, including its inclusion maps. For $i=1,2$ let $R_i$ be an
independent chain on the bottom row with finite-dimensional local
algebras and weak duality for intervals. Suppose multiplication
defines admissible inclusions
\[
 (P\otimes R_i)(K)=P(K\cap I)\otimes R_i(K\cap B)
 \ \hookrightarrow\ M_i(K),\qquad i=1,2.
\]
Here the product uses the spatial norm and the tensor products of
the inclusion maps. Both inclusions restrict to the given embeddings
of $P$.
Write $\calD_i=\DHR_{\rm bimod}(R_i)$. Suppose
$\calD_1,\calD_2,\W_{M_1},\W_{M_2}$ are unitary modular. Then
\begin{equation}
                [\W_{M_1}]-[\W_{M_2}]=[\calD_1]-[\calD_2].
 \label{eq:relative}
\end{equation}
In particular the left side vanishes if both row categories are
centers. This holds for fusion chains with a strong tensor generator
\cite[Theorem~4.19]{Jones} and for chains satisfying the abstract
center theorem of Ref.~\cite{HJJY}, Theorem~1.1(3). The latter has additional
hypotheses, including charge-transporter generation, rationality,
local alignment and algebraic Haag duality. We do not infer a
center for every chain from weak duality alone.

\subsection{Comparison over a common subnet}\label{sec:common}
The following lemma requires no rigidity, finiteness of the set
of simple classes, or nondegeneracy for $\W_S$.

\begin{lemma}\label{lem:common}
Let $S\subset N_1$ and $S\subset N_2$ be admissible extensions.
If $\W_{N_1}$ and $\W_{N_2}$ are modular, then
$[\W_{N_1}]=[\W_{N_2}]$.
\end{lemma}

\begin{proof}
If $\W_S$ is modular this follows at once from Theorem~1. In general we will find an algebra to condense in each of the
two modular categories so that the resulting categories agree.
Here is why this requires some work. Restriction gives two
algebras $Q_1,Q_2$ in $\W_S$. Their product can fail to commute
under the braiding, so condensing that product directly need not
make sense. We use the two braided centers of a simple summand
of the product. Only at the end do we take Witt classes.

\hd{Restriction preserves the duals we need}
Write $\calE$ for the full subcategory of dualizable objects in $\W_S$.
The unit is simple since $Z(S)\subset S'\cap N_i$. Hom spaces are
finite-dimensional by the frame test of Section~\ref{sec:systems}.
Finite sums and retracts of dualizable objects have duals (split the
transposed idempotent on the dual). Thus $\calE$ is a semisimple
rigid braided $C^*$-tensor category. We use the positive ribbon
structure from standard solutions of the conjugate equations
\cite[Sec.~3, Ribbon structures]{GuiRibbon}.

Fix $N=N_i$ with expectation $E$. In the bicategory of correspondences
put $H={}_S N_N$ and $K={}_N N_S$, the latter with the $E$-inner product.
Here $H$ uses $\langle x,y\rangle_N=x^*y$ and $K$ uses
$\langle x,y\rangle_S=E(x^*y)$. Their tensor products contract
the common algebra as in Section~\ref{sec:systems}.
The two coevaluations are
\[
 S\to H\otimes_N K,\quad s\mapsto s,\qquad
 N\to K\otimes_S H,\quad n\mapsto\sum_j u_j\otimes u_j^*n .
\]
Here $H\otimes_N K=N$ with the $E$-metric. The adjoints are $E$ and
multiplication, as is seen by pairing with elementary tensors using
\eqref{eq:qb}. In particular the second map is $N$-bilinear.
The two snake composites on $x\in N$ are $\sum_j u_j E(u_j^*x)$
and $\sum_j E(xu_j)u_j^*$. Both give $x$.
The underlying object of the module in Theorem~1 is
$U(X)=H\otimes_N X\otimes_N K$. For $X\in\W_N$ let $\overline X$ denote its dual. Duality reverses
the order of the three factors and exchanges $H$ and $K$. Thus
the dual correspondence of $U(X)$ is $H\otimes_N\overline X
\otimes_N K=U(\overline X)$. Both are localized
by Theorem~1, and the evaluation and coevaluation are morphisms in
the full category of localized correspondences. In particular $Q_i=U(\one_{N_i})\in\calE$.
Every local $Q_i$-module is isomorphic to such a restriction of
some $X\in\W_{N_i}$ by Theorem~1. Hence its underlying object is
dualizable, and the full subcategory $\calE$ suffices for computing
the local modules,
\[
                     \W_{N_i}\simeq_{\rm br}\calE_{Q_i}^0 .
\]

\hd{A common algebra and a choice of block}
Form $T=Q_1\otimes Q_2$ with multiplication
\[
 m=(m_1\otimes m_2)(1\otimes c_{Q_2,Q_1}\otimes1),
 \qquad \eta=\eta_1\otimes\eta_2 .
\]
This product works without mutual centralization. The $Q_i$ are special
by Theorem~1 and symmetric by connectedness and positive dimension
\cite[Corollary~3.10]{FRS}. The braided product is symmetric special
Frobenius \cite[Eq.~(3.14) and the paragraph following it]{FFRS}.
Its coproduct $m^*$ uses the inverse crossing.
We first work in this adjoint normalization. Where a normalized
special Frobenius structure is required, replace the coproduct by
$\beta^{-1}m^*$ and the counit by $\beta\eta^*$ for $mm^*=\beta 1$.
This changes neither the multiplication nor its centers.

The tensor product need not be connected. To select a simple algebra,
consider $D=\End_{T|T}(T)$. For $v\in D$,
$v=m(1\otimes v\eta)=m(v\eta\otimes1)$. Left and right multiplications
commute, hence $D$ is commutative. Taking adjoints in the first expression
makes $v^*$ left linear because $m^*$ is left linear, and the other
expression gives right linearity. For a minimal projection $p\in D$,
\[
 pm=m(p\otimes1)=m(1\otimes p)=m(p\otimes p),\qquad p\eta\ne0.
\]
Consequently the product and coproduct restrict to $T_0=pT$, with
unit $p\eta$. The pairing $\eta^*m$ is block diagonal, so its two
identifications with the dual still agree on the block. Specialness
follows by restriction of $mm^*$ and positivity of $\eta^*p\eta$.
Every regular bimodule endomorphism of the block extends by zero.
Thus $\End_{T_0|T_0}(T_0)=pD=\C p$. This implies simplicity since
bimodules over a separable algebra are semisimple. Indeed, a splitting
of underlying objects can first be averaged over the left and then
over the right action by inserting the separability element
$(m^*/\beta)\eta$, where $mm^*=\beta 1$. For example, write the separability morphism symbolically as
$\sum_a x_a\otimes y_a$. For an underlying section $f$ of a
surjective bimodule map, the left average is
$z\mapsto\sum_a x_a f(y_a z)$. This notation means to insert the
morphism before $z$, apply the left action, then $f$, then the
left action again. The bimodule property of the separability
morphism makes the average left linear. Multiplication of its
two legs gives the unit, so the average is still a section.
Averaging on the right preserves left linearity because the
two actions commute.

Composing the factor inclusions with $T\to T_0$ gives unital maps
$j_i:Q_i\to T_0$. Each is monic as a map out of the simple regular
right $Q_i$-module, since $\End_{Q_i}(Q_i)=\Hom(\one,Q_i)=\C$ and
the same splitting argument applies. Write $m_0$ for the product of $T_0$.
Before projecting, commute the
inserted $Q_i$ through its own factor using $m_i c_{Q_i,Q_i}=m_i$.
The remaining crossing is exactly the one in $m$. By naturality and
surjectivity of $T\to T_0$ we obtain
\begin{align*}
 m_0(1\otimes j_1)&=m_0(j_1\otimes1)c_{T_0,Q_1},\\
 m_0(j_2\otimes1)&=m_0(1\otimes j_2)c_{Q_2,T_0}.
\end{align*}
For $i=1,2$, let $L_i\subseteq T_0$ be the largest subobject whose
inclusion satisfies the $i$th equation in place of $j_i$.
These are the two braided centers of the algebra $T_0$.
Each tests whether an incoming strand can be moved past $T_0$
before multiplication. The two equations use opposite crossings. In particular $j_i$ factors through $L_i$ as an
algebra map.

\hd{Comparison through the centers}
By Proposition~2.37 of Ref.~\cite{FFRS} the centers are commutative
symmetric Frobenius algebras, simple by part (ii), and special by
part (iii) since their dimensions are positive. They are connected
since $\Hom(\one,L_i)=\End_{L_i|L_i}(L_i)$ by commutativity.
With the same specialness convention,
Theorem~5.20 of Ref.~\cite{FFRS} now gives
$\calE_{L_1}^0\simeq_{\rm br}\calE_{L_2}^0$. Its ribbon-category argument
uses split idempotents and the indicated special Frobenius algebras.
It does not require a finite list of ambient simples. The left action
associated to a local right action $r$ on $X$ is
$r c_{L,X}=r c_{X,L}^{-1}$. This identifies the left-module convention
there with ours, including the balanced product and the induced braiding.

For clarity fix $Q=Q_i\to L=L_i$. Multiplication gives $L$ a local
$Q$-action by restricting $m_L c_{L,L}^2=m_L$ along $1\otimes j_i$.
In $\calE_Q^0$ the algebra $\widehat L$ has unit $j_i$ and multiplication
$\widehat m$ given by $\widehat m\,q=m_L$ for
$q:L\otimes L\to L\otimes_Q L$. It is commutative, connected since
$\Hom_Q(Q,L)=\Hom(\one,L)$, and separable. Indeed if $s$ is the
$L$-bilinear section of $m_L$, then $qs$ is $Q$-linear, splits
$\widehat m$ and is $\widehat L$-bilinear by precomposing the two
linearity equations with the balanced quotient. We have
\begin{equation}
            (\calE_Q^0)^0_{\widehat L}\simeq_{\rm br}\calE_L^0 .
            \label{eq:twocond}
\end{equation}
To verify this, denote the quotient $X\otimes L\to X\otimes_Q L$
by $q_X$. If $a:X\otimes L\to X$ is a local $L$-action, its
restriction $a_Q=a(1\otimes j_i)$ is local by naturality of the
double braiding in $j_i$. Associativity gives
\[
 a(a_Q\otimes1_L)=a(1_X\otimes m_L(j_i\otimes1_L)).
\]
Thus $a=\widehat a\,q_X$ for a unique $\widehat a$. The same
associativity identity on $X\otimes L\otimes Q$ gives $Q$-linearity.
The unit and associativity laws for $\widehat a$ follow by
precomposing with the quotient maps. This detects equality
because the quotient maps have right inverses given by the
separability sections. Conversely
$\widehat a\,q_X$ is an $L$-action, and the unit $j_i$ of
$\widehat L$ recovers the given $Q$-action.

Locality descends because $q_X$ intertwines the double braidings,
and can be checked after precomposition with $q_X$. An
intertwiner for $L$ already intertwines $Q$. Finally a map out of
$X\otimes Y$ balanced over $L$ is balanced over $Q$ by restriction.
Its factorization through $X\otimes_Q Y$ is balanced over
$\widehat L$, and the converse follows by precomposition.
The two tensor products consequently represent the same balanced
maps. Their braidings descend from the same crossing.
Apply Proposition~5.4 of Ref.~\cite{DMNO} in the two modular categories
$\calE_{Q_i}^0$. Their condensations in \eqref{eq:twocond} are braided
equivalent, proving the lemma.
\end{proof}

\subsection{Adding the opposite rows}
\begin{proof}[Proof of Theorem~2]
Place each independent chain on $B$ with scalars on interior windows.
The exterior of a touching rectangle meets that factor in the ordinary
exterior of its bottom interval. Compare
\[
          M_1\otimes R_2\ \supset\ P\otimes R_1\otimes R_2\
                   \subset\ M_2\otimes R_1 ,
\]
using the factor permutation on the right. The common subnet has weak
duality by Proposition~\ref{prop:stack} applied to $P\otimes R_1$ and
$R_2$. This uses the proposition before any modularity assumption.
Both extensions still agree with it on interior windows. Tensor $E_i$
with the identity and use $u_j\otimes1$ in \eqref{eq:qb}, first on
elementary tensors and then by continuity. For faithfulness, if $z\ge0$ and $(E_i\otimes\id)z=0$, every
positive slice $(\id\otimes\omega)z$ has zero $E_i$-image and
therefore vanishes. Polarization gives all matrix elements on
the added chain, so $z=0$ by the slice argument in
Proposition~\ref{prop:stack}. Slicing a relative commutant element
on that chain gives scalars by the old irreducibility, so the element
is $1\otimes z$ with $z$ central on the chain, hence scalar since $\End_{\calD_j}(\one)=Z(R_j)=\C$ for the
added chain $R_j$. The enlarged systems are modular by \eqref{eq:product}.
Lemma~\ref{lem:common} therefore gives
\[
 [\W_{M_1}]+[\calD_2]=[\W_{M_2}]+[\calD_1],
\]
as required.
\end{proof}

\para{A canonical comparison}
Suppose the bare interior, retained as a half-plane with its
first row exposed, has a modular category $\bD(P)$ and the duality
needed for Eq.~\eqref{eq:product}. Adjoining a scalar bottom row
does not change this category. Deleting that row gives cofinal
touching windows, shifts the required height by one, and identifies
the exterior tests and the left-to-right order. For each admissible
$P\otimes R_i\subseteq M_i$ in Theorem 2, that equation and
Theorem 1 immediately give
\begin{equation}
          [\W_{M_i}]-[\calD_i]=[\bD(P)],\qquad i=1,2.
 \label{eq:bare}
\end{equation}
For the two restricted interiors of Table~\ref{tab:wmodels} the bare interior has category
$\Bs_\sigma$, as in the blocking argument in Section~\ref{sec:boundary}.
Equation~\eqref{eq:stripclass} recovers this class on the plane,
without installing a boundary. That last identification uses the
path-net structure in Section~\ref{sec:bulk}.

For a common separated subnet Lemma~\ref{lem:common}
suffices without modularity of the detached chain. No part
uses $\tD(P)$.

\begin{remark}[Why finite index is an additional hypothesis]\label{rem:index}
Start with the scalar net. Put one independent matrix spin on
each vertical bond that joins the bottom row to the interior.
A window contains the spin exactly when it contains both endpoints.
This rule is translation covariant and satisfies exterior duality
with a buffer of one site.

The entire chain commutes with the scalar net. A finite quasi-basis
over the scalars would span this infinite-dimensional algebra as a
vector space. Thus even in this simple example the two geometric
conditions do not give finite index.
\end{remark}

%% file: spin.tex
\section{From spins to a disk with free legs}\label{sec:spin}

We seek spin constraints whose \emph{entire} local action algebra
is an enriched categorical net. The construction uses the planar
degrees of freedom of Green et al.~\cite{Green}. We first compute
the finite allowed space here, then its maximal net in
Section~\ref{sec:logical}. Both arguments are for a single general
layer. The Fibonacci example begins in Section~\ref{sec:local}.

\subsection{Site spaces and matching of bonds}\label{sec:sites}
Fix a unitary fusion category $\mathcal X$ with its canonical
spherical structure and a fully faithful unitary braided functor
$\Phi^Z:\Ka\to Z(\mathcal X)$ from a unitary braided fusion
category. Write $\Phi=\mathrm{Forget}\circ\Phi^Z$. Choose
$A_0\in\Ka$ containing every simple of $\Ka$, and put
\[
 T=\Phi^Z(A_0),\qquad V=\bigoplus_{a\in\Irr(\mathcal X)}a,\qquad
 D_{\mathcal X}=\sum_{a\in\Irr(\mathcal X)}d_a^2 .
\]
Here $d_a$ is the quantum dimension. Fix simple representatives,
orthogonal isometries for the summands and a designated unit
summand. A \emph{word} is an ordered tensor product of labels. We suppress
tensor signs in words. We call the object attached to a site in
addition to its four leg labels a \emph{central tag}. Underlining
forgets its half-braiding, so $\underline T=\Phi(A_0)$.
If $x$ is the underlying object of a specified central tag, write
$\gamma_{x,y}:xy\to yx$ for its half-braiding with $y\in\mathcal X$.
The lift is part of the data, even if several tags have the same
underlying object. For several tags use the tensor product lift.

\begin{definition}[Vertex spins]\defbookmark\label{def:spin}%
At a vertex $v$ label the four outgoing legs by
$\boldsymbol a=(s,e,n,w)$ in cyclic order. The tag $T_v$, the
one-site Hilbert space $h_v$ and the spin algebra $\Sl(R)$ are
\begin{align}
 T_v&=\begin{cases}T,&v\in I,\\ \one,&v\in B,\end{cases}
 &h_v&=\bigoplus_{s,e,n,w\in\Irr(\mathcal X)}
 \Hom_{\mathcal X}(\one,\underline T_v\otimes s\otimes e\otimes n\otimes w),
 \nonumber\\
 h_R&=\bigotimes_{v\in R}h_v,
 &\Sl(R)&=\End(h_R).
 \label{eq:spin-sites}
\end{align}
On each summand the inner product satisfies
$f^*g=\langle f,g\rangle\id_\one$.
\end{definition}

A basis vector $\ket{\alpha}_v$ specifies the four leg labels,
a summand of the central tag and an orthonormal fusion path with
all multiplicity indices. We keep distinct tag summands separate
even when their underlying objects share a simple summand. On the bottom row $T_v=\one$. The unpaired south leg there
carries the physical label $b=s$. Summing that label over simples
gives one copy of $V$ per bottom site. Throughout, $s,e,n,w$
stand for south, east, north and west.
Before imposing any checks we have an ordinary tensor product of
independent spins.

\input{spin-figure}

For a simple label $a$, write $a^\vee$ for its dual.
For each leg orientation fix a unitary identification of the chosen
representative of the dual class with the dual object. We use it
whenever we contract two matched legs.

\Needspace{11\baselineskip}
\begin{definition}[Bond matching]\defbookmark\label{def:bond}%
Orient horizontal bonds to the east and vertical bonds to the
north. For $\ell:v\to v'$, let $a_{v,\ell}(\alpha)$ be the label
on the leg of the basis vector $\ket{\alpha}_v$ that points
toward $v'$. Use the opposite leg at $v'$. The label projection
and the matching projection are
\begin{equation}
 \Pi_{\ell,v}^{a}=
 \sum_{\alpha:\,a_{v,\ell}(\alpha)=a}\ket{\alpha}_v\bra{\alpha}_v,
 \qquad
 Q_\ell=\sum_{a\in\Irr(\mathcal X)}
         \Pi_{\ell,v}^a\otimes\Pi_{\ell,v'}^{a^\vee}.
 \label{eq:site-matching}
\end{equation}
\end{definition}

\begin{remark}[Where the projections act]\label{rem:bond}
The projection $\Pi_{\ell,v}^a$ acts on the spin at $v$. It
keeps every fusion channel with label $a$ on the specified leg.
For a vertical bond, $Q_\ell$ compares the north label of the
lower spin with the south label of the upper spin. It keeps the
pair if the labels are dual. The bond carries no extra spin.
\end{remark}

\subsection{Evaluation with free boundary legs}\label{sec:disk}
Use standard solutions $R_a:\one\to a^\vee a$ and
$\bar R_a:\one\to aa^\vee$ of the conjugate equations, both with
squared norm $d_a$. Contract in tail-head order with $\bar R_a^*$
and use the pivotal mate in the opposite order. Use product duals in reverse order and the canonical unitary
pivotal identification $j_a:a\to a^{\vee\vee}$, so that
$\bar R_{a^\vee}=(1_{a^\vee}\otimes j_a)R_a$.
Even for a self-dual class we keep the two orientations distinct.
A leg is exposed when its bond would leave $R$, or when it points
south from $B$. Those on the physical bottom have just been
included in $V$. The others form the \emph{artificial rim} and
will meet other spins when we enlarge $R$. Read the rim from
the southwest corner, along the south side first, then east,
north and west, omitting physical bottom legs. Order the interior
tags by rows from bottom to top and from left to right within a row.

\begin{definition}[Disk space]\defbookmark\label{def:disk}%
For a rectangle $R$, let $\boldsymbol a$ label the exposed legs
on its artificial rim and let $X_{\boldsymbol a}$ be their ordered
tensor product. The physical south tags are excluded from this
product. The physical word $W_R$ and the disk space $\mathscr H_R$
are
\begin{equation}
 W_R=V^{\otimes |B\cap R|}\otimes
           \underline{T}^{\otimes |I\cap R|},\qquad
 \mathscr H_R=\bigoplus_{\boldsymbol a}
 \Hom_{\mathcal X}(\one,W_R\otimes X_{\boldsymbol a}).
 \label{eq:diskspace}
\end{equation}
\end{definition}

For the exterior patch $\Sigma\setminus R$ in Fig.~\ref{fig:spins},
where $\Sigma$ is the larger rectangle, keep all its rim legs in cyclic
order, including the two segments of physical row. The central tags can be
collected in a chosen gap of the rim.

To keep track of crossings, read the exposed legs in cyclic order
from the southwest corner. Write $S,E,N,W'$ for the four words
along the south, east, north and west sides. Let $u$ be the underlying
word of central tags. Thus $S$ includes the unpaired physical
labels when the rectangle touches the bottom.

During the calculation we use the order $S\,u\,E\,N\,W'$.
For an interior rectangle, $\gamma_{u,S}$ takes the order in
\eqref{eq:diskspace} to this order. For a touching rectangle the
physical bottom tags already form the initial word $S$.

\begin{definition}[Disk evaluation]\defbookmark\label{def:evaluation}%
The \emph{disk evaluation} $E_R:h_R\to\mathscr H_R$ is defined by
joining rectangles. At a vertex use $\gamma_{u,S}$ to pass from
\eqref{eq:spin-sites} to the order $S\,u\,E\,N\,W'$.
At each join assign zero to a mismatch. Contract matched legs by
spherical evaluation and keep the exposed legs in cyclic order.
Order the central tags by the following rules.
\begin{itemize}
\item For left and right pieces $l,r$, start with
$S_l\,u_l\,S_r\,u_r$. Apply $\gamma_{u_l,S_r}$. Interleave $u_l$
and $u_r$ in row order. Use $\gamma_{x,y}$ whenever a left tag $x$
must move to the right of a right tag $y$.
\item For bottom and top pieces $b,t$, start with
$S_b\,u_b\,E_b\,u_t\,E_t$ after contraction. Apply
$\gamma_{u_t,E_b}^{-1}$ to move $u_t$ to the left of $E_b$.
\end{itemize}
Return to the order of \eqref{eq:diskspace} and multiply by
\begin{equation}
 D_{\mathcal X}^{-f_R/2}\prod_{\ell\ \mathrm{internal}}\sqrt{d_{a_{\ell}}},
 \label{eq:weight}
\end{equation}
Here $f_R$ is the number of elementary squares in $R$ and
$a_\ell$ is the label at the tail of each matched bond.
\end{definition}

A join along $k$ consecutive bonds adds $k$ factors
$\sqrt{d_a}$ and $k-1$ elementary squares, giving the additional
factor $D_{\mathcal X}^{-(k-1)/2}$. Grouping columns reverses the
join, so it uses the inverse half-braiding. This fixes the sign for
the oriented square in Section~\ref{sec:onesquare}.

\hd{Independence of the rectangular cuts}
Three parallel pieces give the same ordering by the half-braiding
hexagon and the braid relation for row shuffles. For perpendicular
cuts label the four blocks southwest, southeast, northwest and
northeast by $A,B,C,D$, respectively. A coupon in a diagram is a box representing a morphism, with
one strand per tensor factor. The extra move in comparing the
two orders is a passage of the tags of $C$ past the southeast
coupon $b:\one\to Y_1Y_2$, with $Y_1=S_B u_B$ and $Y_2=E_B N_B W'_B$.
Writing $x=u_C$, the required identity is
\begin{equation}
 (\gamma_{x,Y_1}\otimes1_{Y_2})(1_x\otimes b)
   =(1_{Y_1}\otimes\gamma_{x,Y_2}^{-1})(b\otimes1_x).
 \label{eq:coupon-pass}
\end{equation}
This is naturality of $\gamma_{x,Y_1Y_2}$ at $b$, expanded by
the hexagon. On the column-first route $x$ passes the east legs
of $A$ and then $S_B,u_B$. On the row-first route it passes the
south legs of $D$ and the east legs of $B$. Moving the crossings with $E_A$ and $S_D$ through the paired caps
transfers them to $W'_B$ and $N_B$, respectively, with inverse crossings.
This leaves exactly \eqref{eq:coupon-pass}. For blocks with several
rows first use grouped coordinates on the four tag words and
restore the common row order at the end. The inner shuffles pass
through the block crossings by naturality. All dimension factors
are the same by \eqref{eq:weight}. Refining to a rectangular grid
now proves independence by moving any horizontal grid cut
through a column split with this identity and reassociating parallel
cuts until all horizontal cuts come first.

\hd{Moving the exit of a central strand}
In comparing disk contractions we may route a tag to a gap away
from a paired arc. Keep the tag over the ordinary strands, using
$\gamma$ going right and its inverse going left. With fixed ends
a deformation in the disk crosses only finitely many vertices
and bends, after subdivision in general position. At a vertex
use \eqref{eq:coupon-pass}, at a bend use naturality at a cup
or cap, and cancel opposite crossings. Moving an end past an
exposed leg gives the corresponding output half-braiding. A
crossing of two tags can be pushed to the output since their
braiding is a morphism in the center. These moves leave at most
a unitary on the exposed words, independent of the contracted
labels. The unitary cancels in $E_R^*E_R$. For operator inclusions
we retain the specified row order and all crossings.

\begin{definition}[Plaquette check]\defbookmark\label{def:plaquette}%
For an elementary square $p$, let $\operatorname{ev}_p$ be
the contraction in Definition~\ref{def:evaluation} without the
factor \eqref{eq:weight}. The \emph{plaquette check} is
\begin{equation}
 B_p=E_p^* E_p,\qquad
 (B_p)_{\beta\alpha}
 =\frac{\prod_{\ell\subset p}\sqrt{d_{a_{\ell}(\beta)}d_{a_{\ell}(\alpha)}}}{D_{\mathcal X}}
 \langle\operatorname{ev}_p(\beta),\operatorname{ev}_p(\alpha)\rangle .
 \label{eq:spin-plaquette}
\end{equation}
The matrix formula applies to matched basis vectors $\alpha,\beta$.
All entries involving an unmatched vector are zero.
\end{definition}

Here $E_R$ is a map of Hilbert spaces. Its adjoint reopens the
contracted bonds. We will show $E_RE_R^*=1$ on the disk space,
so $E_R^*$ embeds that space isometrically into the original spins.
The operator $B_p$ acts on the four vertex spins of $p$.
Different exposed labels give orthogonal outputs.

\begin{remark}[Normalization of the vertex inner product]\label{rem:weight}
Green et al.~\cite[Definition~3.1, Theorem~3.4 and Remark~3.5]{Green}
divide the categorical trace by the square root of the product
of the simple leg dimensions. To pass to their convention, bend
the central leg, which replaces its label by the dual. Then multiply
each unit vector by the fourth root of that product. This gives a
unitary map between the two inner products. At an internal leg the
two endpoints together contribute $\sqrt{d_a}$. At an exposed leg the
factor cancels against the output normalization. For a central tag
we use the dimension of the chosen simple central summand, even
if its underlying object is reducible.
\end{remark}

We give the projection and
commutation proofs in our coordinates, including the restriction
to the central unit at the physical boundary.

\subsection{From local projectors to the disk code}\label{sec:plaquette}
\para{Gluing across a cut}
Two disks meet along one interval of $k\ge1$ bonds. Put all tags
off this interval and write the two boundary words as $W X$ and
$X^\vee W'$. Here $X=X_{\boldsymbol a}=a_1\cdots a_k$ and
$X^\vee=a_k^\vee\cdots a_1^\vee$, using the fixed bond identifications.
Set
\[
 d_{\boldsymbol a}=\prod_{\ell} d_{a_{\ell}},\qquad
 H_q(W)=\Hom_{\mathcal X}(q,W),\qquad
 L_{q,\boldsymbol a}=\Hom_{\mathcal X}(q^\vee,X_{\boldsymbol a}).
\]
The simple object $q$ is a possible \emph{total charge} of $W$
when $H_q(W)\ne0$. The space $H_q(W)$ records the different ways
the labels in $W$ can fuse to $q$.
On maps from a simple $b$ use $f^*g=\langle f,g\rangle\id_b$.
For an isometry $\alpha\in L_{q,\boldsymbol a}$ put
$\bar\alpha=(\alpha^\vee)^*j_q:q\to X^\vee$. With $u\in H_q(W)$
and $v\in H_{q^\vee}(W')$ use the coordinates
\[
  (u\otimes\alpha)\frac{\bar R_q}{\sqrt{d_q}},
  \qquad
  (\bar\beta\otimes v)\frac{\bar R_q}{\sqrt{d_q}},
  \qquad
  (u\otimes v)\frac{\bar R_q}{\sqrt{d_q}}
\]
on the first, second and joined disks respectively. Here $\beta$
ranges independently over the same cut basis as $\alpha$.
These resolutions are unitary by orthogonality, semisimplicity
and the cup norms. The contraction is diagonal because
\[
  \bar R_X^*(\alpha\otimes\bar\beta)
       =\langle\beta,\alpha\rangle R_q^* .
\]
Indeed moving $\beta$ through the cap gives $\beta^*\alpha$ on
$q^\vee$. Distinct simple totals give zero. For equal basis labels the two input cups contribute $1/d_q$.
The cap between them gives
\[
 (1_q\otimes R_q^*\otimes1_{q^\vee})(\bar R_q\otimes\bar R_q)
 =\bar R_q
\]
by the conjugate equation. Dividing by $d_q$ and rewriting the
remaining cup as $\sqrt{d_q}$ times the normalized output cup gives
the coefficient $1/\sqrt{d_q}$. This uses no identification
of the two cups and no triviality of Frobenius--Schur indicators.

Each join used below creates $k-1$ new squares. Let $G_k$ be the map from the tensor product of the two disk
spaces to the joined disk space, including the weight for these
new squares and bonds. Write $\mathcal B(L)$ for an orthonormal
basis of $L$. In the normalized coordinates above, the adjoint is
\begin{equation}
 G_k^*(u\otimes v)=
 \sum_{\boldsymbol a}\sum_{\alpha\in\mathcal B(L_{q,\boldsymbol a})}
 \sqrt{\frac{d_{\boldsymbol a}}{D_{\mathcal X}^{\,k-1}d_q}}\,
 (u\otimes\alpha)\otimes(\bar\alpha\otimes v).
 \label{eq:schmidt}
\end{equation}
The sum pairs an orthonormal basis with its conjugate, so a unitary
basis change in any multiplicity space cancels. The squared coefficients sum to one because
\begin{equation}
 \sum_{\boldsymbol a}d_{\boldsymbol a}\dim L_{q,\boldsymbol a}
       =D_{\mathcal X}^{\,k-1}d_q.
 \label{eq:schmidtweight}
\end{equation}
For fusion multiplicities $N_{ab}^c=\dim\Hom(c,ab)$, rigidity
gives $\sum_b d_b N_{ab}^c=\sum_b d_b N_{a^\vee c}^b
=d_a d_c$. Hence the $k$-th power of $\sum_a d_a a$ in the fusion
ring with real coefficients is $D_{\mathcal X}^{k-1}\sum_a d_a a$.
Read off the coefficient of $q^\vee$.
Distinct output basis vectors have orthogonal images under
$G_k^*$, since their totals or their uncontracted paths differ.
The norm calculation thus gives $G_kG_k^*=1$. On unmatched cut words $G_k$ is zero.

A single vertex is already a disk space. Joining rows and then
rectangles proves $E_RE_R^*=1$, so $B_p$ is an orthogonal
projection. The gluing identity in these coordinates is
\[
       E_{\rm union}=\mathcal U\,G_k(E_{\rm left}\otimes E_{\rm right}),
\]
where the smaller evaluations use the off-cut positions and
$\mathcal U$ restores the declared order of the uncontracted
words. The U-shaped exterior of Fig.~\ref{fig:spins} is made by
attaching its side strips to the top cap. More explicitly, divide
the lower part of the whole rectangle into left strip, $R$, and
right strip. Put their tags just after their respective south
words and the tags of the cap in the gap at its southeast corner.
All these positions lie on the outer arc of the corresponding
piece, away from all joining bonds. Before the final regrouping
one may contract the cap with the two side strips first, then
close the three sides of $R$, or join the lower pieces first
and then the cap. These are the same planar contractions, with
the same weights. This proves the factorization for the bent cut
without an assumption about an annular code.

\input{adjacent}
\hd{Commutation, including at one shared vertex}
Every $B_p$ is diagonal in its exposed leg labels and in the
central summand at each vertex, because the corresponding outputs
are orthogonal. Hence it commutes with every matching test and
tag test. For two distinct overlapping squares restrict first to
matching on the union of their perimeters. On any other matching
sector at least one of the two projections vanishes.

Use the three pieces $L,C,R$ of Fig.~\ref{fig:overlap}.
Each piece is a tree. For one bond, $L_{q,a}$ is nonzero
only at $a=q^\vee$, where it is one dimensional. Equation~\eqref{eq:schmidt}
has coefficient one. Inductively tree evaluation is unitary on
the matched space. At $C$ the two cuts are disjoint arcs, each of two consecutive
legs. Place its central tags in a gap between them. For the
diagonal pair this is a choice of gap at one vertex. The exit
changes justified by \eqref{eq:coupon-pass} can be made separately
for evaluating each square, since output unitaries cancel in
$E_p^*E_p$. Thus the \emph{input} coordinates at $C$ can be the
same for both squares.

More explicitly, in cyclic order write the word at $C$ as
$A X_{\boldsymbol a} B X_{\boldsymbol b}$, where $A,B$ include
all remaining letters. The simultaneous resolution is the unitary
\[
 \begin{gathered}
 \bigoplus_{q,t}
 \Hom(q,X_{\boldsymbol a})\otimes \Hom(t,X_{\boldsymbol b})
 \otimes\Hom(\one,AqBt)
 \ \longrightarrow\ \Hom(\one,A X_{\boldsymbol a} B X_{\boldsymbol b}),\\
 \alpha\otimes\beta\otimes y\longmapsto
 (1_A\otimes\alpha\otimes1_B\otimes\beta)y .
 \end{gathered}
\]
Indeed orthonormal bases in the first two factors are isometries
resolving the two identities. The residual path $y$ need not factor. If the two totals across a cut do not
match dually, its gluing projection vanishes. On matching totals
$q,q^\vee$ the operator on the cut multiplicities is the rank-one
projection onto
\begin{equation}
  \sum_{\boldsymbol a,\alpha}
    \sqrt{\frac{d_{\boldsymbol a}}{D_{\mathcal X} d_q}}\,
           |\boldsymbol a,\alpha\rangle\otimes
           |\boldsymbol a^\vee,\bar\alpha\rangle ,
 \qquad |\boldsymbol a|=2 .
 \label{eq:cutprojection}
\end{equation}
Indeed \eqref{eq:schmidt} inserts exactly this unit vector with
the remaining paths unchanged. The other cut's basis isometry
can be inserted before or after this operation because it acts
on uncontracted legs. Thus in the simultaneous resolution one
projection acts on the first pair of multiplicities and the other
on the second, each as the identity on the residual path. They
commute, also after the sum over totals. Disjoint squares commute
by spin locality.

\emph{Local completeness.} For any rectangle the simultaneous constraint
projection is
\begin{equation}
 \mathsf P_R=\prod_{\ell\subset R}Q_{\ell}\prod_{p\subset R}B_p=E_R^*E_R.
 \label{eq:spin-projector}
\end{equation}
We prove this by comparing kernels. Since the checks commute,
the kernel of their product is the sum of their kernels.
A mismatch already gives zero evaluation, so we may restrict
to the subspace where all bonds match. On the matched subspace a failure of one square evaluation
gives zero total evaluation. Indeed two horizontal and two vertical
cuts isolate that square, so the full contraction factors through
its evaluation. Thus the span
of local failure spaces lies in $\ker E_R$. Conversely work modulo that
span. On any one square one can require its top internal bond to carry
the unit while retaining any prescribed evaluation with all external
legs unchanged. Cutting that bond makes a tree. On matched labels tree evaluation is
unitary by the $k=1$ case of Eq.~\eqref{eq:schmidt}, and the square
introduces only the nonzero scalar $D_{\mathcal X}^{-1/2}$ on this subspace.
Replacing a tensor by this representative changes it by a vector in
$\ker E_p$.

Do this row by row from top to bottom. Within a row the top bonds are distinct, and a square in a
lower row cannot touch any of those bonds. Each replacement
preserves the exposed labels. Consequently all the earlier unit
assignments and all bond matchings survive the next replacement. What remains is the spanning tree of
vertical columns joined along the lowest row, with the deleted bonds
carrying the unit. Deleting unit legs leaves tree evaluation times the nonzero
factor $D_{\mathcal X}^{-f_R/2}$, which is injective. Any vector of zero total
evaluation therefore vanishes modulo the local failure spaces. Taking
orthogonal complements proves Eq.~\eqref{eq:spin-projector}. This proof
also covers strips one site wide, for which there are no squares.

Fixing all artificial rim legs but one to $\one$ detects each simple
total in $W_R$ by taking its dual at that port. The free rim is retained
in every subsequent local-operator test.

%% file: spin-figure.tex
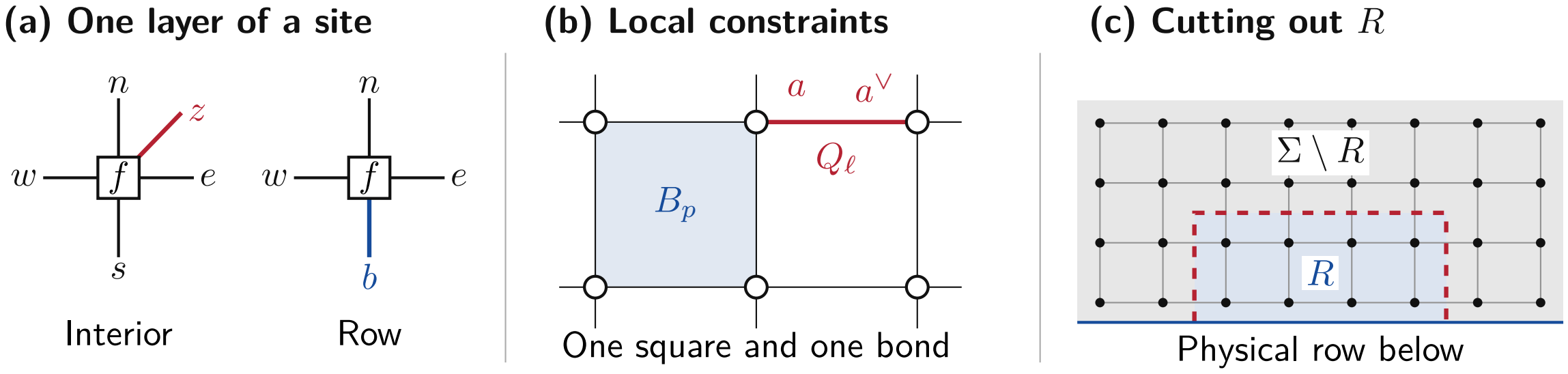
\begin{figure}[!ht]
\centering
\begin{tikzpicture}[x=1cm,y=1cm,font=\sffamily\small,
 every node/.style={inner sep=1.2pt}, h/.style={draw=ink,fill=white,thick}]
 \node[anchor=west,text=ink,font=\sffamily\small\bfseries] at (0,3.28) {(a) One layer of a site};
 \node[anchor=west,text=ink,font=\sffamily\small\bfseries] at (5.23,3.28) {(b) Local constraints};
 \node[anchor=west,text=ink,font=\sffamily\small\bfseries] at (10.52,3.28) {(c) Cutting out \(R\)};
 \draw[ink!35] (4.92,.0)--(4.92,3.0) (10.10,0)--(10.10,3.0);
 \begin{scope}[shift={(1.17,1.79)}]
   \draw[ink,thick] (-.73,0) node[left]{\(w\)} -- (.73,0) node[right]{\(e\)};
   \draw[ink,thick] (0,.77) node[above]{\(n\)} -- (0,-.77) node[below]{\(s\)};
   \draw[netred,very thick] (0,0)--(.61,.63)node[right]{\(z\)};
   \filldraw[h] (-.2,-.2) rectangle (.2,.2);
   \node at (0,0) {\(f\)};
   \node at (0,-1.50){Interior};
 \end{scope}
 \begin{scope}[shift={(3.60,1.79)}]
   \draw[ink,thick] (-.73,0) node[left]{\(w\)} -- (.73,0) node[right]{\(e\)};
   \draw[ink,thick] (0,.77) node[above]{\(n\)} -- (0,0);
   \draw[netblue,very thick] (0,0)--(0,-.77) node[below]{\(b\)};
   \filldraw[h] (-.2,-.2)rectangle(.2,.2);
   \node at (0,0){\(f\)};
   \node at (0,-1.50){Row};
 \end{scope}
 \begin{scope}[shift={(5.54,.69)}]
 \fill[netblue!13] (.25,.04)rectangle(1.81,1.64);
 \foreach \x in {.25,1.81,3.37}{\draw[ink] (\x,-.36)--(\x,2.1);}
 \foreach \y in {.04,1.64}{\draw[ink] (-.10,\y)--(3.8,\y);}
 \draw[netred,very thick] (1.81,1.64)--(3.37,1.64);
 \node[text=netred] at (2.20,1.97){\(a\)};
 \node[text=netred] at (2.96,1.97){\(a^\vee\)};
 \node[text=netred] at (2.59,1.28){\(Q_\ell\)};
 \node[text=netblue] at (1.03,.84){\(B_p\)};
 \foreach \x in {.25,1.81,3.37}{\foreach \y in {.04,1.64}{\filldraw[h] (\x,\y) circle(3pt);}}
 \node at (1.81,-.55){One square and one bond};
 \end{scope}
 \begin{scope}[shift={(10.68,.58)},x=.61cm,y=.58cm]
 \fill[ink!10](-.36,-.33)rectangle(7.36,3.38);
 \fill[netblue!15] (1.5,-.33) rectangle (5.5,1.5);
 \foreach \x in {0,...,7} {\draw[ink!45](\x,0)--(\x,3);}
 \foreach \y in {0,...,3} {\draw[ink!45](0,\y)--(7,\y);}
 \foreach \x in {0,...,7}{\foreach \y in {0,...,3}{\fill[ink](\x,\y)circle(1.3pt);}}
 \draw[netred,very thick,dashed] (1.5,-.33)--(1.5,1.5)--(5.5,1.5)--(5.5,-.33);
 \draw[netblue,thick](-.36,-.33)--(7.36,-.33);
 \node[fill=white,text=netblue] at (3.5,.5){\(R\)};
 \node[fill=white,text=ink]at (3.5,2.5){\(\Sigma\setminus R\)};
 \node at (3.5,-.82){Physical row below};
 \end{scope}
\end{tikzpicture}
\caption{\label{fig:spins}One spin layer. (a) The fusion path $f$ includes an
interior tag summand $z$ or a physical south label $b$.
(b) The bond check $Q_\ell$ tests for dual site labels $a,a^\vee$.
The square check $B_p$ acts on the four corner spins.
(c) Removing $R$ from the larger patch $\Sigma$ cuts eight bonds.
The gray exterior is itself a disk.}
\end{figure}

%% file: adjacent.tex
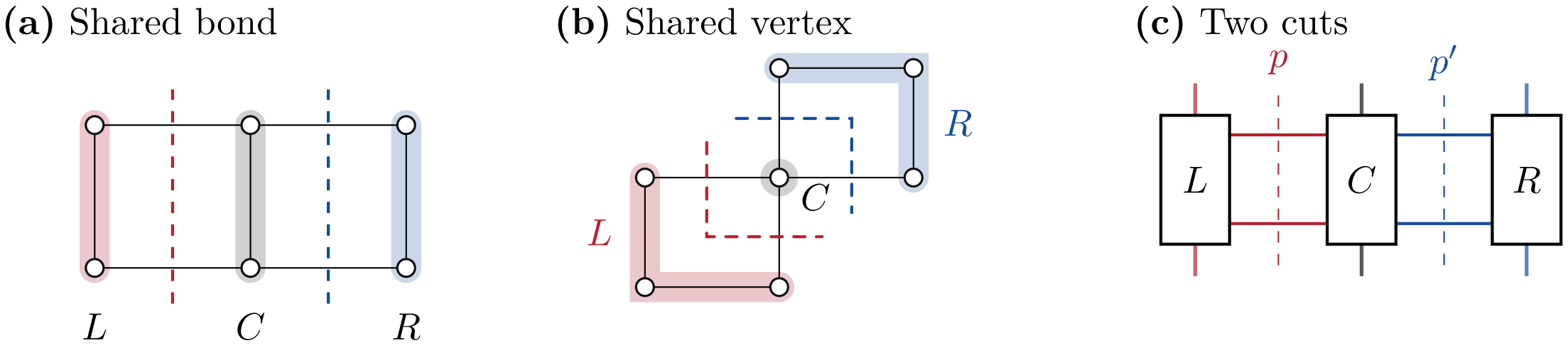
\begin{figure}[htbp]
\centering
\begin{tikzpicture}[x=1.09cm,y=.94cm,font=\small,vertex/.style={circle,fill=white,draw=ink,line width=.6pt,minimum size=4.7pt,inner sep=0pt}]
 \node[anchor=west] at (-.7,2.95) {\textbf{(a)} Shared bond};
 \node[anchor=west] at (4.02,2.95) {\textbf{(b)} Shared vertex};
 \node[anchor=west] at (8.97,2.95) {\textbf{(c)} Two cuts};
 \begin{scope}[shift={(0.22,.54)},x=1.45cm,y=1.33cm]
 \draw[netred!25,line width=8pt,line cap=round] (0,0)--(0,1);
 \draw[black!18,line width=8pt,line cap=round] (1,0)--(1,1);
 \draw[netblue!22,line width=8pt,line cap=round] (2,0)--(2,1);
 \draw (0,0) rectangle (2,1) (1,0)--(1,1);
 \foreach \x/\col in {.5/netred,1.5/netblue}{\draw[\col,dashed,thick] (\x,-.25)--(\x,1.25);}
 \foreach \x/\l in {0/L,1/C,2/R}{\foreach \y in {0,1}\node[vertex] at (\x,\y) {}; \node at (\x,-.41) {$\l$};}
 \end{scope}
 \begin{scope}[shift={(4.92,.35)},x=1.25cm,y=1.02cm,line cap=round]
 \draw[netred!25,line width=8pt] (0,1)--(0,0)--(1,0);
 \draw[netblue!22,line width=8pt] (1,2)--(2,2)--(2,1);
 \fill[black!18] (1,1)circle(5pt);
 \draw (0,0) rectangle (1,1) (1,1) rectangle (2,2);
 \draw[netred,thick,dashed] (.46,1.32)--(.46,.46)--(1.32,.46);
 \draw[netblue,thick,dashed] (.68,1.54)--(1.54,1.54)--(1.54,.68);
 \foreach \x/\y in {0/1,0/0,1/0,1/1,1/2,2/2,2/1}\node[vertex] at (\x,\y){};
 \node[netred] at (-.34,.5) {$L$};\node at (1.27,.82) {$C$};\node[netblue] at (2.33,1.5) {$R$};
 \end{scope}
 \begin{scope}[shift={(9.62,.35)},x=1.21cm,y=1.02cm]
 \draw[netred!70,line width=1pt] (0,.1)--(0,1.86);
 \draw[netblue!70,line width=1pt] (2.55,.1)--(2.55,1.86);
 \draw[black!65,line width=1pt] (1.28,.1)--(1.28,1.86);
 \foreach \x/\c in {.64/netred,1.915/netblue}{
   \draw[\c,thick] ({\x-.63},.58)--({\x+.63},.58) ({\x-.63},1.39)--({\x+.63},1.39);
   \draw[dashed,\c] (\x,.20)--(\x,1.79);
 }
 \foreach \x/\l in {0/L,1.28/C,2.55/R}{
  \node[draw,fill=white,thick,minimum width=6.4mm,minimum height=12mm] at (\x,.98){$\l$};}
 \node[netred] at (.64,2.05) {$p$};\node[netblue] at (1.915,2.05) {$p'$};
 \end{scope}
\end{tikzpicture}
\caption{\label{fig:overlap}Two plaquette checks on the original spins.
The shaded trees have no internal square. The dashed lines cut two
bonds each. Contracting each tree gives (c) in both cases. The two
arcs on $C$ are resolved separately, with all omitted external legs
retained. The letters $L,R$ name the two outer pieces, independently
of their orientation in the lattice.}
\end{figure}

%% file: logical.tex
\section{The maximal logical net of the disk construction}\label{sec:logical}

\subsection{The path net and its microscopic realization}\label{sec:logicalstatement}
Keep the data of Section~\ref{sec:sites}. Write $r=|R\cap B|$,
$m=|R\cap I|$, $U_R=A_0^{\otimes m}$ and $L_R=V^{\otimes r}$.
The physical word of \eqref{eq:diskspace} is $W_R=L_R\Phi(U_R)$.
\begin{subequations}\label{eq:full-def}
\begin{definition}[Single-layer path net]\defbookmark\label{def:path}%
The \emph{single-layer path net} assigns to $R$ the algebra
\begin{equation}
 \Fl(R)=
 \begin{cases}
 \End_\Ka(U_R),&r=0,\\
 \End_{\mathcal X}(W_R),&r>0 .
 \end{cases}
 \label{eq:full-layer}
\end{equation}
Use the order in \eqref{eq:diskspace}. To group rows, concatenate
their words. To group columns, move each earlier right letter $y$
past each later left letter $x$ by
$\gamma_{x,y}^{-1}:y\underline x\to\underline x y$.
For an interior rectangle use the inverse braiding in $\Ka$.
For $R\subseteq\Sigma$, let $g_{\Sigma,R}$ be the resulting map
that groups the letters of $R$ into one block. Set
\begin{equation}
 \iota_{\Sigma,R}(a)=g_{\Sigma,R}^*(1\otimes a\otimes1)g_{\Sigma,R}.
 \label{eq:full-inclusion}
\end{equation}
When $R$ is interior and $\Sigma$ touches $B$, replace $a$ on the
right by $\Phi(a)$.
\end{definition}

For a touching rectangle, semisimplicity gives the block decomposition
\[
 \End_{\mathcal X}(W_R)\simeq
 \bigoplus_{q\,:\,H_q(W_R)\ne0}\End_{\C}\!\bigl(H_q(W_R)\bigr),
 \qquad H_q(W_R)=\Hom_{\mathcal X}(q,W_R),
\]
where $q$ ranges over simple objects of $\mathcal X$. Thus each
matrix block acts on the fusion paths of one total charge $q$.
This interpretation comes from the path space in this model.

The inclusions are those of the enriched net in
\cite[Def.~4.19]{JNP}. In a column crossing the later left letter
$x$ is always an interior tag. Refining
a crossed block uses the hexagon. Two orders of exposing $R$ differ
by braid relations and crossings of entire blocks past a matrix,
which cancel by naturality. For a touching matrix an external tag
crosses its entire word and naturality holds in that word. A
separating row or column cut gives locality. The unit summands and
faithfulness of $\Phi$ give injectivity.

For the spin checks of Section~\ref{sec:spin} also consider the
single-collar test, with $R^+=R^{+1}$,
\begin{equation}
 \widehat F_{\rm lay}(R)=
 \{O\in\Sl(R):[O\otimes1,\mathsf P_{R^+}]=0\}.
 \label{eq:local-rule}
\end{equation}
\end{subequations}
Every bond or square meeting $R$ lies in $R^+$, including a
square that meets $R$ in a single corner. For any larger $\Sigma$,
$\mathsf P_\Sigma$ is $\mathsf P_{R^+}$ times the remaining
commuting checks. Those remaining checks are disjoint from $R$.
Thus the test implies eventual reduction in
Definition~\ref{def:maximal}.

\medskip\noindent\phantomsection\label{loc:diskreal}\textbf{Disk realization theorem.}
\emph{For the matching and square checks,
$\mathfrak M_C(R)\simeq\Fl(R)$ with the inclusions
\eqref{eq:full-inclusion}. Every logical action has a representative
on its original support passing even \eqref{eq:local-rule}.}

We first prove a fact about the path net alone. It will control
the support in the converse direction of the theorem.

\subsection{Exact exterior duality for the path net}\label{sec:exterior}
Write $M=\Fl$. We claim
\begin{equation}
          M\cap D_M(R)'=M(R)\quad\text{for every rectangle }R.
 \label{eq:exactall}
\end{equation}
Locality gives one inclusion. For the other, approximate
$a\in D_M(R)'\cap M$ within $\epsilon$ by $b$ in a larger
touching rectangle. First remove any excess above $R$, then the
two side strips. The strips removed at each step span the whole
perpendicular direction of the current rectangle.

\hd{The transfer estimate}
Let $E$ be such a strip with physical word $Y$. Add an equally sized
copy $E'$ just beyond it. Call the chosen tensor product of unit summands of $Y$ its
\emph{empty} summand, and let $i:\one\to Y$ be its isometric
inclusion. Order the factors as old strip followed by new strip.
The partial isometry $v$ below moves an arbitrary word on the
old strip to the empty copy and leaves the old strip empty,
\[
 v=(i\otimes1_Y)(1_Y\otimes i^*),\qquad
 v^*v=1_Y\otimes ii^*,\quad vv^*=ii^*\otimes1_Y.
\]
Use the other order if the fresh copy is on the left. For a
top strip this is an interior morphism in $\Ka$, and for a side
strip it is a morphism in $\mathcal X$. It lies in $M(E\cup E')$,
hence commutes with $a$. In the grouped coordinates old and fresh
are consecutive. Compress $b$ to an empty old strip to get $b_0$.
On the initial space with the fresh strip empty, the compressions of
$b$ and $v^*bv$ are respectively $b$ and the padded $b_0$. Indeed
on the initial and final copies every crossing with a padded letter
is an identity. More explicitly, let $J$ insert the empty new strip and
suppress identities on the spectator sites. Then $v^*vJ=J$ and
\[
 J^*v^*[v,b]J=J^* b J-(vJ)^*b(vJ)=b-\iota(b_0).
\]
The symbol $\iota$ here pads the compressed matrix back to the
original rectangle. Compression by $J$ has norm at most one.
Since $[a,v]=0$ and $\|[b-a,v]\|\le 2\|b-a\|$, this proves
\begin{equation}
 \|b-\iota(b_0)\|\le\|v^*[v,b]\|\le\|[b,v]\|\le2\|a-b\|.
 \label{eq:peel}
\end{equation}
By the triangle inequality
$\|a-\iota(b_0)\|\le\|a-b\|+2\|a-b\|$. We remove a whole strip
at once, so the factor of three is incurred at most three times,
independently of the volume. For a touching $R$
this gives distance at most $27\epsilon$ from the closed algebra
$M(R)$, as required.

\hd{Why the two directions below an interior window matter}
For an interior $R$, a strip $E$ below $R$ remains. Write the resulting
approximant as $b\in\End_{\mathcal X}(Y_E\otimes\Phi U_R)$, with $Y_E$ the
bottom strip word, and $z$ its compression to empty $E$. Transfer
$E$ first to a fresh copy on the left, then in a separate calculation
to one on the right. Pad the sites over the copy with units. In lower-row order the left enlargement
has word $Y_{E'}Y_E\Phi U_R$, on which the old $b$ acts as
$1\otimes b$. On the right it has word $Y_E Y_{E'}\Phi U_R$,
with old action
\[
 (1_{Y_E}\otimes\gamma_{U_R,Y_{E'}})(b\otimes1_{Y_{E'}})
                         (1_{Y_E}\otimes\gamma_{U_R,Y_{E'}}^{-1}).
\]
Here we have grouped the two lower words first, with all new
upper sites empty. The two lower transfers belong to the exterior.
Compression to their initial spaces therefore gives, writing
$\gamma=\gamma_{U_R,Y_E}$,
\begin{align}
 \|b-1_{Y_E}\otimes z\|&\le2\|a-b\|,\nonumber\\
 \|b-\gamma(z\otimes1_{Y_E})\gamma^{-1}\|&\le2\|a-b\|.
 \label{eq:twosides}
\end{align}
After the first three removals $b$ lies in one fixed window,
the vertical hull of $R$ down to the row. Letting $\epsilon\to0$
gives a norm limit there and a limit of its empty compressions $z$.
Consequently $(1_{Y_E}\otimes z)\gamma=\gamma(z\otimes1_{Y_E})$. One row site of $E$ contains every simple
of $\mathcal X$ and all other sites can be empty. For a simple $y$ choose an isometry $t:y\to Y_E$ at that site.
Precompose the relation with $1\otimes t$ and postcompose it
with $t^*\otimes1$. Naturality gives
$(1_y\otimes z)\gamma_{U_R,y}=\gamma_{U_R,y}(z\otimes1_y)$.
Direct sums give the same relation for every object of $\mathcal X$. Thus $z$ is a morphism in $Z(\mathcal X)$,
and fullness of $\Phi^Z$ places it in $\End_{\Ka}(U_R)$.
A one-sided argument could incorrectly admit all of $\End_{\mathcal X}(\Phi U_R)$.

\subsection{Lifting and recovering all local actions}\label{sec:lifting}
\begin{proof}[Proof of the disk realization theorem]
\emph{Every path operation has a lift.}
Write $m_R(a)$ for postcomposition by $a\otimes\id_{X_{\boldsymbol a}}$
on each summand of Eq.~\eqref{eq:diskspace}. Here
use $a\in\End_{\mathcal X}(W_R)$ for a window meeting $B$.
In an interior window apply $\Phi$ to $a\in\End_\Ka(U_R)$.
Its image consists exactly of those endomorphisms intertwining
the half-braiding, by full faithfulness of $\Phi^Z$. We impose
no fullness condition on the forgetful functor.
Define the matrix on precisely the spins in $R$ by
\begin{equation}
 \Gamma_R(a)=E_R^*m_R(a)E_R,\qquad \Gamma_R(1)=\mathsf P_R .
 \label{eq:spin-lift}
\end{equation}
The identity $E_RE_R^*=1$ implies
$\Gamma_R(a)\Gamma_R(b)=E_R^*m_R(ab)E_R$. Thus $\Gamma_R$ is
a $*$-homomorphism into the corner
$\mathsf P_R\Sl(R)\mathsf P_R$, whose identity is $\mathsf P_R$. For $\Sigma\supset R$ one has
\begin{equation}
 E_\Sigma(\Gamma_R(a)\otimes 1)
    =m_\Sigma(\iota_{\Sigma,R}(a))E_\Sigma.
 \label{eq:spin-naturality}
\end{equation}
For a single split use $E_R\Gamma_R(a)=m_R(a)E_R$.
Interior matrices act on $u$ and commute through its crossings
with all exposed legs by the center intertwiner condition. On
touching rectangles they act on $S u$. At a column join this
word stays intact until the last ungrouping. If it is on the
right, the left central word crosses its south letters and then
interleaves with the remaining central tags. The south crossing
and the interleaving together are exactly the inverse of the
grouping in \eqref{eq:full-inclusion}. Thus conjugating the
inserted matrix gives the indicated inclusion even when the
matrix mixes south and central letters. At a row join a touching
piece can only be the lower one. Its physical word is unchanged,
and the top tags cross only its ordinary east legs. Neither move
asks a general touching matrix to intertwine a half-braiding.
The identities hold on unmatched inputs too, since the inserted
matrices leave every paired exposed label unchanged and both
sides kill the kernel of the small evaluation. Iteration proves
Eq.~\eqref{eq:spin-naturality}. Apply it also to $a^*$ to obtain
$[\Gamma_R(a),\mathsf P_\Sigma]=0$, in particular membership in $\widehat F_{\rm lay}(R)$.

\emph{No extra local matrix survives.}
Fix an arbitrary spin matrix $O\in\Sl(R)$.
First we compute the compression of $O$ to the code on a
larger rectangle. We allow $O$ to take vectors out of the code
at this step. We claim that there is a unique
$\chi_R(O)\in\Fl(R)$ with the following property. There is a
touching rectangle $\Sigma_0\supseteq R$ such that, for all
$\Sigma\supseteq\Sigma_0$,
\begin{equation}
 E_\Sigma(O\otimes1)E_\Sigma^*
    =m_\Sigma\!\left(\iota_{\Sigma,R}(\chi_R(O))\right).
 \label{eq:spin-full}
\end{equation}
First suppose $R$ meets the bottom row. We can take
$\Sigma_0=R^{+1}$. For any $\Sigma\supseteq\Sigma_0$ the region
$\Sigma\setminus R$ is
the U-shaped disk of Fig.~\ref{fig:spins}. The seam has
$k=\mathrm{width}(R)+2\,\mathrm{height}(R)$ bonds. Fix the remote rim
labels of $\Sigma$. Glue using Eq.~\eqref{eq:schmidt}, with $W=W_R$.
The second word $W'$ includes all exterior tags and remote legs. On this
side the operator is the identity. The two copies of the exterior cut
basis in a matrix element must therefore have identical
$q,\boldsymbol a,\alpha$. The exterior disk coisometry cancels exactly.

In detail, put $\widetilde O=E_ROE_R^*$ and let
$j_{q,\boldsymbol a,\alpha}:H_q(W_R)\to\mathscr H_R$ be the isometry
$u\mapsto (u\otimes\alpha)\bar R_q/\sqrt{d_q}$
into the summand labelled by $\boldsymbol a$. In a matrix
element of $\widetilde O\otimes 1$ between two vectors of
\eqref{eq:schmidt}, the second factors have inner product
\[
 \delta_{qq'}\delta_{\boldsymbol a,\boldsymbol a'}
 \delta_{\alpha\alpha'}\langle v,v'\rangle
\]
on matching totals, and zero for unequal totals. Thus each
surviving coefficient is the square of a coefficient in
\eqref{eq:schmidt}. We get
\begin{equation}
 \chi_R(O)_q=
 \sum_{\boldsymbol a,\alpha}
 \frac{d_{\boldsymbol a}}{D_{\mathcal X}^{\,k-1}d_q}
 j_{q,\boldsymbol a,\alpha}^*\widetilde O j_{q,\boldsymbol a,\alpha}
 \quad\text{on }H_q(W_R).
 \label{eq:spin-average}
\end{equation}
For fixed total charge $q$, the matrix is independent of $\Sigma$
and of the labels on its outer rim. Put $a=\bigoplus_q\chi_R(O)_q$ in $\End_{\mathcal X}(W_R)$.
In the three-sided cut coordinates we have
\[
 G_k(\widetilde O\otimes1)G_k^*
             =G_k(m_R(a)\otimes1)G_k^*.
\]
The same output unitary conjugates the two sides. The right side
then represents the local lift of $a$ by \eqref{eq:spin-naturality}.
One free port detects
every total in $W_\Sigma$, so $m_\Sigma$ is faithful. Since padding
by the empty tags is faithful as well, this proves uniqueness.

For $R$ strictly inside, temporarily extend it down to the physical row
to form $K$. Apply the result just proved to $O\otimes 1_{K\setminus R}$.
For every rectangle $U$ disjoint from $R$, the spin operator commutes with
$\Gamma_U(b)$ for every $b\in \Fl(U)$. Choose a common $\Sigma$.
Put $P=\mathsf P_\Sigma$ and $T=\Gamma_U(b)$, with identities
on the other spins. Since $[T,P]=0$,
\[
 [POP,PTP]=P[O,T]P=0 .
\]
Here $[O,P]$ may be nonzero. By faithfulness
the answer in $\Fl(K)$ commutes with every $\Fl(U)$. The two-sided exterior
test of Section~\ref{sec:exterior} puts it in $\Fl(R)$ itself.
This use of the boundary in the proof costs no support in the answer.
For any two windows, computing both answers in a common
larger patch and using faithfulness also shows that $\chi$ respects
identity padding, even before restricting its domain.

\para{The faithful quotient}
Let $O,O'$ satisfy the commutation test in \eqref{eq:maximal}.
Choose $\Sigma_0$ large enough for both tests and for
\eqref{eq:spin-full}. For $\Sigma\supseteq\Sigma_0$, the reason compression now
preserves multiplication is that $O'$ takes the code into itself.
Indeed $\mathsf P_\Sigma O'E_\Sigma^*=O'E_\Sigma^*$ gives
\[
 E_\Sigma OO'E_\Sigma^*
   =E_\Sigma O\mathsf P_\Sigma O'E_\Sigma^*
   =(E_\Sigma OE_\Sigma^*)(E_\Sigma O'E_\Sigma^*).
\]
Equation~\eqref{eq:spin-full} and faithfulness then give
$\chi_R(OO')=\chi_R(O)\chi_R(O')$, with the analogous adjoint
identity. For these representatives,
\[
   \chi_R(O)=0\ \Longleftrightarrow\
   \mathsf P_\Sigma O\mathsf P_\Sigma=0\text{ eventually}
   \ \Longleftrightarrow\ O\mathsf P_\Sigma=0\text{ eventually}.
\]
Touching rectangles are cofinal, and every rectangle containing a
fixed touching patch is itself touching. Thus the test is exactly
\eqref{eq:maximal}. Conversely $\chi_R\Gamma_R=\id$ and every
$\Gamma_R(a)$ already passes \eqref{eq:local-rule}. Both quotients
therefore give the same net at the original support.
The lift is unital into a corner. The quotient is unital with
the logical identity.
\end{proof}

%% file: localization.tex
\section{Two Fibonacci layers and four subnets}\label{sec:local}

\subsection{The spins and the full logical net \texorpdfstring{$F$}{F}}\label{sec:fibspins}
Specialize Sections~\ref{sec:spin} and~\ref{sec:logical} to the Fibonacci fusion category $\Ya$ with simple objects $\one,\tau$ and
$\tau^2=\one\oplus\tau$. Put $\varphi=(1+\sqrt5)/2$. Write $V=\one\oplus\tau$, $d_\tau=\varphi$,
$D_{\mathcal Y}=1+\varphi^2$. In the usual unitary gauge the nontrivial
recoupling matrix and the positive exchanges are
\begin{equation}
 \mathsf F^{\tau\tau\tau}_\tau=
 \begin{pmatrix}\varphi^{-1}&\varphi^{-1/2}\\
 \varphi^{-1/2}&-\varphi^{-1}\end{pmatrix},\qquad
 R^{\tau\tau}_{\one}=e^{-4\pi i/5},\qquad R^{\tau\tau}_\tau=e^{3\pi i/5}.
 \label{eq:fibdata}
\end{equation}
Here $\mathsf F$ is the recoupling matrix in the order $\one,\tau$. The one-dimensional associators and unit
crossings are identities. The positive braided category is $\Cat$, with braiding $\beta$.
In $Z(\Ya)$ set $j_+(a)=(a,\beta_{a,-})$ and
$j_-(a)=(a,\beta_{-,a}^{-1})$. These lifts centralize each other.
In one layer of \eqref{eq:spin-sites} take
\[
 \mathcal X=\Ya,\qquad \Ka=Z(\Ya),\qquad
 \Phi^Z=\id_{Z(\Ya)},\qquad A_0=T=j_-(V)\otimes j_+(V).
\]
The four summands of $T$ are the four simples of $Z(\Ya)$ under
the nondegenerate decomposition \cite{Muger}. The tag at an interior
site records the pair of labels, one of each sign. The tag on the
row is the south leg. Both Fibonacci labels are self-dual.
For $\Fibnum0=0$, $\Fibnum1=1$ and $\Fibnum{k+2}=\Fibnum{k+1}+\Fibnum{k}$,
\[
 V^m=\Fibnum{2m-1}\one+\Fibnum{2m}\tau\quad(m\ge1).
\]
Multiplication by $V$ sends multiplicities $(a,b)$ to
$(a+b,a+2b)$, proving the formula. A bottom site sums over
four letters and an interior site over six. Counting the vacuum
total gives $\Fibnum7=13$ and $\Fibnum{11}=89$, respectively. We take two independent layers on every site, so that
\[
 \Hil_v=h_v^{(1)}\otimes h_v^{(2)},\qquad
 \dim\Hil_v=\begin{cases}89^2=7921,&v\in I,\\13^2=169,&v\in B.\end{cases}
\]

\Needspace{12\baselineskip}
\begin{definition}[Full two-layer logical net]\defbookmark\label{def:full}%
For $r=|R\cap B|$ and $m=|R\cap I|$, let
$\mathfrak S(R)=\Sl(R)^{\otimes2}$ be the two-layer spin algebra.
Define the full logical net $F$ and its interior restriction $P_F$ by
\begin{equation}
 F(R)=\Fl(R)^{\otimes2},\qquad P_F=F|_I,\qquad
 \Fl(R)=\begin{cases}
 \End_{Z(\Ya)}(T^{\otimes m}),&r=0,\\
 \End_{\Ya}(V^{\otimes r}\otimes\underline T^{\otimes m}),&r>0.
 \end{cases}
 \label{eq:full}
\end{equation}
The inclusion maps of $F$ are the tensor squares of
\eqref{eq:full-inclusion}.
\end{definition}

By \eqref{eq:spin-stack} and the \hyperref[loc:diskreal]{disk
realization theorem}, $F$ is the maximal logical net for the matching
and plaquette checks on both layers. A window confined to the bottom
row has algebra $\End_\Ya(V^{\otimes r})^{\otimes2}$.

\para{Representatives on the same spins}
On the microscopic net $\mathfrak S$ put
$\mathsf P_\Sigma^{[2]}=\mathsf P_\Sigma\otimes\mathsf P_\Sigma$,
$\chi_R^{[2]}=\chi_R\otimes\chi_R$. Equation~\eqref{eq:spin-full}
tensorizes by expanding in simple tensors. Define
\begin{subequations}\label{eq:spin-rules}
\begin{align}
 \widehat F(R)&=\{O\in\mathfrak S(R):[O\otimes1,\mathsf P_{R^+}^{[2]}]=0\},
 \qquad J_R=\ker\big(\chi_R^{[2]}|_{\widehat F(R)}\big),
 \label{eq:joint-preserve}\\
 \widehat F(R)/J_R&\xrightarrow{\ \sim\ }F(R),\qquad
 O+J_R\longmapsto\chi_R^{[2]}(O).
 \label{eq:joint-quotient}
\end{align}
Indeed the product lifts pass the one-step test and span
the quotient by \eqref{eq:spin-stack}. Joint reduction makes
compression multiplicative there even if the terms in a tensor
expansion fail to reduce the individual codes. Thus $J_R$ consists
precisely of the eventual zero actions.

For any subnet $A\subseteq F$ the corresponding spin rule is
\begin{equation}
 \widehat A(R)=\{O\in\widehat F(R):\chi_R^{[2]}(O)\in A(R)\},
 \qquad \widehat A(R)/J_R\simeq A(R).
 \label{eq:preimage}
\end{equation}
\end{subequations}
All DHR calculations use the faithful nets $F$ and $A$.
Changing $A$ in \eqref{eq:preimage} leaves the hard constraints
and $J_R$ fixed. Section~\ref{sec:constraints} treats changes of the checks themselves.

\subsection{From the full net to the four restrictions}\label{sec:fourrules}
The labels $S,N$ specify which totals must be preserved. The two signs specify which interior tags are active.
An active tag can participate in a logical operation. A spectator
tag is still present in the spin, but the operation acts as the
identity on its factor after the regrouping below.
For example, $-+$ keeps the negative tag in layer 1 and the
positive tag in layer 2.

\para{Two-layer coordinates for $F$}
Use $\boxtimes$ for the Deligne product of the two layers and put
\[
 \Ac=\Ya\boxtimes\Ya,\qquad
 \ZZ=Z(\Ac)\simeq Z(\Ya)\boxtimes Z(\Ya),\qquad
 W=V\boxtimes V,\qquad \Tpair=T\boxtimes T .
\]
The half-braidings in $\ZZ$ act componentwise. In the notation of
Eq.~\eqref{eq:full}, $L=W^{\otimes r}$ is the row word and
$U=W^{\otimes m}$ will be the active word. The full net has
interior word $\Tpair^{\otimes m}$. Equivalently
\[
 F(R)=
 \begin{cases}
 \End_\ZZ(\Tpair^{\otimes m}),&r=0,\\
 \End_\Ac(L\otimes\underline{\Tpair}^{\otimes m}),&r>0.
 \end{cases}
\]
Here $\Tpair$ contains every simple of $\ZZ$ and $W$ contains
every simple of $\Ac$.

\para{Choosing the active tags}
For a sign pair $\sigma=(\sigma_1,\sigma_2)$ write
$\Cat_-=\Cat^{\rev}$, $\Cat_+=\Cat$ and
\begin{equation}
 \Ka_\sigma=\Cat_{\sigma_1}\boxtimes\Cat_{\sigma_2},\qquad
 \Phi_\sigma^Z=j_{\sigma_1}\boxtimes j_{\sigma_2}:
       \Ka_\sigma\longrightarrow \ZZ,\qquad
 \Phi_\sigma=\mathrm{Forget}\circ\Phi_\sigma^Z .
 \label{eq:lifts}
\end{equation}
Each lift is fully faithful and braided~\cite{Muger}. On the
underlying fusion categories $\Phi_\sigma$ is the identity in
common path coordinates. Write $U$ also for the same word in
$\Ka_\sigma$. We use $\sigma\in\{--,-+\}$, keeping layer 1 fixed.
The unused tags have signs $-\sigma=(-\sigma_1,-\sigma_2)$.
The same formula for $\Phi_{-\sigma}^Z$ defines the spectator
lift, even when that sign pair is outside our two comparisons.

\begin{subequations}\label{eq:subnets}
\Needspace{12\baselineskip}
\begin{definition}[Separated and joined rules]\defbookmark\label{def:rules}%
For each $\sigma\in\{--,-+\}$, define the \emph{separated net}
$S_\sigma$ and the \emph{joined net} $N_\sigma$ by
\begin{equation}
 S_\sigma(R)=\End_\Ac(L)\otimes\End_{\Ka_\sigma}(U),\qquad
 N_\sigma(R)=\End_\Ac(L\otimes\Phi_\sigma U).
 \label{eq:rules}
\end{equation}
An empty word denotes the tensor unit. For $S_\sigma$ use the
tensor product of the row and interior inclusion maps.
For $N_\sigma$ use Definition~\ref{def:path} with
$\Phi^Z=\Phi_\sigma^Z$. Write $A$ for any of these four nets.
\end{definition}

On interior windows both rules give
$P_\sigma(R)=\End_{\Ka_\sigma}(U)$. On the bottom row all five nets give $\Rnet(R)=\End_\Ac(L)$. We call a rectangle meeting both $B$ and $I$ a \emph{mixed}
rectangle. The difference between the two rules appears there. In each layer $S_\sigma$ preserves
the total charge of the row and the total charge of the interior
separately. The larger algebra $N_\sigma$ preserves only their
joint total.

\para{The two embeddings}
The first embedding is
\begin{equation}
 \mu_{\sigma,R}:S_\sigma(R)\longrightarrow N_\sigma(R),\qquad
 b\otimes d\longmapsto b\otimes\Phi_\sigma(d).
 \label{eq:mu}
\end{equation}
Every pair of nonzero simple summands has nonzero tensor product,
so this map is faithful.

For the second embedding, order each site's tags with the active
one first, then move all spectators to the right without changing
their mutual order. Every swap is between opposite signs in a
layer. For each such pair $x,y$, $c_{x,y}=c_{y,x}^{-1}$ by mutual
centralization, with $c$ the braiding in $\ZZ$. This gives a unitary regrouping
\begin{equation}
 g_{\sigma,R}:\Tpair^{\otimes m}\longrightarrow
      \Phi_\sigma^Z(U)\otimes D_{\sigma,R},\qquad
 D_{\sigma,R}=\Phi_{-\sigma}^Z(W^{\otimes m}) .
 \label{eq:group}
\end{equation}
Use $G_{\sigma,R}=g_{\sigma,R}$ for $r=0$ and
$G_{\sigma,R}=1_L\otimes\underline{g_{\sigma,R}}$ for $r>0$.
On interior windows identify $N_\sigma(R)$ with
$\End_{\Ka_\sigma}(U)$ as above. The inclusion $\nu_{\sigma,R}:N_\sigma(R)\to F(R)$ is
\begin{equation}
 \nu_{\sigma,R}(x)=
 \begin{cases}
 g_{\sigma,R}^*\big(\Phi_\sigma^Z(x)\otimes1_{D_{\sigma,R}}\big)
 g_{\sigma,R},&r=0,\\
 G_{\sigma,R}^*\big(x\otimes1_{\underline{D_{\sigma,R}}}\big)
 G_{\sigma,R},&r>0 .
 \end{cases}
 \label{eq:nu}
\end{equation}
It is faithful since $\Phi_\sigma^Z$ is faithful and the spectator
contains the unit. Composing $\nu_{\sigma,R}$ with $\mu_{\sigma,R}$
embeds $S_\sigma(R)$. Each regrouping acts as the identity on the summand for which
all tag labels are $\one$, since crossing the unit acts trivially.

\para{Compatibility with larger rectangles}
It is important to check the embeddings on mixed matrices.
For a split into adjacent pieces $1,2$ write $Y_i=L_i\Phi_\sigma U_i$
for the active word, and $D_i$ for the spectator word. Underlines
on forgotten spectator objects will be suppressed. Denote the
grouping unitaries of \eqref{eq:full-inclusion} for the full,
active and spectator words respectively by $h_F,h_N,h_D$,
with $1$ the left or lower piece. These three grouping maps are identities for a row split.
In the following formulas we write $\gamma_{U,Y}$ for the
half-braiding of $\Phi_\sigma^Z(U)$ with $Y$ and
$\gamma_{D,Y}$ for that of a spectator lift with $Y$. For a column split the active grouping first groups just
the two interior words by $h_P$, then exchanges the left interior
with the earlier right row,
\[
 h_N=(1_{L_1}\otimes\gamma_{U_1,L_2}^{-1}\otimes1_{\Phi_\sigma U_2})
                          (1_{L_1L_2}\otimes h_P).
\]
Consequently an interior coupon passes by center naturality
and a right row coupon passes by naturality in $L_2$. This gives
the product inclusion on separated operators. Empty row words
cover the interior case.

Put $G_i=G_{\sigma,i}$ and $G=G_{\sigma,1\cup2}$. The identity
needed for the second embedding, written with both outputs in
active-first order, is
\begin{equation}
 (1_{Y_1}\otimes\gamma_{D_1,Y_2}\otimes1_{D_2})
                 (G_1\otimes G_2)h_F=(h_N\otimes h_D)G .
 \label{eq:shuffleproof}
\end{equation}
To verify it expand each crossing into crossings of letters. For
a row split, the lower spectators move through the upper active
word, which is the extra crossing in $G$. For a column split,
the active-active and spectator-spectator crossings give $h_N$ and
$h_D$. A right spectator crossing a later left active tag uses
the inverse of the latter's half-braiding, equal to the spectator's
positive crossing by mutual centralization. For a left spectator
and an earlier right active letter the inverse crossing in $h_F$
cancels the displayed positive crossing. This cancellation includes
all earlier right \emph{row} letters and makes no centralization
assumption about them. For a later right active letter only the
positive crossing remains. The hexagon and the braid relation
permit these expansions with unchanged orders within each word.
Thus one gets precisely the shuffle $G$ followed by the two
separate groupings.

Conjugate a padded active matrix by both sides. The displayed
crossing intertwines $1_{D_1}\otimes x_2$ with $x_2\otimes1_{D_1}$
for \emph{every} right matrix $x_2$ by naturality in $Y_2$.
It need not preserve the two totals separately. This proves
compatibility on either piece. Successive splits expose any
subrectangle, so for $R\subseteq\Sigma$,
\begin{equation}
 \iota^N_{\Sigma,R}\mu_{\sigma,R}=
 \mu_{\sigma,\Sigma}\iota^S_{\Sigma,R},\qquad
 \iota^F_{\Sigma,R}\nu_{\sigma,R}=
 \nu_{\sigma,\Sigma}\iota^N_{\Sigma,R},
 \quad (S=S_\sigma,\ N=N_\sigma).
 \label{eq:embedding}
\end{equation}
\end{subequations}

\para{Where the inclusions are strict}
On one vertical bond crossing the row, the one-layer words for
$S_\sigma,N_\sigma,F$ give respectively
\[
 \End_\Ya(V)\otimes\End_\Ya(V)\simeq\C^4,\qquad
 \End_\Ya(V^2)\simeq M_2\oplus M_3,\qquad
 \End_\Ya(V^3)\simeq M_5\oplus M_8 ,
\]
since $V^2=2\one+3\tau$ and $V^3=5\one+8\tau$.
Here $M_k$ denotes $k\times k$ complex matrices. The third
word contains the row and both interior tags. The bond
algebras for both layers are the tensor squares. Already on
one interior site the one-layer algebra increases from
$\C^2$ to $\C^4$ upon restoring the spectator. Hence
\[
 S_{--}\subsetneq N_{--}\subsetneq F,\qquad
 S_{-+}\subsetneq N_{-+}\subsetneq F .
\]
Strictness here refers to nets. Each arrow is equality on
pure row windows. The first is also equality on interior windows.
Neither comparison between signs requires a net inclusion.

\begin{remark}[What agrees on a vertical strip]\label{rem:vertical}
Fix a horizontal interval $K$. What can we learn by varying
only the vertical interval $J$ in $K\times J$?
When we extend $J$, we add letters above or below the old word.
This involves no crossings, even when the rectangle first reaches
the bottom row. In the coordinates of \eqref{eq:rules}, the identity
maps therefore identify the inclusions $S_\sigma\subset N_\sigma$
for the two choices of $\sigma$ on every such window. They also
preserve the vacuum states of Section~\ref{sec:spinstate}, which
evaluate at the word of tensor units. The argument applies to
vertical intervals on the full plane as well. These identifications
at fixed $K$ need not agree when we enlarge $K$.
\end{remark}

\hd{Exterior duality for all five nets}
Equation~\eqref{eq:exactall} applies to $F$ with the identity
lift on $Z(\Ac)$ and to $N_\sigma$ with $\Phi^Z_\sigma$. For
$S_\sigma$ apply separate tests to the interior and the row.
For the interior net alone the same strip removals take
place in $\Ka_\sigma$, including the bottom one. If there is no room
below for a fresh copy, transfer the bottom word to a side copy
as above. The first estimate in \eqref{eq:twosides} suffices
since $z$ already lies in $\End_{\Ka_\sigma}(U_R)$. The row chain has
the corresponding two end removals. To show each factor has scalar
center, transfer a whole approximating rectangle or interval to
a disjoint empty copy and compress, leaving a scalar with error
at most $3\epsilon$. This also treats an empty intersection with
a factor. The separate tests are available on pure windows. Slicing in
both factors as in Proposition~\ref{prop:stack} now proves
\eqref{eq:exactall} for $S_\sigma$ as well.

\subsection{An intrinsic test on a single oriented square}\label{sec:onesquare}
The following calculation distinguishes the two diagrams of
algebras even if neither the tags nor the names of the layers
are supplied. It uses the idea of comparing products of hopping
operators~\cite{LevinWenHop}. Here the inputs are finite matrix
algebras and their inclusions. No excitation of a Hamiltonian
or exchange protocol is assumed.

\para{Recovering the labels}
Write $P=P_\sigma$. The single-site algebra is $\C^4$. For
neighboring sites $v,w$ let $p,p'$ be minimal site projections
at the two ends, regarded inside the bond algebra $D=P(\{v,w\})$.
Calculate
\begin{equation}
 n(p,p')=\dim_\C (pp')D(pp'),\qquad
 d(p)=\sum_{p'} n(p,p') .
 \label{eq:degrees}
\end{equation}
In the order $0=(\one,\one),a_1=(\tau,\one),a_2=(\one,\tau),
a_{12}=(\tau,\tau)$ the matrix of $n$ is
$\left(\begin{smallmatrix}1&1\\1&2\end{smallmatrix}\right)^{\otimes2}$
up to the order of the middle two labels. Indeed $n$ is
$\dim\End_\Ac(x\otimes y)$ for the two labels $x,y$. The row
sums are $4,6,6,9$. Thus $0$ and the unordered pair of
elementary labels $\{a_1,a_2\}$ are intrinsic. The symbols
$0$ and $a$ in pairs of projections below denote the unit
\emph{label} and one of these elementary labels.

Transport the name of $a$ to the neighbor by requiring
\[
 (p_0^v p_{a'}^w)\,D\,(p_a^v p_0^w)\ne0.
\]
This corner is $\Hom_\Ac(a,a')$, so there is precisely one match
and transport is consistent around the square. Thus a nonzero element of this one-dimensional corner can be
normalized to a partial isometry $t$ with
$t^*t=p_a^v p_0^w$ and $tt^*=p_0^v p_a^w$. Its only freedom
is a phase. Take any such isometry
for each of the four directed steps below, extended by zero on the
other bond configurations.

\para{An exchange word}
Label the sites counterclockwise from the southwest corner by
$1,2,3,4$. The row order is $1,2,4,3$. Let $e$ project onto
occupation at $2,4$ by $a$, with $0$ at $1,3$. Denote the
four bond isometries by $t_{i\to j}$. In the square algebra $D_\square$
the word
\begin{equation}
 L_a=e\,t_{3\to4}t_{1\to2}t_{2\to3}t_{4\to1}\,e
 \label{eq:exchange-word}
\end{equation}
is unitary on its initial corner. The occupied pairs go through
$(2,4),(1,2),(1,3),(2,3),(2,4)$.
The corner $eD_\square e=\End_\Ac(a^2)$ has two one-dimensional
blocks since $a^2=\one_{\Ac}\oplus a$. The central support of a projection is the sum of the identities
of the matrix blocks in which it is nonzero. Let $z_0,z_a$ be the central supports in $D_\square$ of the all-empty projection
and any single-$a$ configuration, respectively. They are the total
charge projections, since each such configuration is a nonzero
vector in exactly one full matrix block. Thus even the order of
the two channels is fixed. Define
\begin{equation}
 z_q L_a=\lambda_q z_q e\quad(q=0,a),\qquad
 \rho_a=\lambda_a/\lambda_0 .
 \label{eq:ratio}
\end{equation}
All four phase choices multiply both eigenvalues by the same
scalar. A change of path bases conjugates the whole diagram and
leaves the ratio unchanged.

\para{Evaluation}
Choose each bond map to be the identity on $a$ after identifying
$a\otimes\one$ and $\one\otimes a$ with $a$. Write
$\gamma^-_{x,y}=\beta_{y,x}^{-1}$ and $\gamma^+_{x,y}=\beta_{x,y}$. On the first step the
column grouping moves the earlier right label at $2$ through
the later left one at $4$. Both are $a$. In the output the
label at $4$ is empty. Thus the conjugation that embeds this
bond leaves one factor $(\gamma^{\sigma_j}_{\tau,\tau})^{-1}$
in layer $j$ when $a=a_j$. On the second step $4$ is empty
on both sides. Steps three and four act on whole rows.
All other changes of association contain only two nonunit
letters and units. Consequently the two eigenvalues are
$R^{\tau\tau}_{\one},R^{\tau\tau}_\tau$ for a negative active
tag and their inverses for a positive one. In the negative case the ratio is
$e^{3\pi i/5}/e^{-4\pi i/5}=e^{7\pi i/5}=e^{-3\pi i/5}$.
Reversing the sign complex conjugates the ratio.
As unordered multisets we obtain
\begin{equation}
 \rho=e^{-3\pi i/5},\qquad
 \{\rho_{a_1},\rho_{a_2}\}=
 \begin{cases}
 \{\rho,\rho\},&P_{--},\\
 \{\rho,\bar\rho\},&P_{-+}.
 \end{cases}
 \label{eq:square}
\end{equation}
An isomorphism of the diagram preserving the sites, bonds and
oriented square would preserve this multiset. This rules out
a simultaneous identification of the two diagrams even allowing
a permutation of the layers. Reflection conjugates both entries.
The test is specific to these inclusions. It is not asserted
to be invariant under enlarging supports or to compute a general
Witt class. The independent strip argument in Section~\ref{sec:bulk} identifies
which class survives the change of attachment.

\subsection{A common microscopic state and Hamiltonian}\label{sec:spinstate}
\Needspace{12\baselineskip}
\begin{definition}[Preparation Hamiltonian]\defbookmark\label{def:hamiltonian}%
At an interior site $v$, let $n_v^\pm$ project onto the states
whose $\pm$ tag is $\tau$. On the bottom row let $n_v^B$ project
onto the states with $s=\tau$. For $u,\Delta>0$, the preparation
Hamiltonian on one layer of a finite rectangle $\Sigma$ is
\begin{equation}
 \widehat H_\Sigma=u\sum_{\ell\subset\Sigma}(1-Q_{\ell})
  +u\sum_{p\subset\Sigma}(1-B_p)
  +\Delta\sum_{v\in I\cap\Sigma}(n_v^-+n_v^+)
  +\Delta\sum_{v\in B\cap\Sigma}n_v^B .
 \label{eq:spin-ham}
\end{equation}
The two-layer Hamiltonian is the sum of the two single-layer
Hamiltonians.
\end{definition}

Each occupation projector is a sum of one-site basis projections,
as in \eqref{eq:site-matching}. The preparation tests both tags,
including the spectator. Only the hard checks define the code.
There is a uniform positive finite-volume gap of at least
$\min(u,\Delta)$ above the ground space. The same lower bound holds
in the infinite-volume vacuum representation, as shown below.
The code is the common range of the hard checks. At finite penalty,
its energies can overlap those of states violating the checks.

For a touching rectangle $\Sigma$ let
$\Omega_{W_\Sigma}:\one\to W_\Sigma$ select the unit summand
at every physical letter. Let $\one_{\rm rim}$ denote the
assignment of the unit to all artificial legs. On that summand
of $\mathscr H_\Sigma$ the vector $\Omega_{W_\Sigma}$ has norm one.
Choose the normalized spin vector
\begin{equation}
 \widehat\Omega_\Sigma=E_\Sigma^*
        \big(\Omega_{W_\Sigma}\otimes\one_{\rm rim}\big).
 \label{eq:spin-vector}
\end{equation}
Here all physical tags and artificial rim legs are empty. This product
notation specifies a single vector in a fusion space. The spin vector
itself need not factor across vertices. Let $\omega$ on $\Fl$ be
the vector functional of the empty path on each touching window.
These functionals agree on enlargement because the added labels
are units. For $O\in\Sl(R)$,
Eq.~\eqref{eq:spin-full} gives for all sufficiently large $\Sigma$
\begin{equation}
 \langle\widehat\Omega_\Sigma,O\widehat\Omega_\Sigma\rangle
  =\omega\big(\chi_R(O)\big).
 \label{eq:spin-state}
\end{equation}
This proves consistency in the limit for the entire spin algebra.
It defines a single state $\widehat\omega$ invariant under translations
along the row.
Any state minimizing each local term is supported in every simultaneous
finite constraint projection with all physical tags empty. The path part
then has only the empty vector. Equation~\eqref{eq:spin-full} makes the
compression of $O$ to this subspace scalar with the value
in Eq.~\eqref{eq:spin-state}, independent of the artificial rim. This
proves uniqueness among frustration-free spin states. If this state were a convex combination of two states with
positive weights, the expectation of each positive penalty
would vanish in both states. Both would be frustration free and
therefore equal to it. This proves purity.

\hd{The Hilbert space of the infinite system}
We use the Gelfand--Naimark--Segal (GNS) representation of
$\widehat\omega$. Its dense vectors $[O]$ are local spin
operators modulo vectors of zero norm, with
$\langle[O],[T]\rangle=\widehat\omega(O^*T)$.
Completion gives the Hilbert space. An operator $A$ acts by
$[O]\mapsto[AO]$, and the vector $[1]$ is cyclic, meaning that its
images span a dense subspace. The action is bounded since $A^*A\le\|A\|^2 1$ implies
$\|[AO]\|\le\|A\|\|[O]\|$. Each local penalty annihilates $[1]$,
since it is a positive multiple of a projection of zero expectation. For a local operator acting on the cyclic spin
vector, only finitely many commuting penalties can be violated. Resolving
their joint eigenspaces spans a dense set of energy eigenvectors, with
positive energies at least $\min(u,\Delta)$. Every normalized vector in the common kernel defines the
same frustration-free state. To see why this forces a single
ray, first consider a projection $p$ commuting with all spins.
Splitting $[1]$ into $p[1]$ and $(1-p)[1]$ gives a convex
decomposition of its pure state. Therefore
$\langle[1],pA[1]\rangle=\|p[1]\|^2\widehat\omega(A)$
for every $A$. Cyclicity implies $p[1]=\|p[1]\|^2[1]$, so
$p=0$ or $1$. Spectral projections give the same conclusion of
scalarity for every commuting self-adjoint operator. In particular
the representation is irreducible and each nonzero vector is
cyclic. If two unit vectors give the same state, sending $A$
applied to one to $A$ applied to the other preserves inner
products. The resulting unitary commutes with all spin operators,
so it is scalar.

For precision, finite linear combinations of the joint
eigenvectors just constructed form a dense invariant domain.
Eigenspaces with distinct energies are orthogonal. The diagonal
operator on their Hilbert direct sum, with the square-summable
energy-weighted domain, is the self-adjoint closure of the local
energy sum on that span. Its action on any local vector involves
only the penalties meeting its support. This proves the asserted
vacuum gap without exchanging a gap estimate with a volume limit.

There is also a literal infinite-volume subspace in this representation.
Let $\mathsf P$ project onto the intersection of the ranges
of the hard projections $\mathsf P_\Sigma$, without the tag tests.
As $\Sigma$ grows, these ranges decrease, so
$\mathsf P_\Sigma\psi\to\mathsf P\psi$ in norm for every vector
$\psi$. This is strong convergence. Indeed for $\Sigma\subseteq H$
the squared norm of the difference is
$\|\mathsf P_\Sigma\psi\|^2-\|\mathsf P_H\psi\|^2$.
The limit lies in every range and retains the original inner
products with all vectors in the intersection. It fixes the cyclic vector. By
Eqs.~\eqref{eq:spin-naturality} and \eqref{eq:spin-full},
$\mathsf P O \mathsf P=\mathsf P\Gamma_R(\chi_R(O))\mathsf P$.
The equality follows first at finite volume and then by strong
convergence on the spin Hilbert space. All lifts reduce this
projection. Applying the equality to the cyclic spin vector and
using density shows that $\mathsf P$ projects onto the cyclic
space generated by the lifts of $\Fl$. On this space even the
representation of each window is faithful. To see this, pad by
empty tags, then add a dual of any required simple total on
a fresh bottom port to complete the path to the unit. Matrix
units in the larger touching window reach these vectors. For
an interior window first embed it faithfully in a touching
window. This last argument uses the choice of state. The
faithful quotient itself was fixed already by \eqref{eq:maximal}.

The sum of the two layer Hamiltonians has the unique frustration-free state $\widehat\omega\otimes\widehat\omega$,
with cyclic vector $\Omega$ and gap at least $\min(u,\Delta)$.
Here is why the state factorizes. Let $\nu$ be a minimizing
state. Its two marginals are the unique pure state above.
For a positive contraction $b$ on the second layer, the positive
functional $a\mapsto\nu(a\otimes b)$ is bounded above by the
first marginal on positive $a$. It and the corresponding
functional for $1-b$ sum to that pure state, so each is a scalar
multiple of it. Evaluating at $a=1$ fixes the scalar at
$\widehat\omega(b)$. Linearity gives factorization for all $b$. Tensor the dense eigenvector
sets to check the gap. The strong limit of the hard projections in
this representation is $\mathsf P\otimes\mathsf P$. The net $F$ and its subnets
act on that same range. Restricting the state to a net means taking
its own cyclic subspace in that range, which can be smaller.

%% file: boundaries.tex
\section{Microscopic classification and boundary sectors}\label{sec:boundary}

\subsection{The boundary category of the general path net}\label{sec:pathboundary}

Return to the single-layer theorem in Section~\ref{sec:logical}.
When the input $\Ka$ is modular, the resulting net $M=\Fl$ has
\begin{equation}
 \W_M\simeq_{\rm br}\bigl(\Phi^Z(\Ka)\bigr)'_{Z(\mathcal X)} .
 \label{eq:jnp}
\end{equation}
Here the prime denotes the M\"uger centralizer, the objects
whose double exchange with every object of the image is the
identity. This is Theorem~4.26 of Ref.~\cite{JNP}, version 3,
for a strongly generating pair of site objects. We spell out
the identification to keep track of the orientation.

\hd{Checking the boundary theorem}
Denote the row generator by $X_0$, the upper generator by $A_0$.
For the general layer $X_0=V$. Each generator contains all
simples of its category. In particular $X_0\Phi(A_0)$ already contains
every row simple, as required by Definition~4.19 there. On a touching
rectangle the word is $Y_R=X_0^{\otimes r}\Phi(A_0^{\otimes m})$.
Interior operators enter by the central functor, and the column
grouping is the inverse crossing in \eqref{eq:full-inclusion}.
Definitions~2.10 and 2.19 of Ref.~\cite{JNP} use frames commuting with
the algebra generated on disjoint rectangles, as in
\eqref{eq:dual} and \eqref{eq:frame}. The test includes the upper
strip. Equation~\eqref{eq:exactall} gives exact duality.

To check the braiding convention, let $z=(u_z,\zeta^z)$ be in the
centralizer. Its columns at a touching rectangle are
$\Hom_{\mathcal X}(Y_R,Y_R u_z)$, with inner product $f^*g$, right
action by precomposition and left action on the first output word.
In grouped coordinates adding a block $Y$ to the left gives
$1_Y\otimes f$. Adding one on the right or above gives
$(1_{Y_R}\otimes\zeta^z_Y)(f\otimes1_Y)$. Undo the grouping on the
input and output. The critical consistency identity for a new
interior block $H$ is
\[
      \zeta^z_{\Phi H}=\gamma_{H,u_z}^{-1}.
\]
Indeed an upper left block may be regarded as part of the new left
column or as part of the upper row. Sliding it past the coupon
$f$ by naturality leaves exactly the inverse crossing on its last
output $u_z$. The displayed equality is precisely centralization.
Parallel additions use the half-braiding hexagon. These are the
maps of Construction~4.24 of Ref.~\cite{JNP}. To construct a frame on one row site, decompose $X_0 u_z$ into
simple summands with isometries $i_\ell:b_\ell\to X_0u_z$.
For each choose an isometry $t_\ell:b_\ell\to X_0$.
Then $f_\ell=i_\ell t_\ell^*$ satisfies
$\sum_\ell f_\ell f_\ell^*=\sum_\ell i_\ell i_\ell^*=1_{X_0u_z}$.
Composing on the right with a column gives the frame identity.
The exterior test uses the centralization identity above for
blocks added above the site.
The column tensorator sends $f\otimes g$ to $(f\otimes1_{u_w})g$
for $g$ a $w$-column. For $f$ on the left of $g$, moving $g$ through
$\zeta^z$ leaves the factor $\zeta^z_{u_w}:u_z u_w\to u_w u_z$.
Thus exchange \eqref{eq:ordered} induces the ordinary center braiding,
as in Definition~4.25 and the proof of Theorem~4.26 there. We invoke
the cited equivalence for fullness and exhaustion of the boundary
objects. Testing only centralizer candidates would not establish
exhaustion.

The nondegenerate subcategory theorem~\cite{Muger} then gives
\begin{equation}
 Z(\mathcal X)\simeq_{\rm br}\Ka\boxtimes\W_M,\qquad
 [\W_M]=-[\Ka].
 \label{eq:intrinsic}
\end{equation}
In particular $\W_M$ is modular. This computation applies to each
fully faithful lift below. The extension theorems of
Sections~\ref{sec:no}--\ref{sec:replace} require no lift as input.

\Needspace{13\baselineskip}
\subsection{The Witt invariant of a constrained lattice}\label{sec:microclass}

We now apply the cancellation test to \eqref{eq:chain}. We use
modularity as in Definition~\ref{def:modular}.

\begin{definition}[Modular lattices and extension equivalence]\defbookmark\label{def:microclass}%
A constrained lattice $C$ is \emph{modular} if its maximal logical
net $\mathfrak M_C$ is modular. Two modular lattices $C_1,C_2$
are \emph{extension equivalent}, written $C_1\sim_{\rm ext}C_2$,
if $\mathfrak M_{C_1\st\mir{C_2}}$ is neutral in the sense of
Definition~\ref{def:neutral}.
\end{definition}

\medskip\noindent\textbf{Corollary (microscopic classification).}
\emph{The map}
\begin{equation}
    \{\text{modular constrained lattices}\}/{\sim_{\rm ext}}
       \ \xrightarrow{\ \sim\ }\ \Wun,\qquad
    [C]_{\rm ext}\longmapsto [\bD(\mathfrak M_C)]
 \label{eq:microclass}
\end{equation}
\emph{is a group isomorphism. Every UMTC occurs up to braided
equivalence as the boundary category of a maximal net of finite
spins with commuting bond and square checks.}

\begin{proof}
By \eqref{eq:spin-stack} and Proposition~\ref{prop:stack}, the
domain is closed under stacking and reflection. The main theorem
applied to the folded net gives
\[
 C_1\sim_{\rm ext}C_2\iff w(C_1)=w(C_2),\quad
 w(C_1\st C_2)=w(C_1)+w(C_2),\quad w(\mir C)=-w(C).
\]
Thus this is an equivalence and a congruence. An unconstrained
lattice represents zero. The quotient is a group and the map
is injective.

\hd{One layer for a prescribed category}
Let $\mathcal D$ be any UMTC. Use the input of \eqref{eq:planetest}
in the general construction of Sections~\ref{sec:spin}
and~\ref{sec:logical},
\[
 \Ka=\mathcal D^{\rev},\qquad \mathcal X=\Ka_{\rm fus},\qquad
 A_0=V=\bigoplus_{a\in\Irr(\Ka)}a,\qquad
 \Phi^Z=j_+,\qquad T=j_+(V).
\]
The braiding $c$ of $\Ka$ gives $j_+(a)=(a,c_{a,-})$.
Naturality makes every underlying morphism a center morphism
between these lifts, so $j_+$ is fully faithful. Its composite
$\Phi$ with forgetting is the identity on the underlying fusion
category. Both generators contain all simples.

Concretely the interior spin is $\Hom_{\mathcal X}(\one,V^{\otimes5})$
and the bottom spin is $\Hom_{\mathcal X}(\one,V^{\otimes4})$ in
the direct sum coordinates of \eqref{eq:spin-sites}. The extra
letter in the interior is the central tag. At the bottom keep
the free south letter. Impose only \eqref{eq:site-matching}
and \eqref{eq:spin-plaquette}. The seam in \eqref{eq:schmidt}
pairs a word with its reversed dual over a full orthonormal
basis. Thus neither self-duality nor multiplicity one is required.
Equation~\eqref{eq:spin-projector} gives commuting checks. The
adjoint of the disk evaluation takes the all-unit output to a
unit vector in every code.

By the \hyperref[loc:diskreal]{disk realization theorem} both
cases of \eqref{eq:full-layer} reduce to
$\End_\Ka(V^{\otimes |R|})$. In particular the lower-strip test
in \eqref{eq:twosides} needs only its first estimate here since
every underlying endomorphism lifts. The inclusions agree with
\eqref{eq:planetest}. In a column grouping the later left letter
$x$ is always interior, so its crossing with any earlier right
$y$, including a bottom letter, is $c_{x,y}^{-1}$. Rows concatenate.
Equation~\eqref{eq:exactall} gives exact duality. The boundary
calculation \eqref{eq:surj} yields
\[
 \bD(\mathfrak M_C)\simeq_{\rm br}j_+(\Ka)'_{Z(\mathcal X)}
 \simeq_{\rm br}\Ka^{\rev}\simeq_{\rm br}\mathcal D.
\]
This proves modularity of the input, realization and surjectivity.
\end{proof}

\begin{remark}[Microscopic resources]\label{rem:resources}
We chose the spin spaces to realize the prescribed category
$\mathcal D$. The logical net is the restriction of a
translation-invariant planar net, although the boundary spins
have their own site spaces. Even when these spins realize the
net, an extension that cancels its boundary sectors may require
additional degrees of freedom (Section~\ref{sec:maxinside}).
The corollary concerns the range of the Witt invariant. It leaves
open which Hamiltonians realize a given class on prescribed spins.
\end{remark}

\subsection{The five nets on the Fibonacci spins}\label{sec:five}
Apply \eqref{eq:jnp} to the nets of Section~\ref{sec:local}. We
compare the row by itself with the full exterior test on the
half-plane. Table~\ref{tab:wmodels} also anticipates the vacuum
calculation of Section~\ref{sec:action}. Only $F$ is maximal for
the original checks. Section~\ref{sec:constraints} changes the checks
to realize $N_\sigma$ and tests the same question for $S_\sigma$.

\begin{subequations}\label{eq:centralizers}
\para{The isolated bottom row}
For all five nets the row alone is the fusion chain of $\Ac$
with site object $W$. The chain theorem \cite[Theorem~4.19]{Jones} gives
\begin{equation}
 \DHR_{\rm bimod}(\Rnet)\simeq_{\rm br}
 \ZZ=Z(\Ac)\simeq_{\rm br}(\Cat^{\rev}\boxtimes\Cat)^{\boxtimes2}.
 \label{eq:row-full}
\end{equation}
This category has sixteen simples. Restoring the interior changes
the exterior test even though the row algebras themselves stay fixed.

\para{The full half-plane}
For $M=F$ take $\mathcal X=\Ac$, $\Ka=\ZZ$ and
$\Phi^Z=\id_\ZZ$. Equations~\eqref{eq:full} and \eqref{eq:full-inclusion}
give the identity lift on combining both layers, with interior and
bottom generators $\Tpair$ and $W$. Both signs are tested in each layer. Write $Z_2(\ZZ)$ for the
subcategory of objects of $\ZZ$ that centralize every object.
Thus
\begin{equation}
 \boxed{\W_F=\bD(F)\simeq_{\rm br}\ZZ'_{\ZZ}
       =Z_2(\ZZ)\simeq_{\rm br}\Vec .}
 \label{eq:full-W}
\end{equation}
The last step uses nondegeneracy of the Drinfeld center.
Explicitly, a nonunit simple has $\tau$ in at least one
of the four factors. Test it with $\tau$ in that factor and the
unit elsewhere. The unit channel there has double exchange
$(R^{\tau\tau}_{\one})^2=e^{-8\pi i/5}$ or its inverse, neither equal to one. Thus
only sums of the unit survive. This calculation concerns the
full logical net, before choosing any state.
\end{subequations}

\para{The four restrictions}
Set $\Bs_\sigma=\Ka_\sigma^{\rev}$. In $N_\sigma$ the image
of Eq.~\eqref{eq:lifts} tests one sign in each layer. The same
unit-channel test excludes every nontrivial summand in those
factors. The opposite factors centralize the image, giving
$\W_{N_\sigma}\simeq_{\rm br}\Bs_\sigma$.

For $S_\sigma$ there is also a direct product check.
By \eqref{eq:embedding} the two independent factors are the row
chain and the interior net with its first row exposed. A scalar
row below the latter shifts the height of a touching test by one
without changing its exterior. Its boundary category is
$\Ka_\sigma^{\rev}$ by the cut calculation \eqref{eq:surj}, since
$W$ is the sum of the simples. Proposition~\ref{prop:stack} therefore
gives the claimed product with $\ZZ$.

To identify the action on a state below, one can equivalently block
the first interior row with the bottom row by columns. The new row category is
$(\Ka_\sigma)_{\rm fus}\boxtimes\Ac$ with site object $W\boxtimes W$.
The higher interior acts by its own braided lift in the first
factor. In a column split a later left tag crosses the earlier
right tag in that first factor by the original inverse braiding.
It has identity crossing with the independent row factor. Row
splits above the block are unchanged. Thus the blocked algebras
and their inclusions are those of Definition~4.19 with central
lift $H\mapsto j_+(H)\boxtimes\one$. Blocking preserves the
localization test. Indeed every
sufficiently large touching test rectangle contains both rows
across its width, and any disjoint rectangle may be completed
to whole blocks while remaining disjoint. Thus the exterior
algebras agree. In the first factor the centralizer is the
reverse lift. The other factor contributes the full $\ZZ$.
Consequently
\begin{align}
 \Bs_{--}&=\Cat\boxtimes\Cat,&
 \Bs_{-+}&=\Cat\boxtimes\Cat^{\rev}\simeq_{\rm br}Z(\Ya),\nonumber\\
 \W_{N_\sigma}&\simeq_{\rm br}\Bs_\sigma,&
 \W_{S_\sigma}&\simeq_{\rm br}\Bs_\sigma\boxtimes\ZZ .
 \label{eq:four}
\end{align}
The ranks (numbers of simple types) of the joined and separated
categories are respectively $4$ and $64$ since $\ZZ$ has rank $16$.
For either attachment the two sign choices give identical fusion rules.
Write $\theta_\tau$ for the ribbon twist in $\Cat$, and
define the categorical central charge $c_{\rm cat}$ modulo eight
by $e^{2\pi i c_{\rm cat}/8}=\sum_a d_a^2\theta_a/\sqrt{\sum_a d_a^2}$.
For a check, the unit channel of $\tau^2$ has monodromy
$(R^{\tau\tau}_{\one})^2=\theta_\tau^{-2}$ and the $\tau$ channel
has $(R^{\tau\tau}_\tau)^2=\theta_\tau^{-1}$. Hence
$\theta_\tau=e^{4\pi i/5}$ and the normalized Gauss sum of $\Cat$
is $(1+\varphi^2\theta_\tau)/\sqrt{1+\varphi^2}=e^{2\pi i(14/5)/8}$.
Under stacking the phases multiply, and reversal conjugates them.
Thus $c_{\rm cat}$ modulo eight is $28/5$ for $--$ and zero for
$-+$ for either attachment. The nonzero value
excludes a center. The explicit factorizations in Eq.~\eqref{eq:four}
exhibit centers for the $-+$ pair. Vanishing categorical central
charge alone would not establish this result~\cite{DMNO}.

The corresponding calculation using the plane alone is given
in Section~\ref{sec:bulk}.
\begin{table}[ht]
\centering
\caption{The two counts refer to simple boundary operations and irreducible representations reached from the vacuum. A representation is counted once if it occurs as a summand after
a boundary operation acts on the vacuum. Here $\ZZ=Z(\Ac)$.}\label{tab:wmodels}
\begin{tabular}{@{}llccc@{}}
\toprule Net & Boundary category & Simples & Reached & Witt class\\
\midrule
$F$ & $\Vec$ & 1 & 1 & $0$\\
$S_{--}$ & $\Cat\boxtimes\Cat\boxtimes\ZZ$ & 64 & 16 & $2[\Cat]$\\
$N_{--}$ & $\Cat\boxtimes\Cat$ & 4 & 4 & $2[\Cat]$\\
$S_{-+}$ & $\Cat\boxtimes\Cat^{\rev}\boxtimes\ZZ$ & 64 & 16 & $0$\\
$N_{-+}$ & $\Cat\boxtimes\Cat^{\rev}$ & 4 & 4 & $0$\\
\bottomrule
\end{tabular}
\end{table}
\subsection{Acting on the common spin vacuum}\label{sec:action}

\para{A separation in Hilbert space}
Take one vertical bond with its lower site on $B$. Write $(b,a)$ for the lower label and upper active tag in layer one. With all other factors idle use the spin lift of
\begin{equation}
 D=(\ket{\tau,\tau}\bra{\one,\one})_{q=\one}\otimes1_{\rm rest}\in N_\sigma.
 \label{eq:pair}
\end{equation} Only the
active tag and row label in layer 1 are changed. They use the
same sign for both choices of $\sigma$. The initial projection contains the
vacuum, hence $\|D\Omega\|=1$. For any larger touching window
$K$ let $z_K$ be the projection onto total $\one$ of the bottom
word of layer 1. Then $z_K\Omega=\Omega$ and $z_KD\Omega=0$
by empty padding. Since $z_K$ is central in the corresponding
finite separated row factor, every $b\in S_\sigma(K)$ commutes
with $z_K$. Taking $K$ to contain both supports proves
$\langle b\Omega,D\Omega\rangle=0$. Norm density gives
$D\Omega\perp\overline{S_\sigma\Omega}$.
There is no assumption of an infinite-volume row charge
projection.

\para{Counting irreducible sectors}
Let $\mathcal X$ be the row category appropriate to a particular
blocked or unblocked calculation. Its total word $Y_R$ is
$L\underline{\Tpair}^{\otimes m}$ for $F$, $L\otimes\Phi_\sigma U$
for $N_\sigma$, and the pair $U\boxtimes L$ for $S_\sigma$ in
$(\Ka_\sigma)_{\rm fus}\boxtimes\Ac$. Use touching rectangles
of height at least two for the blocked net.
For a simple $s$ in $\mathcal X$, complete the union of the
finite path spaces under the isometries described below. We use
the direct-limit notation
\begin{equation}
 K_s=\overline{\varinjlim_R\Hom_{\mathcal X}(s,Y_R)}.
\end{equation}
For $R\subset H$ the isometry is the inclusion of empty tags
on the added sites, followed by inverse grouping into $Y_H$.
All crossings with the new tags are unit crossings. Thus the
isometries compose and intertwine postcomposition with
\eqref{eq:full-inclusion}. This gives a representation $\pi_s$ by postcomposition.
At a stage $R$ the path space $\Hom(s,Y_R)$ is invariant under
the stage algebra and its adjoints. Its orthogonal projection
thus commutes with this algebra, whose restriction is the full
matrix algebra of the path space. Compression
of a commutant operator to each stage is scalar by the full matrix
action on that stage. The scalars agree under padding. Taking matrix elements between
vectors at any common stage proves irreducibility. If $z_{R,t}$
is the central projection of the $t$ block at $R$, then
$\pi_s(z_{R,t})$ acts as $\delta_{s,t}$ on every earlier stage.
Boundedness and density give strong convergence to
$\delta_{s,t}1$ along an exhaustion. An intertwiner would also
intertwine these strong limits, separating the representations. In particular the vacuum vector generates $\pi_{\one}$.
Its vector state is the restriction of the product of the two
single-layer states in Eq.~\eqref{eq:spin-state}.
Restricting the whole representation of $F$ to a subnet need
not give this cyclic representation.

For a centralizer object $z$ let $u_z$ be its underlying row object.
Let $M$ denote the net in this calculation and let $X_z$ be the
correspondence in \cite[Construction~4.24]{JNP}. By
$z\triangleright\pi_s$ we mean the representation on
$X_z\otimes_M K_s$ induced by the left action on $X_z$. Its
inner product on elementary tensors is
\[
 \langle f\otimes v,g\otimes w\rangle
 =\langle v,\pi_s(\langle f,g\rangle_M)w\rangle .
\]
At the finite stage $R$, the module has columns $\Hom(Y_R,Y_R\otimes u_z)$. Composition on the right
with $\Hom(s,Y_R)$ identifies their interior tensor product
over $\End(Y_R)$ with $\Hom(s,Y_R\otimes u_z)$. The map $f\otimes v\mapsto fv$ is balanced and isometric since
$(fv)^*(gw)=v^*(f^*g)w$. Choose any isometry $t:s\to Y_R$.
For $h:s\to Y_R u_z$ the element $(ht^*)\otimes t$ maps to $h$,
so the map is onto.
It respects padding since the extra crossings of the $z$ strand
with newly occupied unit summands are identities. The common finite stages are dense. Indeed
$\|f\otimes v\|\le\|f\|\|v\|$ lets us approximate the two factors
separately and then pass to a common enlargement. At such a stage the isometry resolving the target is
\[
 \bigoplus_q\Hom(s,q u_z)\otimes\Hom(q,Y_R)
       \ \longrightarrow\ \Hom(s,Y_R u_z),\qquad
 g\otimes h\longmapsto(h\otimes1)g .
\]
Orthogonality follows from $h^*h'$ on simple sources and
surjectivity by resolving $1_{Y_R}$. This intertwines the left
action and respects empty padding, giving
\begin{equation}
 z\triangleright\pi_s\simeq
 \bigoplus_q\Hom_{\mathcal X}(s,q\otimes u_z)\otimes\pi_q .
 \label{eq:action}
\end{equation}
Here the Hom space is a multiplicity space. Each label $q$ is
counted once in the column headed \emph{Reached} if its multiplicity
is positive for at least one $z$ at $s=\one$.
At $s=\one$, the accessible labels are the simple summands of the
duals of all $u_z$. For $F$ the only simple boundary operation is
$z=\one$. Its underlying object is $\one$, hence
$z\triangleright\pi_{\one}=\pi_{\one}$ up to unitary equivalence.
This proves the reference counts $(1,1)$ in Table~\ref{tab:wmodels}. This statement
does not classify the physical bulk superselection sectors of a state.
For $N_\sigma$ every simple
of $\Ac$ occurs among the underlying objects of the opposite
lifts. This gives $2^2=4$ distinct labels. For $S_\sigma$
the first factor supplies all four interior labels. Forgetting
the second factor $Z(\Ac)\to\Ac$ supplies all four row labels,
since we can choose the unit on one side of each center pair.
Thus all $4\cdot4=16$ labels occur. This gives the second count
in each entry of Table~\ref{tab:wmodels}. Equation~\eqref{eq:action} also fixes
the multiplicities, so the identification of labels across
the two sign choices preserves the action multiplicities.

\subsection{One two-layer bond gives a global quasi-basis}\label{sec:bond}

Fix $\sigma$ and abbreviate $S_\sigma\subset N_\sigma$ by $S\subset M$.
In this subsection abbreviate $\Ka_\sigma$ and $\Phi_\sigma$ by
$\Ka$ and $\Phi$. The two words $L$ and $U$ are those in
Section~\ref{sec:fourrules}. For a mixed rectangle use the conditional expectation $\mathbb E_R:M(R)\to
S(R)$ orthogonal for the normalized categorical trace. We show it
gives an expectation of the entire inclusion and compute a single
localized quasi-basis.

\hd{A compatible expectation}
Let $\tau_R$ be the categorical trace divided by the dimension
of the full word $L\Phi(U)$. In the decomposition by total $t$,
\[
 \tau_R(x)=\frac{\sum_t d_t\,\operatorname{Tr}(x_t)}{d_Ld_U},
 \qquad \langle x,y\rangle_{\tau_R}=\tau_R(x^*y),
\]
where $\operatorname{Tr}$ is the usual unnormalized matrix trace
on a path space and $d_L,d_U$ are the dimensions of the two words.
The restriction of $\tau_R$ to $S(R)$ is the product
of the two normalized traces. The orthogonal projection $\mathbb E_R$ onto $S(R)$ fixes $1$.
The orthogonal complement of $S(R)$ is closed under the adjoint and
both $S(R)$ actions by traciality, so $\mathbb E_R$ is a bimodule
map preserving adjoints. For $x\ge0$ and every projection
$p\in S(R)$, $\tau_R(p\mathbb E_R(x))=\tau_R(pxp)\ge0$.
Taking the negative spectral projection rules out a negative
eigenvalue of $\mathbb E_R(x)$.
The same argument at matrix levels gives complete positivity.
Faithfulness follows from trace preservation. Every enlargement
$\iota$ preserves these traces by unitary conjugation and
multiplicativity of dimension. Write $\iota^\sharp$ for its
trace adjoint, defined by
$\langle y,\iota x\rangle_{\tau_T}
=\langle\iota^\sharp y,x\rangle_{\tau_R}$ for $R\subset T$.
For identity padding $x\mapsto x\otimes1_Y$, this adjoint closes
the $Y$ strands with a cup and cap and divides by $d_Y$.
We call this map the normalized partial trace over $Y$.
We check $\iota^\sharp(S(T))\subset S(R)$
for $R\subset T$ mixed, paying attention to the crossing of
the new bottom sites. A new interior word on the
right is removed by the normalized right partial trace, preserved
by the unitary tensor functor $\Phi$. A new left row word is removed
by the left partial trace. For the right column, first trace out its interior word
and denote its row word by $Y$. With all partial traces normalized
to send the identity to the identity, put
$G=1_L\otimes\gamma_{U,Y}^{-1}$, where $\gamma_{U,Y}$ moves $\Phi U$
across $Y$. For $b\in\End(LY)$ and $a\in\End_\Ka(U)$ one has
\begin{equation}
 \operatorname{ptr}_Y\bigl(G(b\otimes\Phi(a))G^*\bigr)
 =\operatorname{ptr}_Y(b)\otimes\Phi(a).
 \label{eq:ptr}
\end{equation}
Indeed $G(b\otimes1)G^*=(\gamma_{U,L}\otimes1)(1\otimes b)
(\gamma_{U,L}^{-1}\otimes1)$ by naturality with respect to $b$.
Trace out $Y$ and use naturality again. Here tracing through a unitary acting only on the untraced legs
uses bimodularity of the partial trace. This deals with a right
column, since its interior word is last after grouping the old
and new interior words.

For a left column with row $Y$ and interior $H$ first group as
$Y\,\Phi H\, L\,\Phi U$. Move $\Phi H$ to the right of the
\emph{whole} old word by $\gamma_{H,L\Phi U}$. This takes the
old inclusion to $x\mapsto 1_Y\otimes x\otimes1_{\Phi H}$ by
naturality even for $x$ mixing totals. On a separated matrix the
first part $\gamma_{H,L}$ cancels the column grouping
$\gamma_{H,L}^{-1}$. What remains acts only on the two interior
words, by the lift of a morphism in $\Ka$. Thus the separated
matrix is again separated in the order $Y L\,\Phi U\,\Phi H$.
Taking the two outer partial traces lands in $S(R)$. The top
enlargement is simply a right partial trace. These moves
generate all mixed enlargements.

For $x\in M(R)$ and $y\in S(T)$ the calculation gives
\[
 \langle y,\iota(x-\mathbb E_R x)\rangle_{\tau_T}
       =\langle\iota^\sharp y,x-\mathbb E_R x\rangle_{\tau_R}=0 .
\]
This is the required commuting square
$\mathbb E_T\iota=\iota\mathbb E_R$. On pure windows the two
rules agree and the inclusion lands in the separated algebra.
The compatible maps extend by continuity to a conditional
expectation $\mathbb E$ of norm one.

\hd{An exact frame}
In a mixed window let $b,a$ label the row and interior totals.
Their block occurs in the joined block $t$ with multiplicity
$N^t_{ba}=\dim\Hom_\Ac(t,b\otimes\Phi(a))$. Fix one path $\beta_{ba}$
in every separated block and let $\beta^t_{ba,s}$ be its copy in
channel $s$. With $\alpha$ running over all paths of total $t$, put
\begin{equation}
 w^t_{\alpha,ba,s}=
 \sqrt{\frac{d_b d_a}{d_t}}\,\ket{\alpha}\bra{\beta^t_{ba,s}},
 \qquad 1\le s\le N^t_{ba}.
 \label{eq:basisbond}
\end{equation}
Minimal projections in the two algebras have weights $d_b d_a/(d_Ld_U)$
and $d_t/(d_Ld_U)$, respectively. Thus $\mathbb E_R$ sends a matrix unit
within the same copy $(b,a,s)$ to the corresponding separated
matrix unit times $d_t/(d_bd_a)$, and kills terms between distinct
copies. For example, take $x=\ket{\alpha'}\bra{\delta^t_{ba,s}}$,
where $\delta$ is any separated path in the indicated copy.
In $w^*x$ only $\alpha=\alpha'$ survives. The expectation then
selects the copy $(b,a,s)$ and contributes $d_t/(d_bd_a)$.
The two square roots from $w$ and $w^*$ cancel this factor.
Thus the sum reconstructs $x$. Summing the range projections
with the same weights gives the second identity below,
\begin{equation}
 x=\sum_w w\mathbb E_R(w^*x),\qquad
 \left.\sum_w ww^*\right|_t
 =\sum_{ba} N^t_{ba}\frac{d_b d_a}{d_t}\,1_t
 =\Dim(\Ka)\,1_t .
 \label{eq:wat}
\end{equation}
We used $\sum_b d_b N^t_{ba}=d_t d_a$ by rigidity. All sixteen
separated blocks occur on one vertical bond, since both
$L=W$ and $U=W$ there. The symbol $t$ ranges over the four
joint totals.

Take the $w$ of that bond inside a larger mixed window. Their Gram
matrix remains a projection by consistency of the expectations.
To see the implication, use the right $S(R)$-module inner product
$\mathbb E_R(x^*y)$ and define $T((a_w)_w)=\sum_w w a_w$.
Now $T^*T$ is this Gram projection. Thus
$T(1-T^*T)=0$, as seen by taking its squared norm.
Consequently $P=TT^*$ satisfies $P^2=P=P^*$ and $PT=T$.
Explicitly $P(x)=\sum_w w\mathbb E_R(w^*x)$, and $Pw=w$. For a full quasi-basis $v$ of the larger window,
\begin{equation}
 \sum_v(v-Pv)(v-Pv)^*=\sum_v vv^*-\sum_w ww^*=0 .
\end{equation}
For the mixed terms use $\sum_v v\mathbb E_R(v^*w)=w$, then use $Pw=w$
for the quadratic term. The final zero follows because both sums
in \eqref{eq:wat} for the index are the same scalar times the
identity, independently of the window. Every summand
$(v-Pv)(v-Pv)^*$ is positive, so $Pv=v$ for each $v$.
These vectors span the right module. Hence $P=1$. Passing to the limit through
windows containing the bond proves the global quasi-basis identity.
For faithfulness, if $\mathbb E(x^*x)=0$, the
Cauchy--Schwarz bound
$\mathbb E(w^*x)^*\mathbb E(w^*x)\le\|w\|^2\mathbb E(x^*x)$
kills every coefficient. The quasi-basis formula gives $x=0$.
For either $\sigma$ this gives
\begin{equation}
 \Ind(\mathbb E)=\Dim(\Ka_\sigma)=(1+\varphi^2)^2,\qquad
 \Dim(\W_{S_\sigma})/\Dim(\W_{N_\sigma})=\Ind(\mathbb E)^2 .
 \label{eq:index}
\end{equation}
Here $\Dim$ is the sum of squared simple dimensions. The same
index follows by taking the product of one bond basis in each
layer. This verifies the finite-index assumption of Theorem 1
without taking a thermodynamic limit of indices. Every mixed window contains such a bond, so the support
quantifier in \eqref{eq:qb} holds at every horizontal position.

\hd{Irreducibility}
Let $P=P_\sigma$ denote the quasilocal interior and $\Rnet$ the
quasilocal row. We claim
\begin{equation}
       P'\cap M=\Rnet,\qquad S'\cap M=Z(\Rnet)=\C .
       \label{eq:relative-row}
\end{equation}
Approximate an element of $P'\cap M$ within $\epsilon$ on
a mixed rectangle. Its entire upper part is one interior
rectangle. Transfer that word to an empty copy immediately
above it, using a partial isometry of $P$. Estimate
\eqref{eq:peel} leaves an element of the row algebra within
$3\epsilon$. Taking the limit gives one inclusion, and locality
the other. Write $P\vee\Rnet=C^*(P,\Rnet)$ for the algebra generated by
the two factors. Since $S=P\vee\Rnet$ and the row has scalar center
by Section~\ref{sec:fourrules}, the second equality follows.
This explicitly verifies irreducibility independently of the
boundary-category calculation. Alternatively one can use
Proposition~\ref{prop:translate} after proving finite index.
Thus Theorem~1 applies at fixed $\sigma$.

\subsection{Maximality inside the fixed spin code}\label{sec:maxinside}

For either $\sigma$, let $D$ be a net of allowed logical spin
operators on the same code, $S_\sigma\subset D\subset F$,
such that $S_\sigma\subset D$ satisfies the hypotheses of
Theorem 1 in Section~\ref{sec:no}. Then
\begin{equation}
                 S_\sigma\subset D\subset N_\sigma
                 \quad\text{on every window.}
 \label{eq:max-attachment}
\end{equation}
In particular both joined nets are maximal among the extensions
just specified. This conclusion uses the inclusion in the full
logical spin net. Theorem 1 itself requires no ambient code.

To prove it let $T_\sigma$ be generated by the pure interior
endomorphisms on the two spectator words. In the active-first
coordinates of Section~\ref{sec:local}, a spectator acts on the spectator word
and an element of $N_\sigma$ acts on the remaining word.
By \eqref{eq:shuffleproof} a spectator coupon remains on
the spectator word in each larger window. In the extra crossing
there it slides by naturality as a \emph{central} morphism.
Thus $T_\sigma$ commutes with $N_\sigma$ even at overlapping
supports.
For a mixed rectangle $R$ we claim
\begin{equation}
        F(R)\cap T_\sigma'=N_\sigma(R).
 \label{eq:spectator}
\end{equation}
Place a fresh copy of the interior of $R$ directly above it.
The spectator algebra contains a partial isometry $v$ that
moves both old spectator words to their new copies, provided
the copies start empty. Specifically on each spectator word
$U'$ use $(\iota\otimes1_{U'})(1_{U'}\otimes\iota^*)$ with
$\iota:\one\to U'$ the empty inclusion, in old-new order.
This is an endomorphism in the spectator category. For $b\in F(R)\cap T_\sigma'$ we have $v^*bv=v^*v b$.
Compress both sides to the initial space of $v$, with the new active tags empty as well.
In the coordinates $Y_R D_{\sigma,R}$ with
$Y_R=L\Phi_\sigma U$, the two compressions give
\[
 b=\big[(1_{Y_R}\otimes\iota^*)\, b\,(1_{Y_R}\otimes\iota)\big]
                               \otimes 1_{D_{\sigma,R}} .
\]
Indeed $b$ initially acts on $Y_R$ and the old spectator,
and after transfer acts on $Y_R$ and a unit spectator, leaving
the transported word untouched. All crossings with the new
active tags are unit crossings.
The free outer rim detects all matrix blocks, so equality holds
in $F(R)$. This proves Eq.~\eqref{eq:spectator}.
The pure row is already maximal in $F$.

Now fix a local $t\in T_\sigma$. Admissibility gives a quasi-basis for $D$ over $S_\sigma$ in
a touching rectangle translated arbitrarily far from $t$.
Each basis element commutes with $t$ by locality in $F$.
The coefficients lie in $S_\sigma$ and hence also commute
with $t$. Expanding any element of $D$ shows that it commutes
with all of $T_\sigma$. Apply Eq.~\eqref{eq:spectator} on
mixed windows and use the fixed interior on pure ones.

\para{Why restoring $F$ lies outside the finite-index comparison}
The inclusion $N_\sigma\subset F$ changes the interior from
$P_\sigma$ to $P_F$. It also has infinite index in the following
precise sense. The spectator algebra $T_\sigma$ above lies in
$N_\sigma'\cap F$. On any $k$ distinct interior sites choose
one spectator per site. Their independent binary label projections
produce $2^k$ nonzero orthogonal projections summing to one, since
each labeling gives a nonzero word and the free rim detects it.
The centers of $N_\sigma$ and $F$ are scalar by simplicity of the
units of their boundary categories. A faithful expectation
$F\to N_\sigma$ with a finite quasi-basis would bound the number
of such projections by its index, by the relative commutant bound in Proposition~\ref{prop:translate}. This is impossible. Hence the change from
$[\W_{N_{--}}]=2[\Cat]$ to $[\W_F]=0$ is consistent with that
theorem. The same obstruction to finite index holds for $-+$
even though both Witt classes then vanish.

\para{Independent chains with a specified interior}
Let $T$ be any independent quasilocal chain algebra. Use the spatial
tensor product, and view $P=P_\sigma$ as $P\otimes 1$ in $N\otimes T$,
where $N$ denotes either $S_\sigma$ or $N_\sigma$. Write $\Rnet$ for the quasilocal bottom
row algebra. Then
\begin{equation}
 (P\otimes1)'\cap(N\otimes T)=\Rnet\otimes T,\qquad
 (P\otimes1)\vee\big((P\otimes1)'\cap(N\otimes T)\big)=S_\sigma\otimes T .
 \label{eq:marked}
\end{equation}
For the first equality approximate an element of the commutant to
$\epsilon$ in a mixed window tensored with a finite chain interval.
The full interior part of that window is a rectangle. Transfer its
word to a fresh copy above it in the empty summand, using only $P$.
The strip estimate in Eq.~\eqref{eq:peel}, tensored with the
identity on the chain interval, gives
a row and chain approximant with error at most $3\epsilon$.
The reverse inclusion is locality and independence. The second
equality follows by generation. The bond operator in Eq.~\eqref{eq:pair} has
zero expectation onto $S_\sigma$ for both signs in layer 2, by the separated block
calculation above. Thus $S_\sigma\otimes T$ is a proper subalgebra for
$N=N_\sigma$, witnessed also by $\mathbb E\otimes\id_T$. For
$N=S_\sigma$ the generated algebra is the whole stack.

It follows that even different choices of $T$ on the two sides
cannot give an algebra isomorphism from a stabilized separated rule
to a stabilized joined rule carrying the specified interior onto the
specified interior. No assumption on the chain's DHR category enters.
The qualification concerning $P$ is essential to this argument.
At the level of abstract braided categories, one can compensate
the horizontal difference by an independent fusion chain, with
input $\Ac=\Ya\boxtimes\Ya$ for either $\sigma$.

\para{A sharper obstruction at the two joined nets}
Suppose now $S=N_\sigma$ and allow an additional extension $S\subset M$
as in Theorem 1, without assuming that it fits in the spin code.
The pairing $\eta^*\mu:Q\otimes Q\to\one$ is nondegenerate by
the Frobenius identities, with copairing $\mu^*\eta$.
Indeed contracting one leg reduces to
$(1\otimes\eta^*)\mu^*\mu(\eta\otimes1)=1_Q$
or its other-sided version. Commutativity implies invariance
under double exchange.
For any simple summand $a$ of $Q$ it pairs some copy of $a$
nontrivially with $a^\vee$. Balancing on the unit channel
therefore forces $\theta_a^{-2}=1$, since ribbon duality gives
$\theta_{a^\vee}=\theta_a$ for a simple object.

For $\sigma=--$ the three nonunit simples of $\Bs_{--}$ have
twists $e^{4\pi i/5},e^{4\pi i/5},e^{8\pi i/5}$. All are
excluded. Connectedness gives $Q=\one$, so the unit inclusion
is onto and $S=M$ globally. On sufficiently large touching
windows $S(K)\subset M(K)\subset S(K^{+s})$ by locality and
weak duality of $S$. Exact duality of $N_{--}$ gives equality
there, in fact on all touching rectangles by Section~\ref{sec:local}.

For $\sigma=-+$ the only remaining nonunit candidate is
$a=(\tau,\tau)$. By Ref.~\cite{DMNO}, Corollary~3.32,
\begin{equation}
 Q=\one\oplus m a,\qquad
 1\le\Dim(\W_M)=\frac{(1+\varphi^2)^2}{(1+m\varphi^2)^2}.
 \label{eq:remaining}
\end{equation}
Here $m$ is the nonnegative integer multiplicity of $a$. The
inequality gives $1+m\varphi^2\le 1+\varphi^2$. With $m=0$ the
unit already exhausts $Q$. Thus a proper global extension requires $m=1$ and $\W_M\simeq\Vec$.
Such an abstract extension exists. Indeed $\Bs_{-+}\simeq Z(\Ya)$
is Witt trivial, so the neutrality proof in Section~\ref{sec:group}
applies to $N_{-+}$ itself. Equivalently, use the canonical
Lagrangian algebra $\one\oplus(\tau,\tau)$ in Proposition~\ref{prop:real}.
It cannot be an intermediate net $N_{-+}\subsetneq M\subset F$.
The spectator argument above applies directly to a quasi-basis
over $N_{-+}$ and forces $M(K)\subset N_{-+}(K)$ in every mixed
window. The existence assertion uses no prescribed Hilbert-space
embedding of $M$.

\para{The maximum index in the four examples}
Put $d=1+\varphi^2=\Dim\Cat$. By the unitarization step in Section~\ref{sec:proof}, the twist
test applies to every connected commutative separable algebra in
$\Bs_{--}$. Thus this category is completely anisotropic, of dimension $d^2$, whereas
$\Bs_{-+}$ represents zero. Also $\Dim\ZZ=d^4$. Substitution in
\eqref{eq:maxextension} gives
\begin{equation}
\begin{array}{c|cc}
       & I_{\max}(N_\sigma)&I_{\max}(S_\sigma)\\ \hline
    -- & 1 & d^2\\
    -+ & d & d^3
\end{array}
\qquad I_{\max}(F)=1 .
\label{eq:fibmax}
\end{equation}
The bond in \eqref{eq:index} gives the same index $d^2$ in
both cases. It attains the abstract maximum for $S_{--}$.
For $S_{-+}$ it falls short by a factor $d$. The maximality
inside $F$ just proved prevents an intermediate net from attaining
the larger value on that code. Indeed every admissible such $D$
lies in $N_\sigma$. The bond expectation restricts to the
expectation for $D$ by uniqueness, so the corresponding algebra
object embeds isometrically in that for $N_\sigma$, over
$S_\sigma$. Positivity of quantum dimensions bounds its index
by $d^2$. Thus even an exact bond calculation need not exhaust
the abstract extension problem.

%% file: constraints.tex
\section{Hard constraints on the same spin vacuum}\label{sec:constraints}
The admissible inclusion $S_\sigma\subset N_\sigma$ puts the two
nets in the same class in $\Wlat$. Can each net be the maximal
logical net of finite-range constraints on these spins with this
vacuum? We use Definition~\ref{def:maximal}. The comparison in
Section~\ref{sec:maximum} gives the same conclusions for the
fixed-collar convention.

\medskip\noindent\textbf{Theorem 3 (fixed vacuum).}
\emph{Commuting constraints realize both $N_{--}$ and $N_{-+}$
as maximal logical nets. In every finite rectangle, the common
preparation Hamiltonian has the same spectrum, including
multiplicities, on the two codes.}

\emph{For either choice of $\sigma$, consider any locally finite
family of commuting projector checks of uniformly bounded range
on these spins. If the checks fix the given spin vacuum, their
maximal logical net admits no identification with $S_\sigma$ in
its empty-path state that preserves the vacuum and has bounded
spread in both directions (Definition~\ref{def:vacuum}).
This holds for any choice of representatives.}

The two assertions use different parts of the model. The first follows
from compression of arbitrary spin matrices and a count of paths.
For the second we prepare sixteen pairs whose labels can be read at
either end in the separated rule. Completeness would force the
microscopic exterior of the two ends to retain sixteen mutually
orthogonal records. The partial trace in Section~\ref{sec:fourmat} permits exactly four. This use of reduced spin states is related to the
information convex of Shi and Lu~\cite{ShiLu}. The count here concerns
neutral pairs, independently of the count of simple boundary bimodules
in Section~\ref{sec:boundary}.

\subsection{The joined codes and their spectra}
Use $\Omega_\Sigma=\widehat\Omega_\Sigma^{(1)}\otimes\widehat\Omega_\Sigma^{(2)}$ for the finite two-layer vacuum. Write $H_{0,\Sigma}=\widehat H_\Sigma^{(1)}+\widehat H_\Sigma^{(2)}$ and $\PP^0_\Sigma=\PP_\Sigma^{[2]}$ as in Section~\ref{sec:fibspins}. Let $n^\pm_{vj}$ denote the two occupation projections on layer $j$. Use free artificial rim labels.

\Needspace{9\baselineskip}
\begin{definition}[Joined codes]\defbookmark\label{def:joined}%
For $\sigma\in\{--,-+\}$ impose the additional checks
$1-n^{-\sigma_j}_{vj}$ at each interior site $v$ of layer $j$.
Their product $q_{\sigma,\Sigma}$ and the projection
$\PP^\sigma_\Sigma$ onto the joined code are
\begin{equation}
 q_{\sigma,\Sigma}=\prod_{j=1}^2\prod_{v\in I\cap\Sigma}(1-n^{-\sigma_j}_{vj}),
 \qquad \PP^\sigma_\Sigma=\PP^0_\Sigma q_{\sigma,\Sigma}.
 \label{h:proj}
\end{equation}
\end{definition}

Each added check fixes the spectator tag to the tensor unit.
All checks in $\Sigma$ commute. Both codes contain $\vac_\Sigma$,
the inverse disk image of the empty physical and rim labels.
They therefore share the same limiting spin vacuum $\vac$.

\hd{Completeness}
We use the test in \eqref{eq:maximal} and show that each class
has a representative passing the one-site collar test. Let $F$ be
the logical net of $\PP^0$. Write $\chi_K=\chi_K^{[2]}$ and
$\Gamma_K=\Gamma_K^{(1)}\otimes\Gamma_K^{(2)}$ for the two-layer
compression and lift of Section~\ref{sec:fibspins}.
We distinguish the spin projection $q_{\sigma,K}$ from its action
$e_{\sigma,K}=\chi_K(q_{\sigma,K})$ in $F(K)$. In the coordinates
of \eqref{eq:group}, the latter projects onto the summand in which
each spectator is the unit. Even a nonempty string of spectators
can fuse to the unit, so fixing only their total would give a
different projection. For every spin matrix $O$ on $K$ the
disk coordinates on a sufficiently large patch $\Sigma$ give
\begin{equation}
 \left.\PP^\sigma_\Sigma O\PP^\sigma_\Sigma\right|_{\operatorname{ran}\PP^\sigma_\Sigma}
 =\left.\iota^F_{\Sigma,K}\big(e_{\sigma,K}\chi_K(O)e_{\sigma,K}\big)
 \right|_{\operatorname{ran}\PP^\sigma_\Sigma}.
 \label{h:corner}
\end{equation}
Indeed the inactive-tag tests commute with the old disk projection.
Those outside $K$ also commute with $O$, so \eqref{eq:spin-full} gives
\eqref{h:corner} in the disk representation of the inclusion $\iota^F_{\Sigma,K}$.
On the right side we have identified the code with its image
under disk evaluation on the two layers.
For general $O$ this formula gives a compression. If $O$ passes
the test in \eqref{eq:maximal}, it commutes with $\PP^\sigma_\Sigma$
on every patch containing some $\Sigma_0$. For two such operators
we can choose a common $\Sigma_0$, so their compressions multiply
as operators on the code.
Conversely, for $a\in e_{\sigma,K}F(K)e_{\sigma,K}$, use the local
spin lift $q_{\sigma,K}\Gamma_K(a)q_{\sigma,K}$, using \eqref{eq:spin-lift}. It commutes with the old patch
projection. Each spectator test inside $K$ fixes the projection
on either side of $\Gamma_K(a)$. Those outside $K$ commute with
the lift by disjointness. Its action is $a$ on the corner.
The inclusion of corners for $K\subset H$ is
\[
      a\longmapsto e_{\sigma,H}\,\iota^F_{H,K}(a)\,e_{\sigma,H}.
\]
Indeed $e_{\sigma,H}$ is the product of the image of
$e_{\sigma,K}$ with the extra spectator tests on $H\setminus K$.
The latter commute with the old lift. The displayed map therefore
preserves multiplication and sends $e_{\sigma,K}$ to $e_{\sigma,H}$.
All crossings of frozen spectators with other letters are unit
crossings. In the interior full faithfulness of
$\Phi_\sigma^Z$ leaves precisely $\End_{\Ka_\sigma}(U)$.
On a touching window all joint-total matrices remain. No block is
lost under enlargement, since empty padding and one free outer port
per layer detect each total, also after embedding an interior matrix
by the faithful forgetful action. This identifies the faithful quotient
with $N_\sigma$ of \eqref{eq:rules}.
In particular, writing $e=e_{\sigma,K}$, the identification is
\[
 N_\sigma(K)\longrightarrow e F(K) e,\qquad x\longmapsto e\,\nu_{\sigma,K}(x)\,e .
\]
The unital embedding $\nu_{\sigma,K}$ of \eqref{eq:nu} acts on
\emph{every} spectator word. The displayed map retains just the
empty one. It sends the logical unit to $e$, which can be smaller
than $1_{F(K)}$.

\hd{Isospectrality including multiplicities}Fix the artificial rim labels $\boldsymbol c_j$ and the active physical labels $\lambda_j$ at all $m+r$ sites of each layer, including the bottom. Let $X_{\boldsymbol c_j}$ and $Y_{\lambda_j}$ be the corresponding ordered words in $\Ya$. With $k(\lambda)$ the total number of occupied physical labels, the energy and multiplicity are
\begin{equation}
 E_\lambda=\Delta k(\lambda),\qquad
 g_{\lambda,\boldsymbol c}=\prod_{j=1}^2
 \dim\Hom_{\Ya}(\one,Y_{\lambda_j}X_{\boldsymbol c_j}).
 \label{h:spec}
\end{equation}
Indeed the disk map identifies this subspace with the tensor product of these two path spaces. The checks cost zero, and forgetting the lift of either sign gives the same word. Thus the generating polynomial $\sum_{\lambda} g_{\lambda,\boldsymbol c} z^{k(\lambda)}$ agrees for each rim separately. Summing over rims proves the free-rim assertion. For example, with empty rim the single-layer multiplicity at $k$ occupied sites is $\binom{m+r}{k}\dim\Hom_\Ya(\one,\tau^k)$. The bilayer multiplicities are the convolution of two such sequences.

\hd{What the spectrum misses}The unitary identifying the path bases at a fixed window need not intertwine the oriented inclusions. By Section~\ref{sec:boundary}, for $\Cat=\mathrm{Fib}$ with twist $\theta_\tau=e^{4\pi i/5}$, the boundary categories of the two full codes are
\[
 \bD(N_{--})\simeq\Cat\boxtimes\Cat,\qquad
 \bD(N_{-+})\simeq\Cat\boxtimes\Cat^{\rev}.
\]
Their categorical central charges are $28/5$ and $0$ modulo
eight, respectively. Here is the full assignment \eqref{eq:chain}
on the same physical site spaces. A check is listed when its
eigenvalue must be one on the \emph{entire} code.
\begin{center}
\begin{tabular}{@{}llll@{}}
\toprule
Hard checks & Maximal net & Boundary category & $w(C)$\\
\midrule
None & $\Sp$ & $\Vec$ & $0$\\
Matching and squares & $F$ & $\Vec$ & $0$\\
Also freeze the $++$ spectators & $N_{--}$ & $\Cat\boxtimes\Cat$ & $2[\Cat]$\\
Also freeze the $+-$ spectators & $N_{-+}$ & $\Cat\boxtimes\Cat^{\rev}$ & $0$\\
\bottomrule
\end{tabular}
\end{center}
The last two rows each add one set of spectator tests to the
second row. The preparation Hamiltonian and its spin vacuum are
fixed throughout. In particular the class can change when the
hard constraints change. Conversely, even inequivalent local
algebras can have the same class. Table~\ref{tab:wmodels} asks
the further question of restricting an observer's operations
within a fixed code.

\subsection{What completeness would imply for two distant regions}
\label{sec:theorem3-pairs}
In the rest of the proof we allow a different family of checks
on the same spins. We will use their commutativity to replace an
arbitrary local spin matrix by one that acts on the new code.
We then use the original vacuum to bound what these matrices can
distinguish.

Let $p_\alpha$ be the replacement checks. Assume their supports
have diameter at most $d$ in the maximum metric. Write $P'_H$ for
the product of all checks supported in $H$. Local finiteness
makes this a finite product for every finite $H$.

\begin{definition}[Identification at fixed vacuum with bounded spread]\defbookmark\label{def:vacuum}%
An \emph{identification at fixed vacuum} is a $*$-isomorphism
$\alpha$ from the new quasilocal logical algebra to the quasilocal
algebra of $S_\sigma$ that preserves the vacuum state. It has
\emph{bounded spread} if there is a constant $b\ge0$ such that,
for every rectangle $K$, both $\alpha$ and $\alpha^{-1}$ send
operators supported in $K$ to operators supported in $K^{+b}$.
\end{definition}

We round $b$ and $d$ up to integers when necessary. At $b=0$
the map is an isomorphism of nets. Suppose such an
identification exists for some fixed $b\ge0$. To verify that it
preserves the vacuum state, it suffices to check the row and
interior factors separately. Each empty-path projection has
expectation one, so their product does too. This product is a
minimal projection in the separated algebra of the window.
It therefore determines the state on that algebra.

We can compute vacuum matrix elements in the logical algebra.
To see this, consider the subspace of the spin vacuum representation
fixed by every $p_\alpha$. Each logical representative $O$ commutes
with $P'_H$ whenever $H$ contains some $H_0$. Given a particular
check, enlarge $H_0$ to include its support. Both $O$ and $O^*$
then send a vector satisfying all the checks to a vector satisfying
that check. This argument applies to every check. If $OP'_H=0$
eventually, $O$ vanishes on the whole subspace. The quotient thus acts on this subspace, which contains $\vac$.
Its vacuum state is the vector functional of $\vac$. We do not
need this representation to be faithful.
In the following argument an operator of $S_\sigma$ acts on the
new code through $\alpha^{-1}$. In the other direction, if $O$
represents a class $[O]$ of the new code, its image in the
separated algebra is $\alpha([O])$.

\hd{Local spin matrices}For any spin matrix $O$ supported on $K$ set
\begin{equation}
 P[K]=\prod_{\alpha:\,\supp p_\alpha\cap K\ne\varnothing}p_\alpha,
 \qquad O^\natural=P[K]\,O\,P[K].
 \label{h:dress}
\end{equation}
This operator is supported in the $d$-neighborhood of $K$. A check meeting $K$ acts as the identity on either side of $O^\natural$. All remaining checks commute with every factor. Thus $O^\natural$ has a logical class by completeness. Between vectors satisfying all checks, $O$ and $O^\natural$ have the same matrix elements. If $K_1^{+d}$ and $K_2^{+d}$ are disjoint, $O_i$ is supported
in $K_i$, and $\xi,\eta$ satisfy all replacement checks, then
\begin{equation}
 \langle\xi,O_1 O_2\eta\rangle=
 \langle\xi,O_1^\natural O_2^\natural\eta\rangle .
 \label{h:two}
\end{equation}
Each inserted projector commutes past the distant operator and fixes the vector on its side. Neither $O_i$ has to preserve the code. This step would fail for an independently prescribed subnet of the full logical algebra.

\hd{Sixteen states}Choose two distant columns. In each column mark the bottom site and its first interior neighbor. For $s=(b_0,a_0)\in\Irr(\Ac)^2$, put $b_0,b_0^\vee$ on the two bottom marks and $a_0,a_0^\vee$ on the interior marks. Fuse each pair separately to the unit, with all other sites empty. In each pure vacuum block a matrix unit takes the empty path to that normalized path. Apply $\alpha^{-1}$ to their product and choose a spin
representative $X_s$ of the resulting class. It has finite
support by bounded spread. Since $\alpha$ preserves the vacuum,
$\psi_s=X_s\vac$ is a unit vector satisfying every replacement
check. Explicitly, writing $\eta_c$ for the normalized pair path in the indicated factor and $\emptyset$ for its empty path, the logical action of $X_s$ on the preparation window is
\[
   \big(\ket{\eta_{b_0}}\bra{\emptyset}\big)_B\otimes
   \big(\ket{\eta_{a_0}}\bra{\emptyset}\big)_I .
\]
The support of $X_s$ can span the whole interval. Only the marked sites carry nonempty labels.

Let $a$ bound the diameter of the rectangular supports of individual
terms of the original preparation Hamiltonian. Enclose each pair of marks
in a bottom rectangle $A_i$ with margin $>a+d+b$ on its three free
sides. Enlarge each to $K_i$ by at least one site on these sides.
Fix these sizes first. Then separate the columns so that
$K_1^{+(d+b)}$ and $K_2^{+(d+b)}$ are disjoint.
The two enlargements in this bound have different origins.
The map $O_i\mapsto O_i^\natural$ costs at most $d$ sites on each
side, and applying $\alpha$ costs at most $b$ more. These lengths are independent of the length of the
pair-creation operator $X_s$. For the original positive terms $h$ and
arbitrary spin matrices $O_i$ we claim
\begin{align}
 h\psi_s&=0 &&\text{if $\supp h$ misses $A_1\cup A_2$},\label{h:ground}\\
 \langle\psi_t,O_1O_2\psi_s\rangle&=0
 &&\text{if $t\ne s$ and $O_i\in\Sp(K_i)$}.\label{h:off}
\end{align}
For \eqref{h:ground}, dress $h$ using \eqref{h:dress}. The operator $\alpha([h^\natural])$ is supported in the
$(d+b)$-enlargement of a rectangle of diameter at most $a$
containing $\supp h$. The margin around the marks ensures that
this enlargement contains none of them. The projection onto the two
empty words there is minimal and has probability one both on the
prepared path and in the vacuum. This remains true if the rectangle
lies between the endpoints, since all its strands are units. Thus
\[
 \langle\psi_s,h\psi_s\rangle
 =\langle\psi_s,h^\natural\psi_s\rangle
 =\langle\vac,h^\natural\vac\rangle
 =\langle\vac,h\vac\rangle=0 .
\]
Positivity gives the vector equation. For \eqref{h:off} use
\eqref{h:two}. On $K_1^{+(d+b)}$ the joint spectral projection $z_s$
for the two separate totals $s$ is central
in the separated algebra. It commutes with the left dressed image
by this centrality and with the right one by locality. It acts as
$\delta_{st}$ on the prepared path for $t$, since only the two left
marks occur there. With $Z_s$ the action of $\alpha^{-1}(z_s)$ on the new code
and $T=O_1^\natural O_2^\natural$, we therefore have
\[
 \langle\psi_t,T\psi_s\rangle
 =\langle\psi_t,T Z_s\psi_s\rangle
 =\langle Z_s\psi_t,T\psi_s\rangle=0\qquad(t\ne s).
\]
Equation~\eqref{h:two} now gives \eqref{h:off}. Crucially
this vanishing holds for \emph{all} microscopic $O_i$, before dressing.

\subsection{The microscopic vacuum limits the number of labels}

\hd{Passage to a finite patch}Use the \emph{original} vector $\vac_\Sigma$ with empty artificial rim. For a sufficiently large finite rectangle $\Sigma$, $\psi_{s,\Sigma}=X_s\vac_\Sigma$ has norm one and satisfies \eqref{h:ground}--\eqref{h:off} exactly for tests in $\Sigma$. In fact Section~\ref{sec:spinstate} gives eventual equality in \eqref{eq:spin-state} for vacuum expectations of any fixed local spin matrix. Apply it to the finite list of matrix units in \eqref{h:off}, conjugated by the $X_s$, and to the original terms meeting the supports of the $X_s$. The other terms in \eqref{h:ground} commute past $X_s$ and annihilate $\vac_\Sigma$. No new finite-volume check is assumed to fix $\vac_\Sigma$.

\begin{figure}[ht]
\centering
\begin{tikzpicture}[x=1cm,y=1cm,font=\small]
 \fill[netblue!7] (0,0) rectangle (14.8,3.15);
 \draw[ink,thick] (0,0) rectangle (14.8,3.15);
 \foreach \x/\i in {1.2/1,9.2/2}{
  \begin{scope}[shift={(\x,0)}]
  \fill[netblue!19] (0,0) rectangle (4.4,1.91);
  \fill[netred!13] (1,0) rectangle (3.4,1.04);
  \draw[netred,thick] (1,0)--(1,1.04)--(3.4,1.04)--(3.4,0);
  \draw[netblue,very thick] (0,0)--(0,1.91)--(4.4,1.91)--(4.4,0);
  \node[netred] at (1.63,.52) {$A_{\i}$};
  \fill[netred] (2.53,.20) circle (2.4pt) (2.53,.69) circle (2.4pt);
  \node[netblue] at (2.2,1.47) {$C_{\i}=K_{\i}\setminus A_{\i}$};
  \node[netblue,anchor=south] at (2.2,1.98) {cut $\i$};
  \end{scope}
 }
 \draw[ink,very thick] (0,0)--(14.8,0);
 \node at (7.4,2.69) {empty outer rim};
 \node[netblue] at (7.4,1.36) {$Y$};
 \node[anchor=north] at (7.4,-.05) {physical bottom row $B$};
 \node[anchor=north west] at (.15,3.05) {$\Sigma$};
\end{tikzpicture}
\caption{\label{fig:caps}Trace out both larger rectangles $K_i$, including the two marked sites in each. The exterior $Y=\Sigma\setminus(K_1\cup K_2)$ and the two collars $C_i$ satisfy all original checks and empty-label tests internal to their union. Only the red inner cuts have free labels in that union.}
\end{figure}
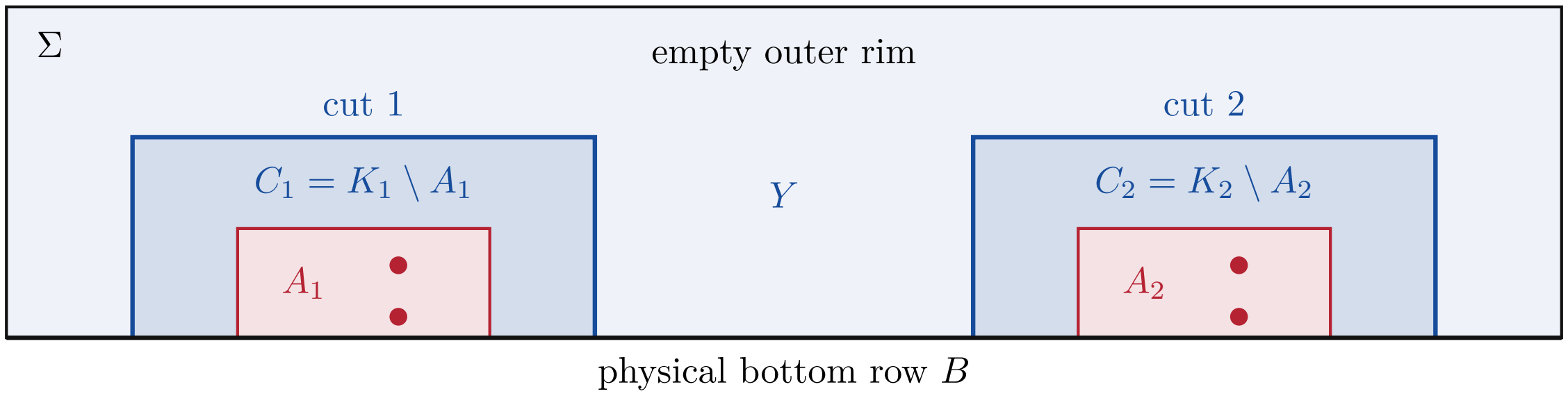

\hd{Orthogonal exterior supports}Set $Y=\Sigma\setminus(K_1\cup K_2)$ and
$C_i=K_i\setminus A_i$, as in Fig.~\ref{fig:caps}. Write
$\rho_s^Y=\operatorname{Tr}_{K_1 K_2}
(\ket{\psi_{s,\Sigma}}\bra{\psi_{s,\Sigma}})$ for the reduced
spin matrix on $Y$. Expand $\psi_{s,\Sigma}=\sum_\mu\ket{\mu}_{K_1 K_2}\otimes v_{s,\mu}$ in a product basis of the two rectangles. Taking the products of matrix units in \eqref{h:off} gives
\begin{equation}
 \langle v_{t,\nu},v_{s,\mu}\rangle=0\quad(s\ne t)
 \quad\Longrightarrow\quad \rho_s^Y\rho_t^Y=0 .
 \label{h:disjoint}
\end{equation}
Indeed $\rho_s^Y=\sum_\mu\ket{v_{s,\mu}}\bra{v_{s,\mu}}$.
Its support as a positive matrix is precisely the span of its
coefficient vectors. Thus the sixteen states require sixteen nonzero, mutually orthogonal supports on $Y$.

\hd{The shapes on which evaluation is complete}
Set $G=\Sigma\setminus(A_1\cup A_2)$. After expansion in any basis
on the two cores, \eqref{h:ground} puts each coefficient on $G$ in the
original code with empty physical tags. The outer rim is empty because
the $X_s$ miss it. We need the code on a region with two indentations.

\begin{lemma}\label{lem:notches}
Let $R$ consist of consecutive columns. In each column the sites
of $R$ form a nonempty interval, and all intervals have the same
top row. Set all physical tags to the tensor unit. For each
choice of labels on the exposed legs, $E_R$ maps the code
isometrically onto the corresponding disk path space.
\end{lemma}
\begin{proof}
Let the heights be $h_x$. Attach columns from left to right. Each new
join has $k=\min(h_x,h_{x+1})$ bonds and adds exactly $k-1$ squares.
Thus $f_R=\sum_x(\min(h_x,h_{x+1})-1)$ with the sum over adjacent pairs.
The normalization in \eqref{eq:weight} factors at every step as in
\eqref{eq:schmidt}. This proves coisometry onto the disk space.

For injectivity on the code, first impose matching. The span of the
local square kernels lies in the kernel of total evaluation by
substitution. Work modulo this span. On a square, fix the four sets
of external legs and replace a tensor by one with the same evaluation
and with its \emph{bottom} bond equal to the unit. This is possible
since the other three bonds form a tree. Each one-bond join is unitary
on matched labels by \eqref{eq:schmidt}, and the remaining square
factor $D_{\mathcal Y}^{-1/2}$ per layer is nonzero. Perform these
replacements from bottom to top. A previously fixed bond is never a
perimeter bond of a later square, and fixed external labels are
unchanged. All horizontal bonds except those in the top row have
now been removed. Evaluation on the surviving tree is injective.
Hence every vector of zero evaluation belongs to the indicated span.
Its orthogonal complement is the simultaneous code.
\end{proof}

This applies to $G$, $Y$, both $C_i$ and either intermediate union
$Y\cup C_i$ in Fig.~\ref{fig:caps}. Each attachment to $Y$ is along
a single interval. All the regions used here are disks.

\subsection{Four exterior density matrices suffice}\label{sec:fourmat}
Work in $\Ac$ for the two layers. Write $D_2=(1+\varphi^2)^2$ for its global dimension. For a given choice of inner cut labels let $J_1,J_2$ be the two words along the red cuts in Fig.~\ref{fig:caps}. All other labels in the word of $G$ are units. Its path space is
\begin{equation}
 \Hom_{\Ac}(\one,J_1 J_2)
 \cong \bigoplus_{q\in\Irr(\Ac)}
    \Hom_{\Ac}(q,J_1)\otimes\Hom_{\Ac}(q^\vee,J_2).
 \label{h:split}
\end{equation}
In the two-cut calculation the single-subscript symbol
$\gamma_q$ denotes the normalized cup $\bar R_q/\sqrt{d_q}$
in the order $q,q^\vee$. Varying the red words means taking direct
sums on the two sides of \eqref{h:split}. Choose orthonormal isometries
$u_i:q_i\to J_i$, where $q_1=q$, $q_2=q^\vee$. A basis vector of $G$
is the inverse disk image of $(u_1\otimes u_2)\gamma_q$.

\hd{Two cuts at the spin level}
Let $k_i=\mathrm{width}(K_i)+2\,\mathrm{height}(K_i)$ be the number of
bonds cut along the three free sides of $K_i$. Use a multi-index
$\eta_i=(\boldsymbol c_i,\alpha_i)$ for a word of $k_i$ labels in $\Ac$
and an orthonormal isometry $\alpha_i:q_i^\vee\to X_{\boldsymbol c_i}$.
The opposite arc has the reverse dual word. Set
$\bar\alpha_i=(\alpha_i^\vee)^*$ using pivotal identification, and put
\begin{equation}
 w_i(q_i,\eta_i)=\frac{\prod_{\ell=1}^{k_i}d_{c_{i,\ell}}}{D_2^{\,k_i-1}d_{q_i}},
 \qquad \sum_{\eta_i}w_i(q_i,\eta_i)=1 .
 \label{h:weights}
\end{equation}
Normalization is \eqref{eq:schmidtweight} in the product category.
In the cyclic order of Fig.~\ref{fig:contraction}, the three spin
vectors used below are the inverse disk images of
\[
 \begin{array}{c|ccc}
    &C_1&Y&C_2\\ \hline
  \text{path}&(u_1\otimes\alpha_1)\gamma_q
             &(\bar\alpha_1\otimes\bar\alpha_2)\gamma_q
             &(\alpha_2\otimes u_2)\gamma_q .
 \end{array}
\]
Rotating the right collar uses the pivotal rotation of the normalized
cup. There is no braid of ordinary legs. Each displayed family is
orthonormal over its indices, by composing its isometries with their
adjoints and using $\gamma_q^*\gamma_q=1$. Different totals have zero
overlap since $\Hom(q,q')=0$ for distinct simples. Different exposed
words are in orthogonal spin registers.

\input{cut-figure}
To check the coefficient, contract the first arch with a possibly
different dual basis element. The pairing is zero unless both word
and multiplicity index match. On a match the two boxes cancel, leaving
$\operatorname{ev}_q:q^\vee q\to\one$. The cup equation is
\[
 (1_q\otimes\operatorname{ev}_q\otimes1_{q^\vee})
                  (\gamma_q\otimes\gamma_q)=d_q^{-1/2}\gamma_q .
\]
The other arch gives the same factor. Thus there is one remaining
normalized cup with coefficient $1/d_q$, in either order. Each join
also contributes $(\prod_\ell d_{c_{i,\ell}}/D_2^{\,k_i-1})^{1/2}$
by \eqref{eq:weight}. Taking the adjoint gives the following expansion
in the \emph{ordinary spin tensor product}, with $y$ the middle vector,
\begin{equation}
 \sum_{\eta_1,\eta_2}\sqrt{w_1(q,\eta_1)w_2(q^\vee,\eta_2)}
 \ \ket{u_1,\eta_1}_{C_1}\ket{u_2,\eta_2}_{C_2}
 \ket{y_{q,\eta_1,\eta_2}}_Y.
 \label{h:glue}
\end{equation}
No other coefficient occurs. Equivalently, the displayed terms already
have squared norm one by \eqref{h:weights} and the joining map is a
coisometry by Lemma~\ref{lem:notches} and \eqref{eq:schmidt}.

\hd{The partial trace}
Write $\xi=(q,u_1,u_2)$ for the input basis index, including its red
words, and $V$ for the embedding in \eqref{h:glue}. Trace out the two collars. The inner product on $C_1$ requires
the same $q,u_1,\eta_1$ in the bra and the ket, and the one on
$C_2$ requires the same $q^\vee,u_2,\eta_2$. For a surviving term
the two square roots in \eqref{h:glue} multiply to
$w_1(q,\eta_1)w_2(q^\vee,\eta_2)$. Denote the resulting matrix
on $Y$ by $\rho_q$. On matrix units this gives
\[
 \tr_{C_1 C_2}\big(V\ket{\xi}\bra{\xi'}V^*\big)=\delta_{\xi,\xi'}\,\rho_q.
\]
In particular the many paths at fixed $q$ all give the same reduced
matrix. For an arbitrary input entangled with the cores, let
$f_s(\mu,\xi)$ be its coefficients in a core basis $\mu$ and the
above disk basis. Tracing the cores as well gives
$p_{s,q}=\sum_{\mu,u_1,u_2}|f_s(\mu,q,u_1,u_2)|^2$ and
\begin{align}
 \rho_s^Y&=\sum_{q\in\Irr(\Ac)}p_{s,q}\,\rho_q,\qquad
 p_{s,q}\ge0,\qquad\sum_qp_{s,q}=1,\nonumber\\
 \rho_q&=\sum_{\eta_1,\eta_2}w_1(q,\eta_1)w_2(q^\vee,\eta_2)
 \ket{y_{q,\eta_1,\eta_2}}\bra{y_{q,\eta_1,\eta_2}} .
 \label{h:mixture}
\end{align}
The $\rho_q$ have trace one and pairwise orthogonal support, since
the $Y$ paths for different $q$ are orthogonal. Two mixtures with a
common positive coefficient therefore have overlapping support. Thus the sets $\{q:p_{s,q}>0\}$ would have to be nonempty and
pairwise disjoint by \eqref{h:disjoint}. There are sixteen values
of $s$ and only four possible values of $q$. This contradiction
proves the obstruction.

\hd{Sharpness}The joined code of \eqref{h:proj} has four pairs of precisely this kind. Use only the two bottom sites with labels $t,t^\vee$ and leave all interior labels empty. The joint-total projection of a left touching window measures $t$ in $N_\sigma$. The argument for two regions now gives four disjoint exterior supports. The bound is attained for both sign choices. This completes the proof of Theorem 3.

\begin{remark}[Which labels are counted]\label{rem:labels}
Each pair has trivial total charge. We count the possible charges
at one end of the pair. The boundary DHR calculation instead counts
simple transportable correspondences (Definition~\ref{def:boundary}).
The two counts refer to different objects.
\end{remark}

\subsection{A second obstruction when the pure actions are fixed}
There is a shorter local test when the pure bottom and interior operations keep their concrete action on the spin vacuum. It does not require the proposed new checks to commute. We state exactly which changes it excludes.

\hd{Local support lemma}Let $\mathcal V_S=\overline{S_\sigma\vac}$, using the original lifts on the joined code. For every touching rectangle $K$ and positive spin matrix $h$ on $K$,
\begin{equation}
 h\mathcal V_S=0\qquad\Longrightarrow\qquad h\PP^\sigma_K=0 .
 \label{h:saturation}
\end{equation}
Here the projection on the right is the entire free-rim code of $K$, including all its joint totals.

\hd{Proof}Write $x=e_{\sigma,K}\chi_K(h)e_{\sigma,K}\in N_\sigma(K)$ in the coordinates of \eqref{h:corner}. This is positive. Here $L=W^{\otimes r}$ and $U=W^{\otimes m}$ denote the
\emph{entire} active objects of $K$, including the unit summands and
all path multiplicities. First add a strip on the left, placing
$L^\vee$ along its bottom and units on all other new sites. Then add
full-width rows above the enlarged window and put $U^\vee$ there,
in reversed dual order with any unused sites empty. This is possible
because $W$ is self-dual in each active realization. In the resulting
inclusion the only strands moved past $K$ in the first step are
units, and the second step appends the new rows. The occupied word is
\[
                   L^\vee\ \underbrace{L\,U}_{K}\ U^\vee .
\]
Prepare the product of the normalized cups for $L^\vee L$ and $U U^\vee$. Each cup has total unit in its own factor, so two pure matrix units prepare this vector $\zeta$ from $\vac$. By closing the two cups in the spherical trace,
\begin{equation}
 0=\langle\zeta,h\zeta\rangle
   =\frac{\tr_{\rm cat}(x)}{d_Ld_U}
   =\frac{\sum_{t\in\Irr(\Ac)}d_t\,\tr(x_t)}{d_Ld_U}.
 \label{h:faith}
\end{equation}
Here $x_t$ is the matrix at joint total $t$. All weights are positive, hence $x=0$. Eq.~\eqref{eq:spin-average}, with the inactive tags fixed to the unit, writes each $x_t$ as a sum of positive diagonal compressions of $h$ over all cut paths with strictly positive weights. More explicitly, for an orthonormal path index $u$ of total $t$ in
$LU$ and a cut index $(\boldsymbol c,\alpha)$ on the $k$ bonds along
the three free sides of $K$, the coefficient of the
corresponding diagonal matrix element of $h$ in \eqref{h:faith} is
\[
  \frac{d_t}{d_Ld_U}\,
  \frac{\prod_\ell d_{c_\ell}}{D_2^{\,k-1}d_t}
    =\frac{\prod_\ell d_{c_\ell}}{D_2^{\,k-1}d_Ld_U}>0 .
\]
These weights sum to one by \eqref{eq:schmidtweight} and
$\sum_t d_t\dim\Hom(t,LU)=d_Ld_U$. Every diagonal compression
therefore vanishes. The corresponding vectors span $\operatorname{ran}\PP^\sigma_K$, so $h^{1/2}$ kills this range. This proves \eqref{h:saturation}.

\hd{Consequences}If the new code contains $\mathcal V_S$, every local failure operator $1-p_\alpha$ satisfies \eqref{h:saturation}. Enlarge its support down to $B$ within any touching $\Sigma$ containing it. The entire old code then satisfies the check. For the joint solution projection $P'_\Sigma$ this gives
\begin{equation}
                         \PP^\sigma_\Sigma\le P'_\Sigma .
 \label{h:contain}
\end{equation}
Under the stated inclusion of $\mathcal V_S$ in the new code,
adding checks to the joined code cannot shrink its free-rim
space on any touching window. Replacing checks while keeping
its finite-volume dimension also forces equality there. In either
case the bond operator of \eqref{eq:pair} survives. For unrestricted replacements the inclusion alone is insufficient, since an old operation may fail to preserve an enlarged space. The two-region argument covers this case for commuting checks.

\hd{Direct test on the bond}With fixed concrete actions and commuting replacement checks there is also a local contradiction. Let $D$ create a bottom--interior pair in the joint unit channel, as in Eq.~\eqref{eq:pair}. Both $\vac$ and $D\vac$ satisfy the new checks by \eqref{h:contain}. Apply \eqref{h:dress} with the new checks to its old spin lift. The new logical matrix obeys $D^\natural\vac=D\vac$, orthogonal to $\mathcal V_S$. Thus a local transfer is unavoidable even after arbitrary commuting replacements.

\subsection{Scope and two spectral checks}

\hd{Why the separated subnet is consistent}In one layer the bond operation
$D=\ket{\tau,\tau\,;\,\one}\bra{\one,\one\,;\,\one}$ creates a bottom label and an interior label in the unit joint channel. The other layer is idle. The vector $D\vac$ has norm one and belongs to the joined code. Its bottom total is $\tau$ on any sufficiently large interval containing the bond. Every finite separated operation on the empty path has bottom total $\one$ on a common larger interval. Consequently $D\vac\perp\mathcal V_S$. In the original subnet description the spin matrices in \eqref{h:dress} need not be permitted by the rule. Thus there is no conflict between the sixteen separated labels and the microscopic bound.

If one requires the joint solution space in the spin vacuum representation to be generated from $\vac$ by all local logical operations, \eqref{h:contain} gives an obstruction even for noncommuting replacements with unchanged concrete pure actions. Indeed the joint space contains $D\vac$, but a full separated net would generate only $\mathcal V_S$. For commuting checks, if $P$ projects onto the joint solution space, then $PO\vac=O^\natural\vac$ for every local $O$. Indeed all checks disjoint from its support already fix $O\vac$. Density proves cyclicity. We do not infer it for arbitrary noncommuting checks. With neither cyclicity nor local compression, a replacement permitting additional states outside the logical cyclic space is not excluded by this argument.

\hd{The vacuum representation}On the cyclic joined space, the finite-path basis consists of finitely many occupied sites and a choice of fusion path to the unit in each layer. All such vectors are obtained by matrix units in touching rectangles. Empty padding adds only unit crossings, so the identifications of these basis vectors for $--$ and $-+$ agree on enlargement. They intertwine the restricted energy operators, diagonal with eigenvalues \eqref{h:spec}, and hence their self-adjoint closures. This identifies Hilbert spaces with their Hamiltonians. A local operator can act in the presence of nonempty exterior labels, where the crossings retain the sign.

\hd{A separate finite-penalty check}Even on the unrestricted spin space the two operators $H_{0,\Sigma}+\kappa\sum_{v\in I\cap\Sigma,j}n_{vj}^{-\sigma_j}$ have the same spectrum for any common $\kappa\ge0$. In a single layer complex conjugation in the real Fibonacci recoupling gauge interchanges the two half-braidings, since the elementary exchange phases are conjugate to their inverses. It takes $T$ to $j_+(V)j_-(V)$. Use the unitary braiding in the center to restore the order of the two tags at every interior site. The resulting single-layer antiunitary exchanges $n^+$ and $n^-$, fixes the bottom tests and preserves the edge labels. More explicitly let $J_p$ be simultaneous coefficient conjugation on
the square followed by the four local reorderings (identity on $B$),
and $J_{\rm out}$ the same operation on the ordered output tags and
conjugation on the fusion coefficients. Then
$E_p J_p=J_{\rm out}E_p$. Indeed cups and weights are real in
\eqref{eq:fibdata}, conjugating each crossing changes its lift, and
the reordering is a morphism of central objects for the conjugated
lift, so slides through every subsequent gathering crossing by
naturality. Both sides vanish on a mismatch. Thus $J_p$ preserves
$E_p^*E_p$. The second-layer spectra coincide, and adding the unchanged first-layer energies proves the claim. This argument does not tensor an antiunitary with a linear identity. The finite penalty is optional and does not define the hard logical net.

\subsection{Unboundedly many classes at fixed spectral data}
\Needspace{10\baselineskip}
\begin{proposition}\label{prop:many}
For each $n\ge1$ one can choose a spin lattice, a vacuum and a
preparation Hamiltonian together with $n+1$ sets of hard constraints
that give distinct classes in $\Wlat$. All $n+1$ choices have the
same boundary fusion rules and the same restricted spectrum in
every rectangular window. For $n=10m$, at least $m+1$ of them
also have the same categorical central charge modulo eight.
\end{proposition}
\begin{proof}
Use $n$ independent bilayers. In $k$ of them choose $--$ and in the
remaining $n-k$ choose $-+$. The compression and lift in
\eqref{h:corner} tensorize by expanding an arbitrary spin matrix
as a sum of simple tensors, so these are full logical nets also
for operations coupling the copies. Equation~\eqref{h:spec}
gives the same spectral polynomial for each factor and hence for its
$n$th power. The boundary categories have the common underlying
fusion category $\Ya^{\boxtimes 2n}$, and by Proposition~\ref{prop:stack}
their Witt classes are $2k[\Cat]$. The Fibonacci class has infinite
order~\cite[Corollary 5.20 and Section 6.4]{DMNO}. Indeed the category
is simple and nonpointed, its nonunit object has twist squared
different from one, and its multiplicative central charge distinguishes it
from its reverse. The twist test above precludes every nontrivial
connected commutative separable algebra, after unitarization.
Thus the $n+1$ classes are distinct. The central charge is
$28k/5$ modulo eight. Taking $k=0,10,\ldots,10m$ proves the last claim.
\end{proof}
The number of spins is fixed within each such comparison. It grows
with $n$. In particular the assertion does not require infinitely
many independent tags in a single finite-dimensional site.

%% file: cut-figure.tex
\begin{figure}[htbp]
\centering
\begin{tikzpicture}[x=1cm,y=1cm,font=\small]
 \node[anchor=west] at (0,3.16) {\textbf{(a)} One collar};
 \begin{scope}[shift={(0.22,.52)},x=.48cm,y=.49cm]
  \fill[netblue!13] (1,0) rectangle (8,4);
  \fill[netred!12] (3,0) rectangle (6,2);
  \foreach \x in {0.5,1.5,...,8.5}{
   \draw[black!42] (\x,.5)--(\x,4.5);
   \foreach \y in {.5,1.5,...,4.5}{\fill (\x,\y) circle(1.05pt);}
  }
  \foreach \y in {.5,1.5,...,4.5}{\draw[black!42] (.5,\y)--(8.5,\y);}
  \draw[netblue,very thick] (1,0)--(1,4)--(8,4)--(8,0);
  \draw[netred,thick] (3,0)--(3,2)--(6,2)--(6,0);
  \draw[thick] (0,0)--(9,0);
  \node[netred,anchor=north] at (4.5,0){$A_i$};
  \node[netblue,anchor=north] at (2,0){$C_i$};
  \node[anchor=north] at (8.5,0){$Y$};
 \end{scope}
 \node[anchor=west] at (5.05,3.16) {\textbf{(b)} Gluing at fixed $q$ and fixed cut words};
 \begin{scope}[shift={(5.65,.14)},x=1.58cm,y=1cm]
  \foreach \x/\l in {0/C_1,2/Y,4/C_2}{
   \draw[thick] (\x,1.32) .. controls (\x,.43) and ({\x+1},.43) .. ({\x+1},1.32);
   \node at ({\x+.5},1.12) {$\gamma_q$};
   \node at ({\x+.5},.26) {$\l$};
  }
  \foreach \x/\l in {0/u_1,1/\alpha_1,2/\bar\alpha_1,3/\bar\alpha_2,4/\alpha_2,5/u_2}{
   \draw[fill=white] ({\x-.22},1.32) rectangle ({\x+.22},1.83);
   \node at (\x,1.575){$\l$};
  }
  \foreach \x/\i in {1/1,3/2}{
   \draw[netblue,thick] (\x,1.83) .. controls (\x,2.56) and ({\x+1},2.56) .. ({\x+1},1.83);
   \node[netblue] at ({\x+.5},2.63){cut $\i$};
  }
  \foreach \x/\i in {0/1,5/2}{
   \draw[netred,thick] (\x,1.83)--(\x,2.34);
   \node[netred] at (\x,2.63){$J_{\i}$};
  }
 \end{scope}
\end{tikzpicture}
\caption{\label{fig:contraction}The microscopic cut and its contraction.
(a) Each crossing of the blue line with a lattice bond supplies one
label $c_{i,\ell}$. Here $k_i=7+2\cdot4=15$. The red legs stay open.
(b) Read from bottom to top. Each box is an isometry into a word.
The right collar is rotated to put its red word last. Each blue arch
contracts a word with its dual by the ordinary, unnormalized evaluation.
The bond weights are given in \eqref{h:weights}.}
\end{figure}
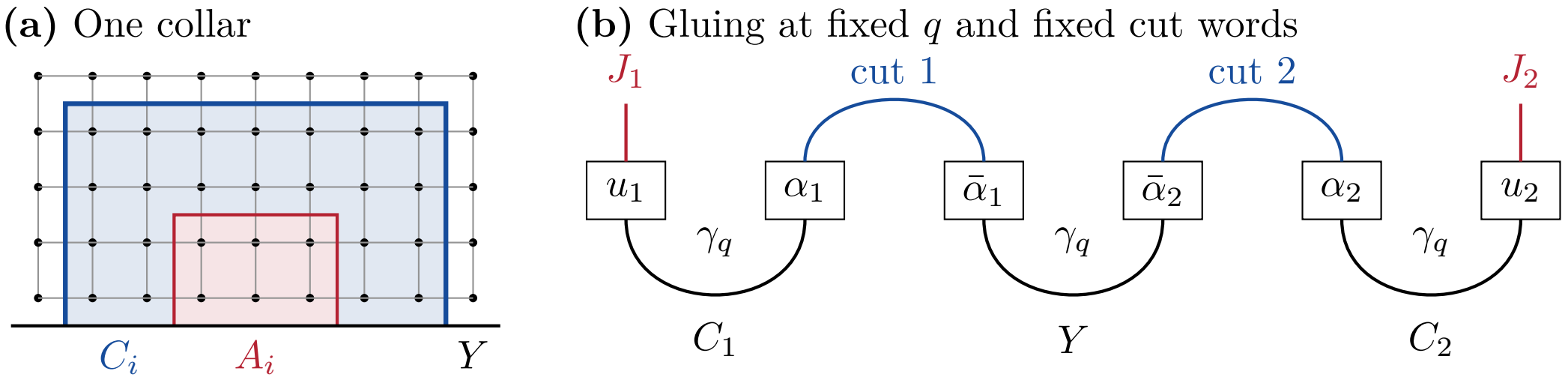

%% file: bulk.tex
\section{Oriented strips and their planar completion}\label{sec:bulk}

We ask two questions. First, what can we learn from the way two
ordered strips fit together? The answer in \eqref{eq:stripclass}
uses just these two strips. Second, what remains after we allow
arbitrary subdivisions and then forget the chosen strips?
Definition~\ref{def:completion} specifies the resulting bicategory
of lines. Readers interested in this construction can start there
with the intersection formula \eqref{eq:intersection}.

Our conclusions concern this particular completion. Other planar
constructions, such as cone representations of a chosen state,
may give different answers. We work with complex-linear
bicategories. We normalize the evaluation of a simple seam
algebraically and do not assume that it is an isometry.

\subsection{What is tested on the original net}

Write $P$ for one of the interior nets of
Section~\ref{sec:fourrules}, extended to $\Z^2$ with the same
rectangular inclusions. A strip $K\times\Z$ has finite width and
infinite height. Its finite windows are $K\times J$.

There are three products in this appendix. We use $\diamond$
to fuse two correspondences of the same strip by the usual
DHR tensor product. The operation $\star$ combines neighboring
strips from left to right. We will construct it by asking which
maps into a sector of the wider strip are possible. Finally
$\circ$ between junctions denotes composition, which identifies
the two actions of the intermediate line. We use the word
\emph{tangential} for $\star$ and \emph{normal} for $\diamond$.

\begin{definition}[Strip category]\defbookmark\label{def:strip}%
For a horizontal interval $K$ and a vertical interval $J$, set
\begin{equation}
 \mathfrak P_K(J)=P(K\times J),\qquad
 \mathfrak P_K=\overline{\bigcup_J \mathfrak P_K(J)},\qquad
 \calD_K=\DHR_{\rm bimod}(\mathfrak P_K).
 \label{eq:strip}
\end{equation}
Use the frame condition \eqref{eq:frame} on the vertical chain
and order the exchange from bottom to top. Write $\diamond$ for
the tensor product in $\calD_K$ and $p_K$ for its unit, the
regular $\mathfrak P_K$ correspondence.
\end{definition}

\begin{definition}[Seam spaces]\defbookmark\label{def:seam}%
Let $\lambda=(K_1,\ldots,K_m)$ partition $K$ into consecutive
intervals from left to right. Set $B_\lambda=\bigotimes_i\mathfrak P_{K_i}$
and let it act on $\mathfrak P_K$ by multiplication.
For $X_i\in\calD_{K_i}$ and $Z\in\calD_K$, the \emph{seam space} is
\begin{equation}
 {\cal J}_\lambda(X_1,\ldots,X_m;Z)=
 \Hom^{\rm adj}_{B_\lambda-\mathfrak P_K}
 \left((\bigodot_i X_i)\otimes_{B_\lambda} \mathfrak P_K,\,Z\right).
 \label{eq:seam}
\end{equation}
Here $\bigodot$ denotes the exterior tensor product of Hilbert
modules and $\Hom^{\rm adj}$ consists of adjointable bimodule maps.
\end{definition}

In our path nets, multiplication embeds $B_\lambda$ faithfully in
$\mathfrak P_K$. At each finite stage the tensor product of
nonzero summands is nonzero. The left action in \eqref{eq:seam}
tests the strips separately. The right action tests the entire
union, including operators across the cuts. More explicitly, put $U=\bigodot_i X_i$. In the source
of \eqref{eq:seam} identify $ub\otimes a$ with $u\otimes ba$ for
$b\in B_\lambda$, $a\in \mathfrak P_K$. The left action of
$B_\lambda$ is on $u$, and the right action of the full strip
algebra is on $a$. A seam map $T$ satisfies
\[
 T(bu\otimes a)=b\,T(u\otimes1)\,a .
\]
Only the target $Z$ is required to be a DHR correspondence of
the wider strip. In particular the formula makes sense before
we know whether any object represents the seam spaces.

\Needspace{10\baselineskip}
\begin{definition}[Oriented two-strip test]\defbookmark\label{def:one-side}%
For two adjacent strips $K_1,K_2$ in left-to-right order,
let $K=K_1\cup K_2$. Define $\mathcal L_{K_1,K_2}(P)$ as the full
additive subcategory of $\calD_{K_2}$ generated by the simple objects
\begin{equation}
 \Irr\mathcal L_{K_1,K_2}(P)=
 \{X\in\Irr\calD_{K_2}\mid
 \exists\, Z\in\calD_K,\ {\cal J}_{(K_1,K_2)}(p_{K_1},X;Z)\ne0\}.
 \label{eq:one-side}
\end{equation}
\end{definition}

We keep the left strip in the regular correspondence $p_{K_1}$.
A simple object on the right passes the test if some seam to
a DHR object of the union is nonzero. We still have to prove
that the selected objects form a braided fusion category.
We do so for planar path nets with modular input $\Ka$ and a
site object $X_0$ containing every simple. For the examples in
Section~\ref{sec:local} the inputs are
\[
  (\Ka,X_0)=
  \begin{cases}
   (\ZZ,\Tpair),&P=P_F,\\
   (\Ka_\sigma,W),&P=P_\sigma,\quad \sigma\in\{--,-+\}.
  \end{cases}
\]
In particular the two-layer input is treated as one category.
No product formula for planar completions is assumed.
We use complex linear categories, with the canonical positive
spherical structure on unitary fusion categories. Parentheses
and canonical associators are suppressed.

\begin{proposition}[Marked strips and the completion]\label{prop:strips}
For each of the planar path nets above, $\mathcal L_{K_1,K_2}(P)$
is a fusion subcategory of $\calD_{K_2}$ and is braided equivalent
to $\Ka^{\rev}$ for every pair of nonempty adjacent strips. For $P=P_F,P_{--},P_{-+}$,
the unmarked completion $\tD(P)$ of Definition~\ref{def:completion}
is braided monoidally biequivalent to $2\Vec$.
\end{proposition}
Here $2\Vec$ denotes the bicategory of finite semisimple
complex-linear categories, linear functors and natural
transformations, with the Deligne tensor product.
A biequivalence induces equivalences on all categories of
junctions and reaches every object up to equivalence.
The first assertion is proved in Sections~11.2--11.3. For the
second, Sections~11.4--11.7 specify the product and its higher
comparisons before passing to the unmarked equivalence class.

\subsection{Solving the two-strip test}

A strip of width $w$ is a fusion chain with generator $X_0^{\otimes w}$.
Since this generator contains every simple, the fusion-chain
theorem \cite[Theorem~4.19]{Jones} gives
$\calD_K\simeq_{\rm br}\calD=Z(\Ka_{\rm fus})$.
On an interval of height $h$ the word is
$D=(X_0^{\otimes w})^{\otimes h}$. A central object
$X=(x,\zeta^X)$ consists of an object $x$ and half-braidings
$\zeta^X_H:xH\to Hx$. The columns in the finite word $D$ are
$\Hom_\Ka(D,Dx)$. Their inner product is $u^*v$.
The right action is precomposition and the left action is
postcomposition on $D$. Adjoining $h$ below gives $1_h\otimes u$.
Adjoining $h$ above gives $(1_D\otimes\zeta^X_h)(u\otimes1_h)$.
Given a second object $Y=(y,\zeta^Y)$, the balanced column product is $(u\otimes1_y)v$ for
$u:D\to Dx$, $v:D\to Dy$. It preserves inner products and spans
$\Hom(D,Dxy)$ by resolving $Dx$ through summands of $D$.
To verify the sign, let $u$ lie below $v$.
For the upper word $D_2$ and $v:D_2\to D_2 y$, naturality and
the half-braiding identity give
\[
 (v\otimes1_x)\zeta^X_{D_2}
 =(1_{D_2}\otimes\zeta^X_y)(\zeta^X_{D_2}\otimes1_y)(1_x\otimes v).
\] Hence the ordered frame exchange
\eqref{eq:ordered} acts by $\zeta^X_y$. This fixes the sign of the transverse braiding.

Write $c$ for the braiding of $\Ka$ and
$\bar c_{a,b}=c_{b,a}^{-1}$ for its reverse. The regrouping in
Section~\ref{sec:local} uses $\bar c$ when an earlier right letter passes a later
left letter. Denote the two central lifts by
$\ell(a)=(a,\bar c_{a,-})$ and $r(a)=(a,c_{a,-})$.
For two neighboring strips abbreviate
$\mathcal J_{(K_1,K_2)}$ to $\mathcal J$. With $x,y,z$ underlying
$X,Y,Z$, respectively, we will prove
\begin{equation}
 {\cal J}(X,Y;Z)\ \cong\
 \Hom_{\calD}(X\diamond\ell(y),Z)
 \ \cap\
 \Hom_{\calD}(r(x)\diamond Y,Z)
 \quad\text{in }\Hom_\Ka(xy,z).
 \label{eq:intersection}
\end{equation}
Both spaces on the right consist of maps $f:xy\to z$, since
forgetting the half-braidings leaves the same object $xy$ in
both sources. The intersection requires one and the same $f$ to
intertwine both half-braidings. We first recover $f$ from the seam. We then identify the two equations it must satisfy by
enlarging the upper end of the strip.

\para{Reduction to a single morphism}
Write the two finite words as $D_1,D_2$ and $D=D_1D_2$ in grouped
coordinates. For $u:D_1\to D_1 x$ and $v:D_2\to D_2 y$ the output of
$u\otimes v$ has order $D_1 x D_2 y$. We move $x$ past $D_2$
to group the two strip words. This gives the map
\begin{equation}
 \mathsf m(u,v)=(1_{D_1}\otimes c_{x,D_2}\otimes1_y)(u\otimes v)
       \ \in\ \Hom_\Ka(D,Dxy).
 \label{eq:pack}
\end{equation}
The use of $c$ here undoes the regrouping by $\bar c$.
The Gram entries are $(u^*u')\otimes(v^*v')$, so this extends
isometrically after right scalar extension to $\End(D)$.
Choose columns on each strip whose range projections sum to the
identity on $D_1x$ and $D_2y$. This is possible since each $D_i$
contains every simple. The packed columns $u_j$ then satisfy
$\sum_j u_j u_j^*=1_{Dxy}$. For any $a:D\to Dxy$ we therefore have
$a=\sum_j u_j(u_j^*a)$, with $u_j^*a\in\End(D)$. These are exactly
the coefficients allowed after extending the right scalars.
This proves surjectivity. Tensoring with identities and conjugating
by the grouping unitaries preserves the resolution of the identity,
so the same columns form a frame after enlargement. Take a similar
frame $v_i$ on $Dz$. The left action of the separate window algebras
is postcomposition on the $D$ factor by naturality of the packing.
This construction uses finite stages cofinal in both strips. The
union of the resulting right scalar extensions is dense since the
original columns and the finite right coefficients are dense.

For a seam $T$, $t_{ij}=\langle v_i,Tu_j\rangle$ commutes with
both separate exterior algebras by exterior centrality of the
frames. For example, for a separate exterior element $b$,
\[
 b\,t_{ij}=\langle v_i b^*,Tu_j\rangle
 =\langle v_i,T(bu_j)\rangle
 =\langle v_i,T(u_j b)\rangle=t_{ij} b .
\]
This suffices to put $t_{ij}$ in $\End(D)$.
Indeed, approximate the entry on a longer interval. Transfer the
top excess to a fresh empty copy by the \emph{product} of the
two strip transfers. On the initial summand with the new word
empty, and on the final summand with the old word empty, crossing
an empty letter is the identity. Thus this product transfers the
whole excess word in grouped coordinates. The bound in
Eq.~\eqref{eq:peel} applies, with approximation error increased
at most threefold. Remove the bottom excess in the same way.
More precisely an initial error $\epsilon$ leaves an approximant
in $\End(D)$ within $9\epsilon$ of $t_{ij}$. This fixed algebra
is norm closed. Thus only the commutant of the \emph{separate}
exteriors was needed.

The finite-window map is consequently postcomposition by
$M_D=\sum_{ij}v_i t_{ij}u_j^*:Dxy\to Dz$.
For a packed column $a$, the source frame gives
$Ta=\sum_j (Tu_j)(u_j^*a)$. Expanding $Tu_j$ in the target
frame changes this to $\sum_{ij} v_i t_{ij} u_j^* a=M_D a$. Postcomposition
is faithful and isometric here, since $D$ contains each simple and a
norm-attaining simple component can be tested on an isometry from
a summand of $D$. For a lower extension by $D'$ the map becomes
$1_{D'}\otimes M_D$.
Indeed moving the added lower right letters through $u$ by
naturality produces a $\bar c$ canceled by the $c$ in
Eq.~\eqref{eq:pack}. The extended frame still has ranges spanning
$D'Dxy$, so this determines the whole map. Take $D'=D$ and let $\iota:\one\to D$
be empty padding. The separate transfers act on $DD$ by
$v=(1_D\otimes\iota)(\iota^*\otimes1_D)$, from empty lower
copy to empty upper copy. Intertwining $v$ on the two outputs
gives
\begin{align}
 (1_D\otimes M_D)(v\otimes1_{xy})
     &=(v\otimes1_z)(1_D\otimes M_D),\nonumber\\
 M_D&=1_D\otimes f,\qquad
 f=(\iota^*\otimes1_z)M_D(\iota\otimes1_{xy}).
 \label{eq:move-copy}
\end{align}
For the second line, precompose the first with
$\iota\otimes1_D\otimes1_{xy}$ and postcompose with
$1_D\otimes\iota^*\otimes1_z$. On the right the moving word
retains the full map $M_D$. On the left the two empty legs
compress $M_D$ to $f$, leaving the moving word unchanged. Lower extensions identify $f$ for a fixed
top end. In an upper extension, compressing the added letters to
the unit identifies $f$ at different top ends as well.

\para{The two upper extensions}
Putting an upper word $h$ first on the left strip alone, then on
the right alone, gives the two crossings on $xy$
\begin{align}
 C_L(h)&=(\zeta^X_h\otimes1_y)(1_x\otimes\bar c_{y,h}),\nonumber\\
 C_R(h)&=(c_{x,h}\otimes1_y)(1_x\otimes\zeta^Y_h).
 \label{eq:two-cross}
\end{align}
For the left addition regroup $D_2 y$ past $h$ by $\bar c$.
The $D_2$ crossing cancels on unpacking, leaving $\bar c_{y,h}$.
For the right addition expand $c_{x,D_2h}$ in Eq.~\eqref{eq:pack}.
Thus enlarging the strip before or after applying the seam
gives the two equations
\[
 (1_h\otimes f) C_\nu(h)=\zeta^Z_h(f\otimes1_h),
 \qquad \nu=L,R.
\]
The left test is the center-morphism condition for
$X\diamond\ell(y)$, and the right test is the condition for
$r(x)\diamond Y$.
To isolate each test, compress the other new word to its unit
summand. By naturality the tests then hold on every simple summand
of $h$, hence on every object. This compression is also why the
$f$ recovered in \eqref{eq:move-copy} is independent of the top end.

For the converse it is important to add a whole row. With new left
and right words $h,k$ respectively, in the order $D_1D_2hk$ the
outgoing crossing is
\[
          (1_h\otimes C_R(k))(C_L(h)\otimes1_k).
\]
Indeed on input the grouping crosses $D_2$ past $h$ by $\bar c$.
Move this crossing through $v$ to get $\bar c_{D_2 y,h}$, and expand
$c_{x,D_2 k}$ in the new packing. Undo the grouping on output.
The $D_2$ crossings cancel by naturality of $c_{-,D_2}$ at
$\zeta^X_h:xh\to hx$, leaving the displayed four crossings.
Thus the separate equations imply the joint equation by the
half-braiding identity of $Z$. Since the packed ranges span,
postcomposition by $1_D\otimes f$ gives compatible maps on all
finite stages. They intertwine the separate left actions and the
full right action. Unitarity of the crossings gives the reverse
tests for $f^*$. Both maps are bounded by $\|f\|$ and extend to
adjoints of one another on completion. This proves
\eqref{eq:intersection}, naturally in the three central objects.

\subsection{A direct proof of the one-sided test}\label{sec:onestrip}

Set $X=p_{K_1}$ and write $Y$ for the simple right input.
Equation~\eqref{eq:intersection} becomes
\begin{equation}
             \Hom_{\calD}(\ell(y),Z)\cap\Hom_{\calD}(Y,Z).
 \label{eq:vac-test}
\end{equation}
For any nonzero common $f$ we have $f^*f=\lambda1_Y$ with
$\lambda>0$ by simplicity in the center. Subtracting the two
crossing tests gives
$(1_h\otimes f)(\zeta^Y_h-\bar c_{y,h})=0$.
Left multiplication by $1_h\otimes f^*/\lambda$ proves
$\zeta^Y_h=\bar c_{y,h}$ for all $h$. Conversely take
$Y=\ell(y)$, the same lift in the wider strip for $Z$, and
$f=1_y$. Thus the selected subcategory is closed under
$\diamond$, summands and duals, with braiding $\bar c$.
Fixing the \emph{right} strip instead selects $r(\Ka)$.
For our sign convention,
\begin{equation}
 \mathcal L(P)\simeq_{\rm br}\Ka^{\rev},\qquad
 \mathcal L(P_\sigma)\simeq_{\rm br}\Bs_\sigma .
 \label{eq:before}
\end{equation}
Here we drop the widths up to braided equivalence. The test itself
uses no input labels. The computation uses the fusion-chain
realization. In particular an orientation-preserving isomorphism
of nets respecting the strips and their inclusions transports the
test. Invariance under an arbitrary bounded-spread change of net
has not been assumed or proved.

For $P_{--}$ and $P_{-+}$ each individual vertical
strip has the same category $Z(\Ac)$. Its unit, fusion and braiding agree. The
embedding of the pair into the wider strip in
Eq.~\eqref{eq:seam} selects different subcategories of that center.
Combining Eqs.~\eqref{eq:four}, \eqref{eq:intrinsic} and
\eqref{eq:before} now yields
\begin{equation}
 [\mathcal L(P_\sigma)]=[\W_{S_\sigma}]=[\W_{N_\sigma}]
   =\begin{cases}2[\Cat],&\sigma=--,\\0,&\sigma=-+.\end{cases}
 \label{eq:stripclass}
\end{equation}
For these joined boundaries we also have braided equivalence
$\mathcal L(P_\sigma)\simeq\W_{N_\sigma}$, whereas the separated
answers have sixteen times the rank. Equating only the Witt
classes applies to the wider family in Eq.~\eqref{eq:intrinsic}.
For $P_F$ a single strip has category $Z(\ZZ_{\rm fus})$.
Equation~\eqref{eq:before} selects $\ZZ^{\rev}$ from it. Hence
\[
 \mathcal L(P_F)\simeq_{\rm br}\ZZ^{\rev},\qquad
 [\mathcal L(P_F)]=0=[\W_F].
\]
The first equality of classes uses $\ZZ=Z(\Ac)$. This illustrates
the distinction between the two statements. The strip selects
sixteen simples, whereas $F$ has only one simple boundary
operation by Eq.~\eqref{eq:full-W}. The matching of Witt classes
is independent of the one-square diagnostic and of the completion
constructed next.

\para{Relating the square and the strip}
We can now compare two previously independent calculations.
For either elementary label $a$, the crossing in the first
step of Eq.~\eqref{eq:exchange-word} is $c_{a,a}^{-1}$.
This equals the self-exchange $\bar c_{a,a}$ in the lift
selected in Eq.~\eqref{eq:before}. The unit channel and the
$a$ channel each occur once. Ribbon balancing in this
positive spherical structure gives
\begin{equation}
 \rho_a^2=
 \frac{\theta_a/\theta_a^2}{\theta_{\one}/\theta_a^2}
 =\theta_a,\qquad
 \xi(\W_M)=\prod_{a\in\{a_1,a_2\}}
       \frac{1+\varphi^2\rho_a^2}{\sqrt{1+\varphi^2}}
 \quad(M=S_\sigma,N_\sigma).
 \label{eq:bridge}
\end{equation}
Here $\theta_a$ is the twist in the \emph{selected} lift
$\Ka^{\rev}$, and $\xi$ is the normalized Gauss sum. The two selected
factors are independent Fibonacci theories with the two
orientations read from the square. The factor $\ZZ$ in the
separated answer has normalized Gauss sum one. Thus the
microscopic computation uses no layer names or assigned
crossing labels as inputs, given this family of nets. In
general $\xi$ alone does not determine a Witt class. Our
identification of the class uses Eq.~\eqref{eq:intrinsic}.

\Needspace{15\baselineskip}
\subsection{Representing seams and composing subdivisions}\label{sec:subdivision}

\Needspace{15\baselineskip}
\begin{definition}[Tangential product and strip completion]\defbookmark\label{def:completion}%
A \emph{tangential product} of $X_1,\ldots,X_m$ is an object
$X_1\star\cdots\star X_m$ of $\calD_K$ with isomorphisms
\[
 \Hom_{\calD_K}(X_1\star\cdots\star X_m,Z)
 \cong {\cal J}_\lambda(X_1,\ldots,X_m;Z)
\]
natural in all $X_i$ and $Z$. For a subdivision, compose the
corresponding maps of induced modules by substitution.

Use the common fusion-chain coordinates at all widths. In
$(\calD,\star)$ take unital separable algebras as lines, finite
internal bimodules as junctions and bimodule intertwiners as
maps of junctions. Compose junctions by the relative $\star$-product
over the intermediate algebra. Allow finite sums and split
idempotents. Denote this \emph{strip completion} by $\tD(P)$,
with the normal product and exchange of
Sections~\ref{sec:normal}--\ref{sec:coherence}.
\end{definition}

The representing property says that there is a universal
seam to $X_1\star\cdots\star X_m$. It corresponds to the identity
map of this object. Every seam to $Z$ must factor uniquely as
that seam followed by a morphism to $Z$. We prove existence
below and check that substituting universal seams agrees with
subdivision. In the completed bicategory a line is an algebra
object for this product. A junction carries a left action of the
target algebra and a right action of the source algebra.
Separability means that multiplication has a bimodule section.
To form the relative product we apply this section to the unit,
insert the result between the two actions and split the resulting
idempotent. We verify below that the seam operations agree in
the common coordinates.
The construction concerns the specified strip data. Whether all
geometrically extended correspondences on a plane admit such
a presentation by separable algebras is a separate question.

\para{Binary product}
By modularity the simple objects of the center are
$X_{a,b}=\ell(a)\diamond r(b)$, indexed by simple objects
$a,b$ of $\Ka$~\cite{Muger}. In this calculation unsubscripted
Hom spaces are taken in $\Ka$. In
Eq.~\eqref{eq:intersection} take inputs $X_{a,b},X_{d,e}$
and target $X_{h,t}$. Reorder $a b d e$ to $d a e b$ by the
reduced permutation braid using $c$ at every adjacent crossing.
In the first test move $b$ through $de$ and then $a$ through $d$.
In the second move $ab$ through $d$ and then $b$ through $e$.
The independent crossings commute. Both tests are now inside
$\Hom_\Ka(daeb,ht)$ and read
\begin{equation}
 [\Hom(dae,h)\otimes\Hom(b,t)]\cap
 [\Hom(d,h)\otimes\Hom(aeb,t)] .
 \label{eq:split}
\end{equation}
This vanishes unless $h=d$, $t=b$. Then
$u\otimes1_b=1_d\otimes v$ implies $u=1_d\otimes w$ for
$w:ae\to\one$ by normalized partial trace over $b$. Conversely
every $w$ works. In particular the seam multiplicity at the only possible
simple target $X_{d,b}$ is $\Hom(ae,\one)$. If the representing
object contains $V$ copies of that target, the Hom from it to
the target is $V^*$. The composition pairing between
$\Hom(ae,\one)$ and $\Hom(\one,ae)$ is perfect by the simple
decomposition of $ae$. Thus $V=\Hom(\one,ae)$.
Extending to direct sums and dualizing source maps by
precomposition gives
\begin{align}
 X_{a,b}\star X_{d,e}&\simeq\Hom(\one,ae)\otimes X_{d,b},\nonumber\\
 E_{ij}=X_{j^\vee,i}\quad&\Longrightarrow\quad
 E_{ij}\star E_{kl}=\delta_{jk}E_{il}.
 \label{eq:matrix}
\end{align}
Here $\delta_{jk}E_{il}$ means $E_{il}$ if $j=k$ and the
zero object otherwise. This follows from
$\Hom(\one,j^\vee k)\cong\Hom(j,k)$. Thus the rule for two
successive strips is multiplication of matrix units.
For $P_\sigma$ the four indices are
$\{(\one,\one),(\tau,\one),(\one,\tau),(\tau,\tau)\}$, giving
sixteen matrix units. For $P_F$ the indices are the sixteen
simples of $\ZZ$, giving $16^2$ matrix units. This is the matrix form of the reduced product in
Ref.~\cite{Tham}, Proposition~5.8, here obtained from
Eq.~\eqref{eq:seam}. The $\star$ unit is $\bigoplus_i E_{ii}$,
whereas the $\diamond$ unit is $E_{00}$, with $0$ the tensor unit
of $\Ka$.

\para{Multiple cuts}
In packing several columns pass each outgoing label through the
words on its right by $c$. The Gram entries again factor and the packed ranges span because
the packing is unitary on the tensor of the output words. The product
of all segment transfers moves a whole excess word into empty padding
as above. Lower extension and \eqref{eq:move-copy} therefore give
one $f:x_1\cdots x_m\to z$. For segment $j$ put
\[
      R_j=r(x_1\cdots x_{j-1})\diamond X_j
                        \diamond\ell(x_{j+1}\cdots x_m).
\]
An upper word $h_j$ meets the later outgoing letters by $\bar c$,
its own by $\zeta^{X_j}$, and the earlier ones by $c$, in that
order. Thus its crossing is $\zeta^{R_j}_{h_j}$.
In particular the two choices $j=1,2$ at $m=2$ recover
$C_L$ and $C_R$ in \eqref{eq:two-cross}. For the full row
$h_1\cdots h_m$ apply these maps in order of increasing $j$,
with identities on the other new words. This follows by extracting
$h_1$ with the two-block calculation above and repeating on the
suffix, expanding crossings with blocks by the hexagon. Restriction
to the unit summands and the converse adjoint argument give precisely
$\bigcap_j\Hom_{\calD}(R_j,Z)$ in the common underlying Hom space.
For $x_j=a_j b_j$ use the common reduced $c$ braid to the word
\[
 a_m\,D_{m-1}\cdots D_1\,b_1,\qquad D_i=a_i b_{i+1}.
\]
The split for test $j$ is after $a_m D_{m-1}\cdots D_j$.
Indeed the letters assigned to the $\ell$ lift form precisely
that prefix. Crossings within either lift preserve the test,
and moving an $r$ letter through an $\ell$ letter uses $c$.
All reduced words for this permutation give the same braid by
the braid relations.

As in Eq.~\eqref{eq:split}, the extreme tests leave identities on
$a_m,b_1$ and a functional on the intervening word. At any inner
split $U|V$ of that word, the test factors as a sum of maps
$a_m U\to a_m$ tensored with maps $V b_1\to b_1$. Tracing off
both ends puts the functional in
$\Hom(U,\one)\otimes\Hom(V,\one)$. To see the effect of imposing all these conditions at once,
choose a left-associated fusion tree on $D_{m-1}\cdots D_1$.
Factorization at $U|V$ selects precisely the paths for which
the total of the prefix $U$ is the tensor unit. All prefixes
occur in this same tree. If two consecutive prefixes have
unit total, the new letter $D_i$ must couple the unit back
to itself. Its allowed maps are exactly $\Hom(D_i,\one)$.
Hence the simultaneous space consists exactly of products of
$w_i:D_i\to\one$, with linear combinations understood.

\hd{Substitution on Hilbert modules}
Group consecutive strips into blocks $\beta$. Let $U_\beta$ denote
the exterior product in a block, $A_\beta$ its separate algebra and
$P_\beta$ its union algebra. Before applying the outer seam, use the
canonical identification
\[
 \left(\bigodot_\beta U_\beta\right)\otimes_{\bigotimes A_\beta}
       \mathfrak P_K
 \ \cong\
 \left(\bigodot_\beta(U_\beta\otimes_{A_\beta}P_\beta)\right)
       \otimes_{\bigotimes P_\beta}\mathfrak P_K .
\]
In one direction insert the identity of each $P_\beta$.
In the other direction send
$(\bigodot_\beta(u_\beta\otimes p_\beta))\otimes a$ to
$(\bigodot_\beta u_\beta)\otimes(\prod_\beta p_\beta)a$.
The coefficients from disjoint blocks commute. Balancing and the inner-product formula of Section~\ref{sec:systems}
make it unitary. Apply the exterior product of the block seams and
then the outer seam. On packed columns each inner $f$ acts on its
consecutive letters, by naturality of $c$ against that $f$.
This proves substitution for the actual induced maps without
requiring their sources to localize as wider-strip sectors.

For $E_{ij}\star E_{jl}$ take the standard cap
$\varepsilon_j:j^\vee j\to\one$ of squared norm $d_j$.
Use $\varepsilon_j^*/d_j$ as its dual multiplicity vector,
so that $\varepsilon_j(\varepsilon_j^*/d_j)=1_\one$. To compare two subdivisions, push each
internal evaluation to the output, using naturality against
$\varepsilon_j$. At a merge of blocks $[i,k]$ and $[k+1,l]$ the
expanded words have the form
\[
 (a_k\,U\,b_i)(a_l\,V\,b_{k+1})
 \longrightarrow a_l\,V\,a_k\, b_{k+1}\,U\,b_i,
 \qquad U=D_{k-1}\cdots D_i,\quad V=D_{l-1}\cdots D_{k+1}.
\]
Here the block $a_lV$ passes all of the left block and $b_{k+1}$
passes $Ub_i$. Each newly inverted pair crosses exactly once.
The remaining evaluation at this merge is on $a_k b_{k+1}=D_k$.
Induction gives the same reduced braid and exactly one evaluation
on each $D_k$ for every binary tree. There is no closed loop.
It follows that substitution, including the sum over intermediate
simple outputs, is an isomorphism onto the simultaneous test space.
The associator is ordinary matrix reassociation, with the pentagon
following from the four-input computation. The unitors contract the
single surviving diagonal entry of $\bigoplus_i E_{ii}$. The
triangle is the same three-input calculation. This also specifies
the width identifications used from now on.

\subsection{Normal fusion from the original seam maps}\label{sec:normal}

\para{The comparison before balancing}
Return to two adjacent strips and abbreviate their separate
algebra $B_\lambda$ to $B$ and union algebra
$\mathfrak P_K$ to $\mathfrak P$. For seam maps
$T:U\otimes_B \mathfrak P\to Z$, $T':U'\otimes_B \mathfrak P\to Z'$ with
$U=X\odot Y$, $U'=X'\odot Y'$, normal fusion uses the map
\begin{equation}
 (U\otimes_B U')\otimes_B \mathfrak P
 \xrightarrow{\,1\otimes T'\,} U\otimes_B Z'
 \simeq (U\otimes_B \mathfrak P)\otimes_{\mathfrak P} Z'
 \xrightarrow{\,T\otimes1\,} Z\otimes_{\mathfrak P} Z'.
 \label{eq:raw}
\end{equation}
Left $B$ linearity of $T'$ and right $\mathfrak P$ linearity of $T$ are
essential. In the middle identification send $u\otimes z'$ to
$(u\otimes1)\otimes z'$. Its inverse sends
$(u\otimes a)\otimes z'$ to $u\otimes az'$. These maps
respect the two balancing relations. Thus the composite is
adjointable. On the source,
$U\otimes_B U'\simeq (X\diamond X')\odot (Y\diamond Y')$
by the tensor comparison in Proposition~\ref{prop:stack}. On packed columns
the morphism for Eq.~\eqref{eq:raw} is
\begin{equation}
       (f\otimes f')(1_x\otimes c_{x',y}\otimes1_{y'}).
 \label{eq:cross-normal}
\end{equation}
Indeed moving $x'$ through the right column $v:D_2\to D_2 y$
replaces $(v\otimes1_{x'})c_{x',D_2}$ by
$c_{x',D_2 y}(1_{x'}\otimes v)$. Expanding this last crossing
leaves exactly $c_{x',y}$ after repacking. Take $T,T'$ to be the universal seams with targets $X\star Y$
and $X'\star Y'$. Their composite in \eqref{eq:raw} is a
seam on the normally fused inputs. Factoring it through the
universal seam for these inputs gives the comparison
\begin{equation}
 (X\diamond X')\star(Y\diamond Y')
 \longrightarrow (X\star Y)\diamond(X'\star Y').
 \label{eq:lax}
\end{equation}

\para{Resolving the middle index}
Write $X=\bigoplus_{i,j}V^X_{ij}\otimes E_{ij}$ with
$V^X_{ij}=\Hom_{\calD}(E_{ij},X)$. Thus $X$ is described by a matrix of vector spaces.
In this notation $\star$ is matrix multiplication with direct
sum and tensor product in place of scalar addition and
multiplication. The matrix of $X\boxtimes X'$ has entry
$V^X_{ij}\otimes V^{X'}_{kl}$ at $((i,k),(j,l))$. Put $H_{s,(i,k)}=\Hom_\Ka(s,ik)$.
The row index of $H$ is a simple label and the column index is
a pair. Its dual transpose has
$H^\dagger_{(j,l),q}=\Hom_\Ka(jl,q)$, paired with
$H_{q,(j,l)}$ by composition.
In these coordinates one has
\begin{equation}
       X\diamond X'=H\star(X\boxtimes X')\star H^\dagger .
 \label{eq:normal}
\end{equation}
Here $\star$ also denotes the contraction of rectangular matrices.
The $(s,q)$ entry is the direct sum over $i,j,k,l$ of
\[
 \Hom_\Ka(s,ik)\otimes V^X_{ij}\otimes
 V^{X'}_{kl}\otimes\Hom_\Ka(jl,q).
\]
For $E_{ij},E_{kl}$ move $i$ through $l^\vee$ by $c$ to group
the two lifts. The $r$ output contributes $\Hom(s,ik)$.
For the $\ell$ output use the isomorphism
\[
 g:jl\to q\quad\longmapsto\quad
 c_{l^\vee,j^\vee}\,g^\vee:q^\vee\to j^\vee l^\vee.
\]
This specifies the dual multiplicity in Eq.~\eqref{eq:normal}.

We check the actual comparison, since dimensions alone would not
determine it. If either original pair of middle indices differs,
one of the universal seams is zero. For matched indices $j,l$
the part of Eq.~\eqref{eq:cross-normal} acting on
$j^\vee l^\vee j l$ is
\begin{equation}
 (\varepsilon_j\otimes\varepsilon_l)
 (1\otimes c_{l^\vee,j}\otimes1)
 =\varepsilon_{jl}(c_{l^\vee,j^\vee}^{-1}\otimes1_{jl}).
 \label{eq:bend}
\end{equation}
To isolate these four letters first group the two outputs by
the same lift tensorator. For inputs $ab,a'b',de,d'e'$ both
routes shuffle to $dd'\,a e\,a'e'\,bb'$ by a reduced $c$ braid,
with evaluations slid to the end. Explicitly, the first route interchanges $a'b'$ with
$de$ and applies the two binary shuffles. Moving $d'$ to the left
of $a e b$ and $b$ to the right of $a'e'$ finishes that route.
The second groups $a a' b b'$ and $d d' e e'$, shuffles them
to $d d' a a' e e' b b'$ and crosses $a'$ past $e$. Each inverted
pair crosses just once in either list. Finally expand
$c_{l^\vee,j^\vee j}$ in
$(\varepsilon_j\otimes1)c_{l^\vee,j^\vee j}=1\otimes\varepsilon_j$.
This gives \eqref{eq:bend} after evaluation of $l$.
Inserting the displayed dual multiplicity on the left and
$h:q\to jl$ on the right therefore gives
$\varepsilon_q(1\otimes gh)$. Relative to the chosen simple
seam $\varepsilon_q$ the coefficient is $gh\in\End(q)=\C$.
Thus Eq.~\eqref{eq:lax} is the evaluation of the middle
$H^\dagger\star H$ on equal pair labels, zero otherwise, even
when fusion has multiplicities. The unit comparison $I_\star\to H\star H^\dagger$ sends the diagonal
unit at $s$ to
$\sum_{i,k,\nu} h^{ik}_{s,\nu}\otimes g^{s,\nu}_{ik}$ for dual
bases of $H_{s,(i,k)}$ and its dual, with $I_\star=\bigoplus_i E_{ii}$.
This is basis independent. Contracting on either side gives the
identity by the two dual-basis relations. Conversely the identity
action on every multiplicity space forces these coefficients.
For three successive products the two ways of applying \eqref{eq:lax}
evaluate two independent middle pairs, giving the same product of
scalars, including zero on any mismatch. This proves the lax
composition and unit laws.
In particular the comparison can fail to be invertible before
balancing. For either restricted interior take $a=(\tau,\one)$, $X=X'=E_{00}$
and $Y=Y'=E_{a0}$. Then $Y\diamond Y'=E_{00}\oplus E_{a0}$,
so Eq.~\eqref{eq:lax} reads $E_{00}\to 0$.

\subsection{Why balancing makes the comparison invertible}\label{sec:balance}

\hd{From matrices to kernels}
Let $D$ be a unital separable $\star$-algebra. Write $D_{ij}$
for its multiplicity spaces. The product sends
$D_{ij}\otimes D_{jk}$ to $D_{ik}$, and the unit supplies one
element of $D_{ii}$ for each $i$. Thus we may read $D$ as a
category with objects labelled by $i$, arrows $j\to i$ given by
$D_{ij}$, and composition given by multiplication. Zero objects
are allowed. Denote its completion under finite sums and images of idempotents
by $\mathscr C_D$. A new object in this completion can be written
as a retract of a finite sum of labels. This means that it maps
into the sum and back by arrows whose composite on the object
is its identity. The ordinary block algebra $\bigoplus_{ij} D_{ij}$ is
separable over $\C$. Indeed the $\star$-section of multiplication lands
in the matched-index summand of the ordinary tensor square, a
sub-bimodule. Conversely projection to this summand is bimodule linear
and does not change multiplication, so ordinary separability suffices.
The completed category is the category of finite projectives over
this finite-dimensional semisimple algebra, hence finite semisimple.

A junction $M$ from $B$ to $D$ is a $D$-$B$ bimodule, equivalently a
kernel $M:\mathscr C_D\times\mathscr C_B^{\rm op}\to\Vec$, linear in each
variable. Its value on $(i,j)$ is $M_{ij}$, with the two actions
giving covariance in $i$ and contravariance in $j$. Extension to a
retract takes the image of the corresponding idempotent. Thus
restriction and extension are inverse equivalences on kernels
\emph{and on their maps}. Write $\circ$ for balanced composition.
For $N$ from $A$ to $B$ it is the finite coend
\begin{equation}
 (M\circ N)(d,a)=\int^{b\in\mathscr C_B}M(d,b)\otimes N(b,a).
 \label{eq:kercoend}
\end{equation}
Explicitly take the sum over labels and impose
$[M(1,f)m\otimes n]=[m\otimes N(f,1)n]$ for $f:b\to b'$,
$m\in M(d,b')$, $n\in N(b,a)$. This is exactly the balanced
$\star$-product. In this formula $[\,\cdot\,]_b$ denotes the class of a tensor
at the intermediate object $b$. Moving the arrow $f$ from
one tensor factor to the other is the balancing relation.
The identity kernel has value $\Hom(b,d)$.
Changing parentheses amounts to imposing the same two sets of
linear relations, and composition with the identity evaluates the
Hom variable. These comparisons give the bicategory unit and
associativity laws on pure tensors.

\hd{The generators selected by normal fusion}
For $D,D'$ put $\mathscr P=\mathscr C_D\boxtimes\mathscr C_{D'}$.
The multiplicities in \eqref{eq:normal} single out
\begin{equation}
        G_s=\bigoplus_{i,k}\Hom_\Ka(s,ik)\otimes(i,k)
               \quad\text{in }\mathscr P .
 \label{eq:generators}
\end{equation}
The tensor of a vector space and an object denotes copies of that
object. In particular
\[
 \Hom_{\mathscr P}(G_t,G_s)=
 \bigoplus_{i,k,j,l} H_{s,(i,k)}\otimes D_{ij}\otimes D'_{kl}
                                  \otimes H^\dagger_{(j,l),t}.
\]
Composition contracts $g h$ at a matching pair $(j,l)$, then
multiplies in $D,D'$. By \eqref{eq:bend} and the unit calculation this
is exactly the algebra induced by \eqref{eq:lax}. It is separable
by the block criterion above, since it is the endomorphism algebra
of $\bigoplus_s G_s$ in a finite semisimple category. The same
calculation with one free junction gives
\[
       (M\diamond M')_{st}=(M\boxtimes M')(G_s^D,G_t^B).
\]
Here superscripts specify the target and source pairs of algebras.
The two actions are restrictions of the kernel actions. Every nonzero
pair of labels $(i,k)$ is a retract of some $G_s$, since $ik$ in
$\Ka$ has a simple summand. Thus the inclusion of this family extends
to an equivalence $F_{D,D'}:\mathscr C_{D\diamond D'}\to\mathscr P$.

\Needspace{9\baselineskip}
\begin{lemma}[Balanced comparison]\label{lem:balance}
For junctions $A\xrightarrow{N} B\xrightarrow{M}D$ and
$A'\xrightarrow{N'} B'\xrightarrow{M'}D'$, the comparison
\eqref{eq:raw} induces an isomorphism after balancing,
\begin{equation}
 (M\diamond M')\circ(N\diamond N')
          \longrightarrow (M\circ N)\diamond(M'\circ N') .
 \label{eq:balancedcompare}
\end{equation}
It is compatible with the composition of three junctions and
with identity junctions.
\end{lemma}
\begin{proof}
Fix the two outer labels. Write $U(-),V(-)$ for the contravariant
and covariant middle variables of the two exterior kernels in the
product category $\mathscr P_B=\mathscr C_B\boxtimes\mathscr C_{B'}$.
By the computed contraction the map first takes
\[
    \int^{s} U(G_s^B)\otimes V(G_s^B)
       \longrightarrow \int^{z\in\mathscr P_B}U(z)\otimes V(z)
\]
by inclusion of the full labeled family. Expanding the labels on
the right then separates the two factors. Indeed the middle
relations for $f\otimes1$ and $1\otimes f'$ generate those for
$f\otimes f'$ by composition and linearity, and tensor product over
$\C$ preserves quotients. On a pair of chosen copies this map is the
evaluation of their dual multiplicities, hence agrees with the raw
map even for repeated simple summands.

Here is the inverse to inclusion. Write
$1_z=\sum_\nu r_\nu i_\nu$ with
$i_\nu:z\to G_{s_\nu}^B$ and $r_\nu:G_{s_\nu}^B\to z$.
Send a class at $z$ to
\[
       [u\otimes v]_z\longmapsto
        \sum_\nu [U(r_\nu)u\otimes V(i_\nu)v]_{s_\nu}.
\]
To check balancing, let $f:z\to z'$, $u'\in U(z')$ and
$v\in V(z)$. Choose decompositions for both objects, using primes
for the arrows at $z'$. Apply the proposed inverse to the class
of $U(f)u'\otimes v$. Inserting $1_{z'}=\sum_\mu r'_\mu i'_\mu$
gives
\[
 \begin{aligned}
 &\sum_{\nu,\mu}
 [\,U(i'_\mu f r_\nu) U(r'_\mu)u'\otimes V(i_\nu)v\,]_{s_\nu}\\
 &\quad=\sum_{\nu,\mu}
 [\,U(r'_\mu)u'\otimes V(i'_\mu f r_\nu)V(i_\nu)v\,]_{s'_\mu}\\
 &\quad=\sum_\mu
 [\,U(r'_\mu)u'\otimes V(i'_\mu)V(f)v\,]_{s'_\mu}.
 \end{aligned}
\]
The first equality moves the arrow $i'_\mu f r_\nu$ between
family objects across the balancing relation. The second uses
$\sum_\nu r_\nu i_\nu=1_z$. This is exactly the image of the class
of $u'\otimes V(f)v$. Setting $f=1_z$ and taking two different
decompositions proves independence of the choice. Reinclusion uses $\sum r_\nu i_\nu=1$.
On a family object choose its identity decomposition for the other
composite. This proof also justifies computing \eqref{eq:kercoend}
on labels alone. For three junctions the two restriction maps
include the two intermediate families into the same double quotient.
They agree on every elementary tensor. For an identity junction the
restriction of the Hom kernel is the Hom kernel of the full labeled
subcategory, and both unit diagrams evaluate the same arrow.
\end{proof}

Consequently $\diamond$ is a pseudofunctor on the bicategory of
lines. This means that it preserves junction composition up to
a specified invertible map, the compositor
\eqref{eq:balancedcompare}, with the composition and identity
laws just proved. The example after \eqref{eq:bend} tests the
map on individual strip objects before this quotient.
Lemma~\ref{lem:balance} applies to junctions with both intermediate
actions imposed. The normal unit is
the algebra $E_{00}$ with its corner product and unit given by
projection from $I_\star$. Indeed $H_{s,(0,i)}=H_{s,(i,0)}
=\delta_{si}\C$ in simple coordinates. The distinguished line
$I_\star$ and the normal unit serve different purposes.

\subsection{Associativity, exchange and higher coherence}\label{sec:coherence}

We give the 1-cells and 2-cells of the braided monoidal bicategory
explicitly. We follow the definition of a braiding and the
two modifications $R_{(-\mid-,-)}$ and $R_{(-,-\mid-)}$
in \cite[arXiv version, pp.~12--14]{Gurski}.
A 1-cell here is a junction. A 2-cell is a map of junctions.
For example, one way to exchange a line with two others is to
exchange it with their product. Another is to make two successive
exchanges, using associators. A modification specifies the
invertible 2-cell between the resulting junctions, naturally in
the lines. There are two checks.
First, the identifications of the chosen generators must realize
the original strip associators and exchanges. Second, their actions
on arbitrary junctions must be compatible with the balanced
comparisons. An equality of multiplicities alone would prove neither.

\hd{Changes of generators}
For a bracketed product $T$ of lines $D_1,\ldots,D_m$ let
$\mathscr C_T$ be the resulting completed category and $\mathscr P_T$
the ordinary product of the individual categories, in leaf order.
Use the tuple model of the latter, completed under sums and retracts.
Iterating \eqref{eq:generators} gives an equivalence
$F_T:\mathscr C_T\to\mathscr P_T$ taking the generators to
\begin{equation}
 G_s^T=\bigoplus_{\boldsymbol i}
 \Hom_\Ka(s,\otimes_T\boldsymbol i)\otimes
              (i_1,\ldots,i_m),\qquad \boldsymbol i=(i_1,\ldots,i_m).
 \label{eq:treefamily}
\end{equation}
Here the letters in the Hom are simples of $\Ka$, while those
in the tuple are object labels of the individual lines. For instance
$\bigoplus_t\Hom(s,tl)\otimes\Hom(t,ik)\to\Hom(s,(ik)l)$
sends $u\otimes v$ to $(v\otimes1_l)u$. The inverse resolves
$1_{ik}$ into a sum of simple inclusions times dual projections.
This proves the formula by induction. Unit leaves retain only the
label $0$.

Let $p:T\to U$ be a path of rebracketings, unit changes and
signed exchanges. A signed exchange is a braiding or its inverse,
with source and target specified. The path acts both on the
order of the tuple and on the multiplicity spaces. These actions
carry different information. In particular a double exchange
restores the order but may act nontrivially on a multiplicity space. Write $\pi_p$ for the corresponding reindexing of ordinary
tuples, using $\Vec$ as unit, and $b_p$ for the actual composite in
$\Ka$. On each labeled summand the comparison
$L_s^p:\pi_p G_s^T\to G_s^U$ and its inverse dual act by
\begin{equation}
                 h\longmapsto b_p h,\qquad
                 g\longmapsto g b_p^{-1}.
 \label{eq:change}
\end{equation}
For reassociation the first map follows from the resolution above.
To see the second in the coordinates of \eqref{eq:normal}, bend a
map $g:\otimes_T\boldsymbol j\to q$ by duality and then reverse
the order of the dual letters with the positive reduced braid.
This is precisely the iterated binary map
$g\mapsto c_{l^\vee,j^\vee}g^\vee$. Both bracketings implement the
same reversal by the two hexagons and the braid relation. Naturality
of evaluation therefore gives the inverse dual reassociation.
Unit crossings are identities.

For exchange, group the two $\ell$ and two $r$ letters using the
tensorator of \eqref{eq:normal}. Mixed crossings cancel because
$\ell$ and $r$ centralize one another. The $r$ component sends
$h$ to $c_{i,k}h$. On the other side
\[
 \bar c_{j^\vee,l^\vee}\,c_{l^\vee,j^\vee}g^\vee
       =g^\vee
       =c_{j^\vee,l^\vee}(g\,c_{j,l}^{-1})^\vee ,
\]
using $(c_{j,l})^\vee=c_{j^\vee,l^\vee}$. Thus \eqref{eq:change}
agrees with the transverse strip exchange. In a contracted variable
$(g b_p^{-1})(b_p h)=gh$, including each multiplicity index.
In particular an arrow $x:G_s^T\to G_t^T$ transforms as
\[
 x\longmapsto L_t^p\,\pi_p(x)\,(L_s^p)^{-1},\qquad
 L_s^{qp}=L_s^q\,\pi_q(L_s^p).
\]
This respects the product and unit. The entries $x$ can be arbitrary
arrows of the product category. They need not come from $\Ka$.
On the outer variables the pentagon and triangle follow from those
in $\Ka$, and expanding an exchange past two letters gives its
two hexagons. In particular the action on the marked families still
uses $b_p$. Two positive exchanges need not cancel.

\hd{The structural 1-cells}
A functor $F$ can be encoded by the kernel
$(u,t)\mapsto\Hom(Ft,u)$. Composition with this kernel transports
the source along $F$ by composition of arrows. Here we compare
two completed categories through their tuple descriptions using the
equivalences $F_T$ and $F_U$.
For each $p$ use the graph kernel
\begin{equation}
 K_p(u,t)=\Hom_{\mathscr P_U}(\pi_p F_T t,F_U u),
      \qquad u\in\mathscr C_U,\quad t\in\mathscr C_T .
 \label{eq:graph}
\end{equation}
This convention is covariant in the target variable. On a source label $s$,
precomposition with $L_s^p$ identifies the graph of the algebra
change just calculated with this kernel. Thus \eqref{eq:graph}
implements the reassociator, unitors and braiding on lines. The
composition 2-cell for $p:T\to U$ and $q:U\to V$ is
\[
       K_q\circ K_p\longrightarrow K_{qp},\qquad
                     [f\otimes g]\longmapsto f\circ\pi_q(g).
\]
It is invertible by the restriction calculation of
Lemma~\ref{lem:balance} and evaluation of a Hom variable (the
co-Yoneda identity). Concretely with the full middle category
one factors through the source by its identity, and balancing
identifies every other factorization with this one. For the
constant path full faithfulness of $F_T$ gives the identity kernel.
The reverse path gives an adjoint equivalence, with the two triangle
identities given by composition with identity arrows.

\hd{Pseudonaturality on junctions}
Write $M_T$ for the bracketed product of junctions from a source
tuple $A$ to a target tuple $D$. By \eqref{eq:treefamily} and the
two-variable restriction above, it is the restriction of the exterior
kernel $M_{\rm ext}$ on the product categories. Use superscripts
$A,D$ for the two occurrences of $p$. We can first apply the junctions and then change the bracketing
or order at the target, or change it at the source and then
apply the reordered junctions. The required 2-cell is
\[
        K_p^D\circ M_T\ \Longrightarrow\ M_U\circ K_p^A .
\]
To specify it, fix target $u$ and source $t$. Extend each middle
family and evaluate the Hom variable. On the left this gives
$M_{\rm ext}((\pi_p^D)^{-1}F_U^D u,F_T^A t)$, and on the right it
gives the reordered exterior kernel at $(F_U^D u,\pi_p^A F_T^A t)$.
On tuples use the linear isomorphism that reorders the tensor of
the individual kernel values. Extend over sums and retracts.
Naturality in a kernel map is entrywise naturality of tensor
permutation. For two composable junctions the two maps send
$[(\bigotimes m_i)\otimes(\bigotimes n_i)]$ to the reordered
tensor of $[m_i\otimes n_i]$. This is well defined by the
independent relations in Lemma~\ref{lem:balance}. The identity
case evaluates Hom. On labels \eqref{eq:change} acts at the free
ends and its paired factors cancel internally. This verifies
compatibility with the computed strip maps.

\hd{Modifications and their equations}
For two structural pastings in a pentagon, a unitor comparison or
a braiding hexagon, first compose their graph kernels as above.
When a graph is tensored with another graph or an identity, identify
the exterior tensor of the Hom spaces with the Hom of the product
tuple, then restrict by \eqref{eq:treefamily}. More explicitly, for
two paths on disjoint blocks the reindexing is $\pi_p\boxtimes\pi_{p'}$.
On a summand $u:s\to ij$, $v:i\to\otimes_T\boldsymbol a$,
$w:j\to\otimes_{T'}\boldsymbol b$, its marked map is
\[
 (v\otimes w)u\longmapsto
                  ((b_p v)\otimes(b_{p'}w))u .
\]
It is unchanged on resolving an intermediate simple in a different
basis, since the two basis changes are inverse dual. This proves
the block formula and compatibility with adding identity factors. Both pastings now map isomorphically to the
same graph of the ordered tuple operation. Use the first map followed
by the inverse of the second as the modification. In particular these
are specified invertible kernel maps, including for exchanges of
blocks. On the marked generators the two composites of $L^p$ agree
by the corresponding pentagon, triangle or hexagon in $\Ka$.

Here is a simultaneous check of the equations between these
modifications. Extend all middle families, keeping the two endpoints
fixed. For any pasting, expand the coends into one tensor of kernel
entries modulo the relations at each internal variable. Taking the
quotients in any order divides by the sum of the same relation
subspaces. Every graph variable can then be eliminated by composing
arrows or acting on an adjacent kernel. Two eliminations on the
same side agree by functoriality, and actions on opposite sides
commute. On different tensor factors they commute after the indicated
permutation. Consequently every route to this single quotient
sends a pure tensor to the same ordered tensor with the same arrow
actions. For three graph factors the common arrow, for example, is
$f\circ\pi_r(g)\circ\pi_r\pi_q(h)$. Inserting or removing an identity
does not change it. This proves compatibility of the reductions with
whiskering, including the pseudonaturality cells above. Each
modification is a comparison of two such reductions, so along any
composite their intermediate isomorphisms cancel. The two routes in
the higher associativity, unit and braid equations therefore agree
on spanning pure tensors. Restriction reflects equality of kernel
maps. This argument concerns the prescribed coherence diagrams.
It imposes no symmetric-group relation on the original marked braids.

\par\bigskip
\hd{The unmarked bicategory}
Finally every $\mathscr C_D$ has a generator $d$, the sum of its
labeled objects. Put $R=\End(d)$ at the $(0,0)$ corner.
The column $\Hom(d,i)$ and row $\Hom(j,d)$ are inverse junctions
between this corner and $D$. Composition identifies the two balanced
products with $\Hom(j,i)$ and $R$, respectively, by the same
retract argument since every label splits off $d$. On corners the
product is the ordinary tensor product, the exchange is the flip,
and every junction between corners is supported there by unitality.
All comparisons just constructed restrict to the usual ones since
$\Hom_\Ka(\one,\one)=\C$. This gives a locally full and faithful
inclusion inducing equivalences on Hom categories and essentially
surjective on objects. This last reduction discards the choice of generators.
The corner bicategory of finite semisimple algebras and finite
bimodules is a model of $2\Vec$. Explicitly use
finite left modules and tensor with a bimodule. A linear functor is
recovered from its value on the regular module with its right action
by extending to finite sums and retracts, and the same holds for
natural transformations. We have proved
\begin{equation}
           \tD(P_F)\simeq_{E_2}\tD(P_{--})\simeq_{E_2}
           \tD(P_{-+})\simeq_{E_2}2\Vec.
 \label{eq:strip-completion}
\end{equation}
This concludes the proof of Proposition~\ref{prop:strips}.
It constructs a coherent extension of the strip operations to the
specified completion. No uniqueness statement about all possible
higher structures on the raw seam spaces is needed.

We can now compare three stages of the calculation.
In the oriented test we keep the ordered pair of strips and the
seam maps of \eqref{eq:seam}. In the last column we retain only
the braided monoidal biequivalence class.
\begin{center}
\begin{tabular}{@{}llll@{}}
\toprule
Plane & One strip $\calD_K$ & Oriented test $\mathcal L(P)$
   & Unmarked $\tD(P)$\\
\midrule
$P_{--}$ & $Z(\Ac)$ & $\Cat\boxtimes\Cat$ & $2\Vec$\\
$P_{-+}$ & $Z(\Ac)$ & $\Cat\boxtimes\Cat^{\rev}$ & $2\Vec$\\
$P_F$    & $Z(\ZZ_{\rm fus})$ & $\ZZ^{\rev}$ & $2\Vec$\\
\bottomrule
\end{tabular}
\end{center}
\begin{remark}[What the equivalence forgets]\label{rem:forget}
The first two planes in the table give the same category on one
strip. To distinguish their Witt classes we need to know which
objects admit a seam with the regular correspondence on the
left. The matrix presentation retains a distinguished line, the
unit for $\star$. Its endomorphisms recover the matrix category.
The transverse unit selects a corner. The braided equivalence
class $2\Vec$ alone specifies neither the distinguished line nor
the choice of corner and the transverse fusion maps.
\end{remark}